\documentclass[showpacs, preprintnumbers, nofootinbib, aps, prd, superscriptaddress,10pt, showkeys, notitlepage, twocolumn, aastex]{revtex4-2}

\usepackage{graphicx,amssymb,amsmath,amsthm,amsfonts,epsfig, setspace}

\usepackage[linktocpage]{hyperref}
\usepackage[usenames,dvipsnames]{color}
\usepackage{epstopdf}
\usepackage{pifont}
\definecolor{darkred}{rgb}{0.5,0,0}
\definecolor{darkgreen}{rgb}{0,0.5,0}
\definecolor{darkblue}{rgb}{0,0,0.5}
\definecolor{prussian}{rgb}{0.0, 0.19, 0.33}
\definecolor{richelectricblue}{rgb}{0.03, 0.57, 0.82}
\definecolor{teal}{rgb}{0.0, 0.5, 0.5}
\definecolor{mediumseagreen}{rgb}{0.24, 0.7, 0.44}
\definecolor{lust}{rgb}{0.9, 0.13, 0.13}
\definecolor{ballblue}{rgb}{0.13, 0.67, 0.8}
\definecolor{darkcyan}{rgb}{0.0, 0.55, 0.55}
\definecolor{mountainmeadow}{rgb}{0.19, 0.73, 0.56}
\definecolor{palecarmine}{rgb}{0.69, 0.25, 0.21}
\definecolor{richcarmine}{rgb}{0.84, 0.0, 0.25}
\definecolor{tangelo}{rgb}{0.98, 0.3, 0.0}
\definecolor{venetian}{rgb}{0.784,0.031,0.082}
\definecolor{bdfrance}{rgb}{0.192,0.549,0.906}

\hypersetup{colorlinks=true, citecolor=venetian, linkcolor=bdfrance, urlcolor=lust}
\usepackage{amsmath,amssymb}
\usepackage{tensor}
\usepackage{mathtools}
\usepackage{amsbsy}
\usepackage{bm}
\usepackage{float}

\usepackage{cleveref}
\crefname{figure}{Fig.}{Figs.}
\Crefname{figure}{Figure}{Figures}
\crefname{equation}{Eq.}{Eqs.}
\Crefname{equation}{Equation}{Equations}

\usepackage{appendix}

\newcommand{\be}{\begin{equation}}
\newcommand{\ee}{\end{equation}}
\newcommand{\bear}{\begin{eqnarray}}
\newcommand{\eear}{\end{eqnarray}}

\newcommand{\nn}{\nonumber}

\begin{document}

\title{Spectral line illumination of Black Holes: new probes of spacetime} 

\author{Padelis P. Papadopoulos}
\email{padelis@auth.gr}
\affiliation{Department of Physics, Aristotle University of Thessaloniki, Thessaloniki 54124, Greece}
\affiliation{Research Center for Astronomy, Academy of Athens, Soranou Efesiou 4, GR-11527 Athens, Greece}

\author{Konstantinos Kostaros}
\email{kkostaro@auth.gr}
\affiliation{Department of Physics, Aristotle University of Thessaloniki, Thessaloniki 54124, Greece}

\author{George Pappas}
\email{gpappas@auth.gr}
\affiliation{Department of Physics, Aristotle University of Thessaloniki, Thessaloniki 54124, Greece}

\author{Wing-Fai Thi}
\affiliation{Karpfenstrasse 18, 81825 Munich, Germany}

\begin{abstract} 

It was recently proposed that the Broad Line Regions (BLRs), hot photoionized  gas disks at r$\sim $(100-$10^{3}$)$\rm R_{S}$ ($\rm R_{S}$=$\rm 2GM_{BH}/c^2$) radii around Supermassive Black Holes (SMBHs) in galactic centers, contain an underlying more massive, low-turbulence, colder phase whose thermal and chemical state allows neutral atoms and molecules to exist in relative proximity to the central SMBH despite the intense UV radiation from the inner accretion disk. The spectral line emission from such neutral BLR gas disks providing far-field radiation backgrounds to SMBHs can allow new probes of Spacetime,  better-suited for precision strong gravity tests than those utilizing the continuum radiation from the  hotter, strongly MHD-turbulent, ionized accretion disks closer to the SMBHs that extend down to their innermost stable circular orbit. The neutral BLR gas disks are optimal far-field spectral line background sources of SMBHs since:  a) they are a generic feature of accreting SMBHs, b) provide the maximum line flux reaching  SMBHs with respect to all other spectral line emission sources in galactic centers, and c) their peak line luminosities are expected at IR wavelengths. The latter allows strong-lensing effects to remain observable near the BLR disk/SMBH equatorial plane, where  they are the strongest,  unaffected by dust and/or Compton-thick absorption from the outlying dust-rich dense gas tori found around  SMBHs at galactic centers. In this work we present a first application utilizing an actual BLR disk template as  constrained by observations, and examine the associated GR effects, and the observables that can be deduced from spectral line imaging observations in the future. These effects, and the associated observables pertain only to far-field BH spectral line radiation backgrounds unlike the continuum radiation BH backgrounds utilized by Event Horizon Telescope interferometric imaging. 

\end{abstract} 
  
\maketitle

\section{Introduction}
%
The Event Horizon Telescope (EHT), using Very Long Baseline Interferometry (VLBI) at mm wavelengths, has produced the first images of the shadows of supermassive black holes (SMBH) \cite{Akiyama_2019,EHT_M87_2,EHT_M87_3,EHT_M87_4,EHT_M87_5,EHT_M87_6,EHT_Sgr1,EHT_Sgr2,EHT_Sgr3,EHT_Sgr4,EHT_Sgr5,EHT_Sgr6,EHT_M87_7}. The capability to image the strongly-lensed continuum background brightness distribution around the BH and near the light-ring, i.e., the vicinity of the unstable photon orbits, has opened new avenues for probing the spacetime around black holes (BHs) and performing General Relativity (GR) tests. The shadow (size and shape) and the individual light-rings of various orders contain precious information on the spacetime's structure near BHs and the physical conditions of the BH's near-accretion environment \cite{Volkel:2020xlc,Glampedakis:2021oie,Glampedakis:2023eek,Gralla_2020,Younsi:2021dxe,Bauer:2021atk,Gralla:2020nwp,Lima:2021las,Medeiros:2019cde,Gralla:2019xty,Johannsen_2010,Olmo:2023lil}. 

The shadow of a SMBH, as the EHT images of M87* and Sgr A* demonstrated, consists of a bright ring of a near circular shape around a darker central region. The BH illuminating background is provided by the continuum radiation emanating from the close-in hot and highly ionized accretion disk (AD). To analyze such images and extract the sought-after spacetime characteristics, one must assume an AD emission model where the details of the AD astrophysics unavoidably enter into the modeling. Part of the AD continuum emission reaches the distant observer directly, while another part is scattered by, and outlines, the SMBH's light-ring. The combination of direct and scattered light produces the observed image of the shadow  \cite{Akiyama_2019,EHT_Sgr1}. The first part contains information on the spacetime geometry but also folds in the brightness distribution of the turbulent plasma disk that orbits the SMBH, while the second part, strongly lensed by the region near the light-ring, contains information on the unstable photon orbit itself, a spacetime feature of the SMBH vicinity. 

The AD in the immediate vicinity of the SMBH, especially the material extending down to the innermost stable circular orbit (ISCO), while it provides the radiation to outline the light-ring, it also has some unwanted characteristics. Indeed, with the ISCO being the disk region where emission is the brightest, but also close to the light-ring itself, direct emission from this particular disk region will inevitably $''$contaminate$''$ the radiation emanating from the light-ring regions. This can complicate the extraction of any underlying Kerr spacetime features vis-\'a-vis AD physics \cite{Gralla:2019xty,Glampedakis:2021oie,Ozel:2021ayr,Lara:2021zth}. 
A characteristic spacetime property of the photon orbit
is that the light-ring itself is comprised of many rings produced by rays circling the BH multiple times. Depending on the number of windings, light-rings of increasing order are produced with exponentially smaller thickness and brightness (under conditions of uniform illumination). Imaging of such rings, and comparison of their relative brightnesses, can reveal  BH spacetime structural characteristics \cite{Olmo:2023lil}, but unfortunately, these are even more strongly entangled with AD Astrophysics. The first reason, also mentioned earlier, is that the direct emission from the hot close-in AD will be superimposed on (and  $''$contaminate$''$) the faint signal from the higher order light-rings \cite{Gralla:2019xty}. The second is that these light-rings will be traced by rays emanating from different regions of the AD, where this SMBH illumination background has its own unique (spatially/time)-varying structural characteristics imprinted on its emergent radiation brightness distribution. The latter makes extracting the spacetime characteristics near SMBHs very difficult since such a (spatially/time)-varying disk brightness distribution is far from an ideal  (i.e. uniform and constant) illumination background \cite{Olmo:2023lil}. This is a major obstacle for extracting even simple spacetime parameters such as the precise size and shape of the SMBH's shadow \cite{Volkel:2020xlc,Gralla_2020,Younsi:2021dxe}.

Moreover, since astrophysical BHs are expected to be highly and even maximally rotating \cite{Bardeen:1970a, 1974ApJThorne}, spin-related metric characteristics will be there to be probed, and this can be done more effectively by utilizing the far field spectral-line rather than near-ISCO continuum illumination, which will be even closer to the light-ring \cite{PRD_companion}. A principal effect of spin in  Kerr BHs is to produce a spatial shift of the location of the light-ring with respect to the position of the BH and the BH-AD reference frame, as well as a deformation of  the light-ring shape towards non-circularity.  A continuum radiation background, as provided by the close-in SMBH ADs, will provide strong illumination of the light-ring, but at the same time it will obscure or confuse that light-ring with strong emission emanating directly from the ISCO areas.  The Kerr metric tests  enabled by spectral line illumination of BHs  by a neutral Broad Line Region (BLR$^{0}$)  gas disk \cite{ThiPap:2024}, are presented in greater detail elsewhere \cite{PRL_companion,PRD_companion}. The present work details the   BLR$^{0}$ properties  that make it the most efficient SMBH spectral line illumination source  in galaxies, while it extends our previous lensing model \cite{PRL_companion,PRD_companion} for the AD image to inclinations far from edge-on, and it is organized as follows:
 in Section~\ref{sec:II} we discuss the BLR$^{0}$  as a SMBH spectral line illuminator,  in Section~\ref{sec:III} 
 we present a first application using the most relativistic BLR currently known (in terms of its proximity to the SMBH) as a template for the AD illuminator, and present a more general model for the lensed by the SMBH image of the AD beyond the edge-on orientation. Finally,
 Section~\ref{sec:IV} contains  our conclusions. We use geometric units (G = c = 1), but for some equations, we have physical constants restored.

\section{A spectral line radiation background for SMBH$\rm \bf s$}
\label{sec:II}

The outer areas of the ADs around SMBHs encompass the so-called Broad Line Region (BLR) where hot ($\rm T_{kin}$$\sim $$10^4$\,K) and dense ($\rm n_{e}$=$10^{10}$-$10^{13}$\,cm$^{-3}$) gas is photo-ionized by strong ultraviolet (UV) radiation fields from the innermost AD regions closer to the SMBHs, and emits very broad ($\sim $few$\times $($10^3$-$10^4$)\,km\,s$^{-1}$) luminous recombination lines from H$^{+}$ and He$^{+}$ and other multiply ionized heavier elements \citep{Seyf43, Bald03, Pet06, Gas09, Czer11, Czer19, Bask14, Bask18, Fer20, Czer23}. 
Interferometric imaging of the H$^{+}$ recombination lines with GRAVITY yields ($\rm R_{in}$, $\rm R_{out}$)$\sim $($10^2$-$10^3$, $10^{3}$-$10^4$)\,$\rm R_s$ ($\rm R_s=2GM_{BH}/c^2$) for the BLR radii \citep{Gr18, Gr20, Gr21, Gr24}, while in some  cases extremely wide line widths  ($\sim $few$\times $$10^4$\,km\,s$^{-1}$) indicate BLRs  even closer to the central SMBH ($\rm R_{in}$$\sim $40\,$\rm R_s$) \citep{Bianchi:2019aor}. There is a new proposal that the hot photoionized BLR gas reservoirs studied until now (hereafter BLR$^{+}$)
are only a small fraction of the actual BLRs ($<$0.1\%), with massive ($\sim $$10^{5}$\,M$_{\odot}$), colder ($\sim $(1-2)$\times 10^3$\, K) neutral, dust-free, reservoirs (BLR$^{0}$), rich in neutral atoms and even molecules underlying the BLR$^{+}$\cite{ThiPap:2024}. This opens the possibility for atomic and molecular line emission from the BLR$^{0}$ gas reservoirs to act as effective spectral line illumination sources for the SMBHs in the centers of galaxies.

\begin{figure}[htbp]
\begin{center}
    \includegraphics[width=\columnwidth]{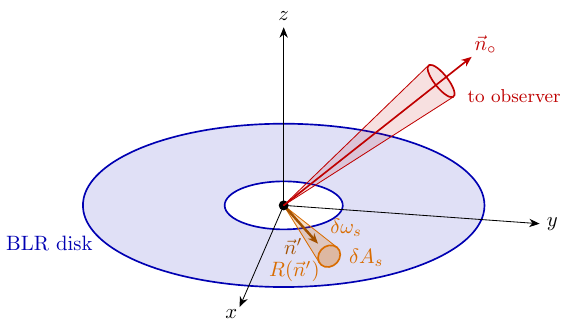}
 \caption{Schematic diagram of the BLR disk in the equatorial plane of the SMBH (black dot) and the quantities in Eq.~\eqref{eq:lumin1}: the direction $\vec{n}_{\circ}$ towards the observer, and a BLR source element $\delta A_s$ at distance $R(\vec{n}^{'})$ along the direction $\vec{n}^{'}$, which subtends the solid angle $\delta\omega_s$ at the SMBH.}
 \label{fig:disk_sketch5}
\end{center}
\end{figure}

The line luminosity emanating from the central SMBH, along the direction $\vec{n}_{\circ}$, because of its illumination
by the spectral line emission from the BLR can be expressed as:

\begin{equation}\label{eq:lumin1}
   L_{\nu}(\vec{n}_{\circ}) = \int _{\omega _{s}} \left[\frac{d\sigma(\vec{n}_{\circ} - \vec{n}^{'})}{d\omega^{'}}\right]\Delta F_{\nu}(\vec{n}^{'})d\omega^{'}  
\end{equation}

\noindent
where $\Delta $F$_{\nu}$($\vec{n}^{'}$) is the BLR line flux density reaching the SMBH from the direction $\vec{n}^{'}$, $\rm \omega _s $ is the 
solid angle size of the BLR spectral line source, as observed  from the SMBH position, and $d\sigma (\vec{n}_{\circ}- \vec{n}^{'})/d\omega ^{'}$
is the effective differential cross section of the SMBH (see \cref{fig:disk_sketch5})\footnote{Given the considerable distances of the BLRs from the central SMBH, a flat Spacetime is assumed for this first evaluation of the BLR$^{0}$ disk as a SMBH spectral line illuminator.}. The latter  parametrizes the strong-lensing $''$scattering$''$ effects near the SMBH in a simple fashion (to be analyzed rigorously using null geodesics ray-tracing  and gravitational lensing in Section~\ref{sec:III}). The BLR line flux density $\Delta $F$_{\nu}$($\vec{n}^{'}$) emanating from a solid angle source element $\delta \omega_s$ and reaching the location of the SMBH, for the optically thin case,  can be expressed as:

\begin{equation}\label{eq:DeltaF}
\Delta F_{\nu}(\vec{n}^{'}) = \int _{\delta \omega _s} \left[\int_{0}^{s(\vec{n}^{'})} j_{\nu}(s^{'}) ds^{'}\right]d\omega
\end{equation}

\noindent
where $s(\vec{n}^{'})$ is the source size along the direction $\vec{n}^{'}$, and 

\begin{equation}\label{eq:jnu}
j_{\nu}(s^{'})=\frac{h \nu _{ul}}{4\pi} n_u(s^{'}) A_{ul} \phi (\nu; s^{'}),     
\end{equation}

\noindent
is the source emissivity function, with $\nu _{ul}$ the line rest-frame frequency, $A_{ul}$ the Einstein coefficient
of the transition,  $\rm n_{u}$ is the number density of the systems (neutral atoms, molecules) in the upper (u)
energy level, and $\phi(\nu; s)$ is the local line profile ($\int_{line} \phi (\nu; s)d\nu$=1). From Eqs.~\eqref{eq:DeltaF} and \eqref{eq:jnu}
we obtain:

\begin{eqnarray}
\Delta F_{\nu}(\vec{n}^{'}) &=& \frac{h\nu _{ul}}{4\pi } A_{ul} \Phi (\nu; \vec{n}^{'}) \int_{\delta \omega_s} \left(\int_{0}^{s(\vec{n}^{'})} n_u(s^{'})ds^{'}\right) d\omega \nonumber \\
&=&  \frac{h\nu _{ul}}{4\pi } A_{ul} \Phi (\nu; \vec{n}^{'}) \frac{\Delta N_{u}(\vec{n}^{'})}{R^2(\vec{n}^{'})} 
\end{eqnarray}

\noindent
where $R(\vec{n}^{'}$) is the distance of the BLR$^{0}$ volume element from the SMBH in the direction $\vec{n}^{'}$, 
$\Phi (\nu; \vec{n}^{'})$=$\Delta N_u ^{-1}$$\int _{\delta {V_s}(\vec{n}^{'})} n_u\, \phi(\nu, s)dV $
the $n_u$-weighted line profile, and $\Delta N_u(\vec{n}^{'})$ the total number of atoms/molecules in the upper energy level,
contained within the source volume element $\delta V_s(\vec{n}^{'})$=$\delta A_s(\vec{n}^{'})s(\vec{n}^{'})$:

\begin{equation}
    \Delta N_u(\vec{n}^{'}) = \frac{g_u}{Z(T_{kin})} e^{-E_u/k_B T_{kin}}\left[\frac{\Delta M_H(\vec{n}^{'})}{[X/H]\, \mu\, m_H}  \right]
\end{equation}

\noindent
where $\rm g_u$ is the degeneracy factor for the upper energy level $E_u$, $Z(T_{kin})$  the corresponding partition function 
(local thermodynamic equilibrium -LTE- assumed), [X/H] the abundance of the element (ion, neutral atom, molecule) emitting
the particular spectral line   (=1/2 for H$_2$ lines in purely molecular gas),  $\mu $ the mean molecular weight, and $\Delta M_H(\vec{n}^{'})$ the corresponding hydrogen gas mass. Thus from Eq.~\eqref{eq:lumin1}:

\begin{eqnarray}
    L_{\nu}(\vec{n}_{\circ}) = c\int _{\omega _{s}} \left[\frac{d\sigma(\vec{n}_{\circ} - \vec{n}^{'})}{d\omega^{'}}\right] \Phi (\nu; \vec{n}^{'}) \frac{\Delta M_H(\vec{n}^{'})}{R^2(\vec{n}^{'})} d\omega^{'}
\end{eqnarray}

\noindent
where the factor $c=c(\nu _{ul}, g_u, A_{ul}, E_u, [X/H], T_{kin}) $

\begin{equation}
    c =\frac{h\nu_{ul}}{4\pi} 
    \left(\frac{g_u A_{ul} e^{-E_u/k_BT_{kin}}}{Z(T_{kin})}\right)\frac{1}{[X/H]\mu \, m_H},
\end{equation}

\noindent
encodes the specifics of the spectral line used, and the thermal and chemical states  of the gas via the dependence on
$\rm T_{kin}$ and [X/H] (for non-hydrogen lines) respectively.

Besides a massive BLR$^{0}$, the next most SMBH-proximate  (neutral-atom/molecule)-rich 
gas reservoirs with substantial mass  in AGN are outer tori/disks (t/d) 
with $M_{t/d}$$\sim$($10^5$-$10^7$)\,$M_{\odot}$, $\rm R_{t/d}$$\sim $(5-30)\,pc \citep{Combes19, Bur21}. 
   For $M_{blr}$$\sim $($10^4$-$10^5$)\,$\rm M_{\odot}$ \citep{ThiPap:2024}, at 
  $R_{blr}$$\sim $(100-$10^3$)\,$R_s$$\sim $($10^{-3}$-$10^{-2}$)\,pc (for a $M_{BH}$=$10^8$\,$M_{\odot}$)
and a (torus/disk)-like neutral-atomic/molecular gas reservoir at  $\langle R_{t/d}\rangle $=20\,pc
with typical $M_{t/d}$$\sim $$6\times 10^5$\,$M_{\odot}$ \citep{Bur21}, it~is\footnote{We assume $\Delta R/R\ll 1 $ disk/tori
distributions for simplicity, thus replacing $R(\vec{n}^{'})$ with the $\langle R \rangle$ value for each reservoir.}:

\begin{eqnarray}
  r_L &=&  \frac{L_{\nu,blr}(\vec{n}_{\circ})}{L_{\nu, t/d}(\vec{n}_{\circ})} = \frac{c_{blr}}{c_{t/d}}\left(\frac{R_{t/d}}{R_{blr}}\right)^2
    \frac{M_{blr}}{M_{t/d}} \times \\ &\times& \nonumber
    \left[\frac{\int _{\omega_{blr}} [\frac{d\sigma (\vec{n}_{\circ}-\vec{n}^{'})}{d\omega^{'}}]\Phi_{blr}(\nu; \vec{n}^{'}) f_{blr}(\vec{n}^{'})d\omega^{'}}{\int _{\omega_{t/d}} [\frac{d\sigma (\vec{n}_{\circ}-\vec{n}^{'})}{d\omega^{'}}]\Phi_{t/d}(\nu;  \vec{n}^{'}) f_{t/d}(\vec{n}^{'})d\omega^{'} } \right]
\end{eqnarray}

\noindent
where we set $\Delta M(\vec{n}^{'})$=$M f(\vec{n}^{'})$, for the two SMBH spectral line illuminator gas reservoirs, with $M$
 the total gas mass, and $f(\vec{n}^{'})$ a normalized mass angular distribution function ($\int _{\omega_s} f(\vec{n}^{'})d\omega^{'}$=1), 
 expected to be similar for the two nearly axisymmetric gas reservoir distributions around the SMBHs (if anything $f _{blr}(\vec{n}^{'})>f _{t/d}(\vec{n}^{'})$ for the more compact BLR reservoirs).  The excitation-weighted line profiles $\Phi (\nu; \vec{n})$, for a line assumed excited in both reservoirs (see comments that follow), are set by Keplerian velocity fields plus local turbulence. However  only the turbulence-created component of the line profile  will be $''$visible$''$ at the SMBH position. The similar turbulent velocity dispersion 
 ($\sigma_V$$\sim $(100-150)\,km\,s$^{-1}$) for both reservoirs \citep{Combes19, ThiPap:2024} will yield similar  $\Phi(\nu; \vec{n}^{'})$.
 Hence, for a common $d \sigma (\vec{n}_{\circ}-\vec{n})/d\omega$ (set by GR physics), it is the $M/R^2$ term
 that sets $r_{L}(\vec{n}_{\circ})$$\sim $$6.6\times (10^4-10^7)$,  {\it making the BLR$^{0}$  the most effective spectral-line illumination source of SMBHs available in galactic centers.}

Furthermore the extraordinarily high densities and special thermal and chemical conditions  in the BLR$^{0}$ are unlike any in the more distant neutral-atomic/molecular gas reservoirs in AGN (e.g. the disk/tori at R$\sim $(5-20)\,pc, n$\sim $($10^5-10^6$)\,cm$^{-3}$, $\rm T_{kin}$$\sim$(30-100)\,K). This enables the LTE excitation  of lines in the BLR$^{0}$ that remain un-excited in all other gas reservoirs (apart from compact regions near O, B stars, the Photon Dominated Regions).

Another distinct advantage of the BLR$^{0}$ providing a SMBH spectral line illumination background is its expected  weak continuum at IR wavelengths that would then make its radiation dominated by spectral line emission. This is due to the sublimation of interstellar dust in the BLR \citep{Czer11, Bask18}, rendering its expected thermal continuum from interstellar dust very faint. Nevertheless, point-source IR continuum will be present from inner hotter accretion disk. This, together with the pure spectral line emission of the cooler dustless BLR$^{0}$, may allow high precision spectral-continuum relative phase calibration of future IR interferometric images of the strongly-lensed line brightness distributions near the SMBHs \citep{Gr20, PRD_companion}.

The peak-luminosity BLR$^{0}$ lines will be at IR frequencies \cite{ThiPapKP25}, allowing strong-gravity lensing effects to be observable (and eventually imaged)  close to the AD plane of the SMBHs where they are the strongest  \citep{Kost24, PRL_companion,PRD_companion}, unaffected by the  dust-rich and often Compton-thick gas reservoirs located beyond the SMBHs in galactic centers (which strongly absorb the optical/UV/X-ray BLR$^{+}$ lines). The issues regarding the expected peak of the BLR$^{0}$ Spectral Line Energy Distributions (SLEDs) are discussed in detail in the (astrochemistry/thermal)-state paper \cite{ThiPapKP25}, however the basic premise is rather simple, provided one takes into account the expected BLR$^{0}$ gas temperatures of 
$\rm T_{kin}$$\sim $(1500-2000)\,K (which ensure dust sublimation e.g. \citep{Bask18}). The spectral line brightness is:

\begin{equation}\label{eq:In}
    I_{\lambda }(\vec{n})=S_{\lambda_{ul}} (T_{ex}) \left(1-e^{-\tau(\lambda; \vec{n})}\right), 
\end{equation}

\noindent
where $\tau(\vec{n}; \lambda)$=$\tau_{\lambda_{ul}}\Phi (\lambda; \vec{n})$ is the line optical depth,  and

\begin{equation}\label{eq:Sn}
S_{\lambda_{ul}} (T_{ex})=\frac{2hc^2}{\lambda^5}\left(\frac{1}{e^{hc/(\lambda_{ul} k_BT_{ex})}-1}\right),
\end{equation}

\noindent
the source function for a spectral line with a wavelength $\lambda_{ul}=hc/E_{ul}$, and excitation temperature
$T_{ex}\leq T_{kin}$. From Eq.~\eqref{eq:In} is obvious that the maximum 
line brightness is achieved when: a) the spectral line is emitted under LTE, $T_{ex}(\vec{n})$=$T_{kin}(\vec{n})$ everywhere within the source,  and b) the line is optically thick 
($I_{\lambda }(\vec{n})$$\sim $$S_{\lambda_{ul}} (T_{ex}(\vec{n})) $). The optimal spectral lines would then be simply
those whose source function is maximum, i.e. whose wavelengths are the closest to the formal maximum of the Planck function in Eq.~\eqref{eq:Sn}: $\lambda _{max}$$\sim $$2.9\,(T/K)^{-1}\,mm$.
 For the expected BLR$^{0}$ gas temperatures its SLEDs will have a maximum
 at $\lambda _{ul}\sim (1.5-2.9)\,\mu m$, i.e. at near-IR wavelengths. This is a particularly
 rich part of the BLR$^{0}$ SLEDs, with many neutral atomic and molecular gas 
 lines available \citep{ThiPapKP25}.
 
Summarizing, the BLR$^{0}$ with its special geometry of a thin gas disk located beyond the 
 immediate vicinity of the SMBH (where extreme curvature strongly entangles AD
 continuum emission astrophysics with GR effects), but close enough to yield the highest possible illumination
 flux with respect to other spectral line sources in galactic centers, 
can be an optimal far-field spectral line illuminator of SMBHs. The most luminous BLR$^{0}$  lines are
expected at near-IR wavelengths, with weak in-situ dust continuum as dust is sublimated, 
facilitating a nearly pure line emission SMBH illumination. At IR wavelengths the strong-gravity 
lensing  features will be visible through the galactic interstellar dust and often Compton-thick absorption
 expected  from the gas/dust tori beyond the SMBH-(BLR-disk) equatorial plane. These attributes,  along with a weak, long-term, line variability 
 and near-Keplerian velocity fields (unlike the BLR$^{+}$  often having outflows), make the BLR$^{0}$ spectral 
 line radiation fields well-suited for studying, and eventually imaging, the special geometric effects in the Spacetime
 near SMBHs  against unconfused radiation backgrounds~\cite{PRL_companion, PRD_companion}.

\section{A first application}
\label{sec:III}

The previous treatment of the SMBH illumination by an axisymmetric BLR$^{0}$  as a mere scattering effect
was meant to demonstrate, in the simplest possible way, the advantage of the BLR$^{0}$
in providing large line fluxes to the central SMBHs with respect to other possible spectral line sources.
It cannot be used to  model detailed GR effects near SMBHs, with one of the most important ones
being the   modification of the incident $\Phi (\nu; \vec{n}^{'})$ line
profile by strong  lensing effects,  for  $\vec{n}$ directions lying  on or near the BLR
disk and the SMBH equatorial plane \cite{PRL_companion}.

We  will now continue with a first application of spectral line illumination 
of a SMBH from a BLR  disk, using the full ray-tracing techniques already
laid out in previous work \cite{Kost24}. 
The optically thin assumption is adopted (line  optical
depths: $\tau (\vec{n}; \nu)$$\ll $1), which remains
applicable even for BLR$^{0}$ lines with significant optical depths through the so-called
{\it effectively optically thin} approximation. Indeed, unlike what has been stated in the past (e.g. \citep{Fuerst_2004}), 
the Sobolev approximation does apply for the macro-turbulent gas velocity fields
like those in  the BLR$^{0}$ where $\rm \Delta V_{turb}$$\sim  $(60-100)\,km\,s$^{-1}$ \citep{Bald04, Och24, Och25}, 
far exceeds the thermal velocities $\rm \Delta V_{th}(T_{kin})$$\sim $(5-6)\,km\,s$^{-1}$
(for $\rm T_{kin}$=(1500-2000)\,K). Furthermore
even when these velocity fields are not ordered (as  assumed in the original Sobolev approximation),
but turbulent, the  approximation remains applicable,  even for modest
velocity gradients \citep{Oss97, Oss02}. Such media are called {\it effectively}
optically thin, with the radiative interaction between gas cells, and the
corresponding absorption, remaining local. In such cases the optically thin
solution of the radiative transfer equation still applies, after replacing 
$A_{ul}\rightarrow \beta _{ul}(\vec{n}; \nu) A_{ul}$, where

\begin{equation}
    \beta _{ul}(\vec{n}; \nu) = \frac{1-e^{-\tau (\vec{n}; \nu)}}{\tau(\vec{n}; \nu)}
\end{equation}

\noindent
is the local escape probability of the spectral line radiation along
the direction $\vec{n}$, at frequency $\nu $, with the expression for 
the locally-generated optical depth given by:

\begin{eqnarray}
    \tau (\vec{n}; \nu ) &=& \frac{c^2 g_u A_{ul} n_l(\vec{r}_{\nu}) }{8\pi g_l \nu_{ul}^3}\left[\frac{c}{\vec{n} \cdot \vec{\nabla}(\vec{n}\cdot \vec{u})}\right]_{\vec{r}_{\nu}}\\ &\times& \nonumber
    \left(1-e^{-h\nu _{ul}/k_BT_{ex}(\vec{r}_{\nu})}\right)
\end{eqnarray}
where $\nu _{ul}$ is the central line frequency, $n_l$ the number
density of the atoms/molecules at the lower energy level,  $g_u, g_l$ are the degeneracy factors of the upper and
lower energy levels,  $\left[\vec{n} \cdot \vec{\nabla}(\vec{n}\cdot \vec{u})\right]_{\vec{r}_{\nu}} $ is the 
velocity field gradient along the line of sight $\vec{n}$ at the position $\vec{r}=\vec{r}_{\nu}$ responsible for
the emission at the frequency $\nu $ of the  line profile arising from the entire emitting volume of the source\footnote{In the macro-turbulent/Sobolev
approximation a 1-1 correspondence exists between emission at a particular frequency  and a position within the source, with
the total line profile thus reflecting the velocity field over the entire source (unlike the thermal-motions
 generated line profiles).}.

 Thus even for large optical depths,  line emission emanates from  the entire BLR$^{0}$ volume 
 rather than from only outer $\tau $$\sim $1 emission surface layers\footnote{Nevertheless the proportionality factor between
$I_{\nu}$ and the local density is then no longer straightforward because of the 
 $\beta (\nu; \vec{n})$.}. Besides the computational simplicity in radiative transfer calculations, this volumetric
sampling of the gas velocity field by line emission is important when considering the corresponding (GR-lensing)-modified BLR line profiles 
seen by a distant observer \cite{PRD_companion}.

\subsection{Accretion disk model, ray-tracing and  SMBH-lensed images} 
%

We will now consider the BLR of the SMBH in NGC\,3147, an AGN chosen for detailed thermal/chemical gas states and spectral line intensity models \citep{ThiPapKP25}, whose BLR disk characteristics  have been determined using HST observations  \cite{Bianchi:2019aor,Bianchi:2022ynv}. It is currently the most relativistic BLR known observationally in terms of its proximity to the central SMBH, with $R_{in} = 200M$ and  $R_{out}=650M$. Here we must note that these were determined using BLR$^{+}$ spectral lines, thus the actual BLR$^{0}$ may extend further out. In line with the restriction for the disk that $H(R)/R\approx(1,5,10)\%$, we will assume the disk to extend between $-20M<z<20M$. We also assume a density profile for the gas, which is also our local rest-frame emissivity $j_0$, that follows the law 
\be
j_0(r,\theta)=j_0\left(\frac{r}{R_{in}}\right)^{-p}\exp(-\kappa|\cos\theta|), 
\ee 
where $p=2.5$, $R_{in}=200M$, and $\kappa=10$. 
We have mentioned that the velocity profile of the disk is essentially Keplerian at that distance from the BH. A profile that is commonly used in the literature is,
\begin{equation}
v^{\phi}=\left(\frac{\sqrt{M}}{(r\sin\theta)^{3/2}+a\sqrt{M}}\right),
\label{eq:velocityprofSL}
\end{equation}
with $M$ and $a$ being the mass and spin of the BH, which indeed describes an almost Keplerian disk. These are typical choices in the literature \cite{Younsi2012,Fuerst_2004,Fuerst_2007}. However, once more line imaging data become available for the BLR$^{+}$ using near-IR
interferometry (e.g. \citep{Gr21, Gr20, Gr24}), and the BLR$^{0}$ \citep{ALMA_2040}, we will use line emission distributions 
 informed by astro-chemistry/thermal ISM physics  models of the neutral/molecular gas in the BLR$^{0}$ \citep{ThiPap:2024}. 
 This will allow a wider range of applications of spectral line radiation backgrounds for BHs at galactic centers in the future,
{\it using a multiplicity of IR-bright lines, and their corresponding brightness distributions on the BLR disks.}

For the purposes of this study, we assume an emission line at a rest frame frequency $\nu_0$, with the emitting gas having  $\Delta V_{\rm turb}=150 {\rm km ~s^{-1}}$, and a corresponding line emissivity distribution of the form, 
\be 
j(r,\theta)=\frac{j_0(r,\theta)}{4\pi} \frac{\exp\left[-\frac{(\nu-\nu_0)^2}{2\sigma^2}\right]}{\sqrt{2\pi}\, \sigma},
\ee
with $\sigma=5\times10^{-4}\nu_0$, while the disk is optically thin in the assumed frequency $\nu_0$. As discussed earlier for the 
macro-turbulent BLR$^{0}$ the lines are effectively optically thin. This is the case even if locally and within the thermal-motions-dominated-gas cells, line optical depths can be: $\tau _{ul}\gg 1$, (effectively $j_0(r, \theta)$=$\beta _{ul}(\nu_{0}) j_{ul}(r, \theta)$
where $j_{ul}(r, \theta)$ is the actual line emissivity for the transition $u\rightarrow l$ and $\beta_{ul}$ the 
corresponding escape probability averaged over 4$\pi$). As already mentioned in the companion work \citep{PRD_companion}, the BLR$^{0}$ is
expected to be a line-rich region, and astro-chemical modeling will yield specific line emissivity functions  to be used in the
future.
 
The ray-tracing follows the procedure detailed in \cite{Kostaros_2022,Kost24}. Along the light-rays we integrate the equation of radiative transfer, expressed in terms of the Lorentz Invariant intensity $\mathcal{I}_\nu=I_\nu/\nu^3$, given by \cite{Younsi2012,Fuerst_2004,Fuerst_2007},
\begin{equation}
    \frac{d\mathcal{I}_\nu}{d\lambda}=\gamma^{-1}\left(\frac{j_0}{\nu^3_{0}}\right),
\end{equation}
where $\gamma=\nu/\nu_0$, with $\nu$ being the frequency and $"0"$ indicates quantities in the local rest frame of the gas. This form of the radiative transfer equation assumes zero absorption along the geodesic. We calculate along any null geodesic the specific intensity
\begin{equation}
\begin{split}
    dI_\nu&=d\mathcal{I}_\nu \nu_{obs}^3=\gamma^{-1}\left(\frac{j_0}{\nu_0^3}\right)\nu^3_{obs}d\lambda\\
    &=\gamma^2 j_0 d\lambda,
\end{split}
\end{equation}
which gives the contribution to the specific intensity from every fluid element along that geodesic \cite{Fuerst_2004}. The bolometric specific intensity then is, 
\begin{equation}
    dI=I_\nu d\nu.
\end{equation}
Throughout our calculations, instead of the specific intensity $I_\nu$ and the corresponding frequency $\nu$, we will be using the specific intensity in terms of the photon energy $I_E$, and the emitted spectra will be given in terms of the energy $E/E_0$. Finally, from the specific intensity, one calculates the specific flux by integrating the solid angle over which the source is viewed, 
\begin{equation}
    F_E=\int I_Ed\Omega,
\end{equation}
where, the solid angle on the observer's screen is 
\begin{equation}
    d\Omega=\frac{db d\alpha}{D^2},
\end{equation}
where $D$ is the distance from the observer to the BH, while $b$ and $\alpha$ are the impact parameters on the observer's screen with respect to the BH (the impact parameters are related to the $\phi$ and $\theta$ momenta of the photons \cite{Bardeen:1973tla}). We express these impact parameters in units of the mass of the BH and $db d\alpha$ is the size of our screen's pixels. 

We use Kerr BHs, rotating either at the Thorne limit with $a=0.998M$ and $M=1$ \cite{1974ApJThorne}, or non-rotating with $a=0$\footnote{For NGC 3147, the BH spin is unconstrained.}. The BLR disk lies on the equatorial plane of the BH, while the observer is placed at  $\theta_0=20^{\circ}, 45^{\circ}, 70^{\circ}$, and $90^{\circ}$ with respect to the BH axis of rotation. Based on the observations of the BLR in NGC\,3147 \cite{Bianchi:2019aor}, the angle between the observer and the axis of symmetry of its BH/BLR system is $\approx23^{\circ}$. This is within  the range of inclinations we explore for the various lines of sight and corresponding lensing effects. The expected IR-luminous BLR$^{0}$ lines \cite{ThiPap:2024, ThiPapKP25} (and the corresponding strong-gravity spectral and spatial features) {\it can remain accessible even for lines of sight close to the SMBH/BLR-disk plane,} as IR radiation fields will be weakly attenuated by the dust-rich, often Compton-thick gas of the outer tori around BHs in galactic centers.

\subsection{The full image of the disk and the BH shadow}
%
\begin{figure*}[htbp]
\begin{center}
\includegraphics[width=0.22\textwidth]{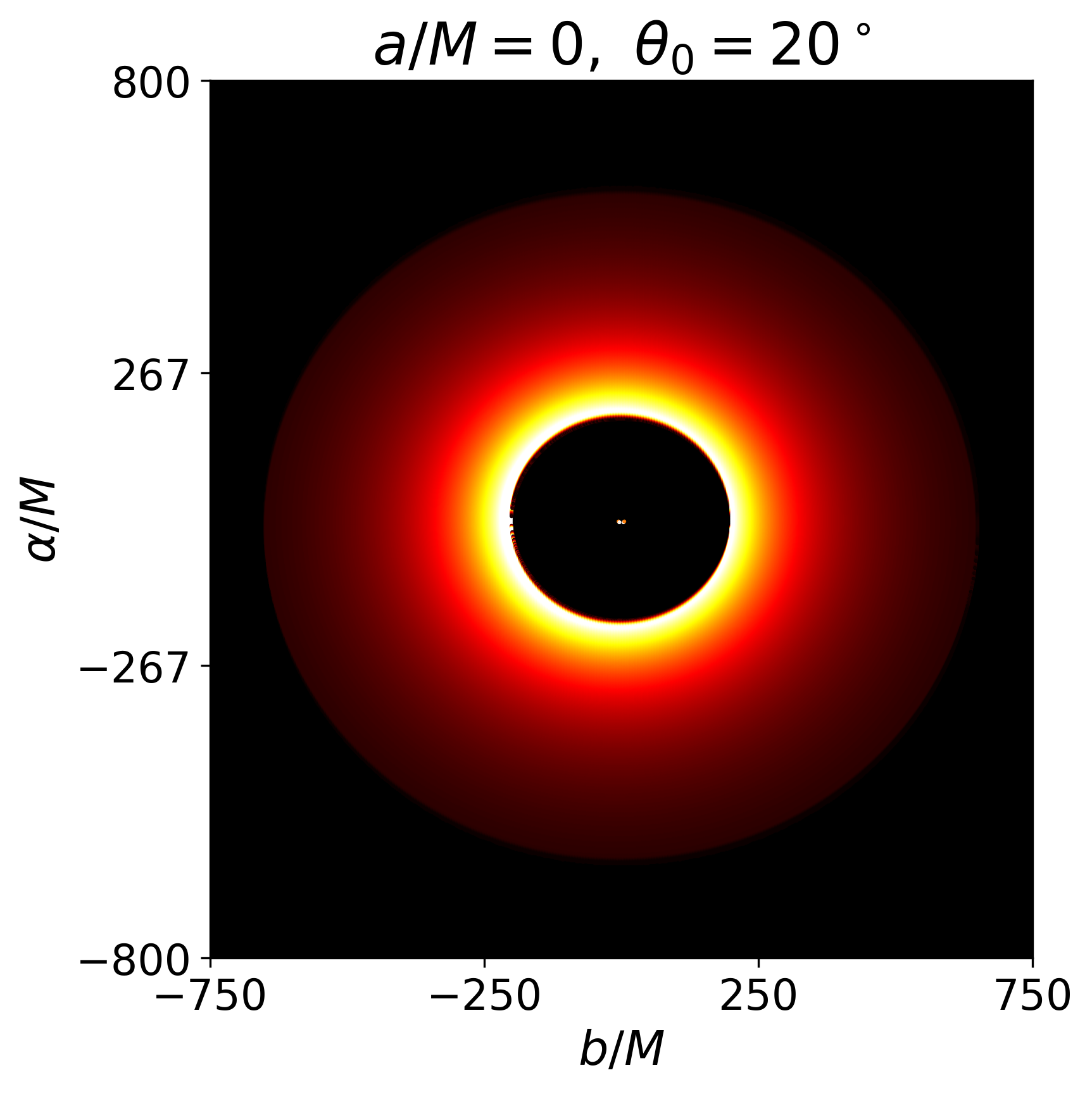}
\includegraphics[width=0.22\textwidth]{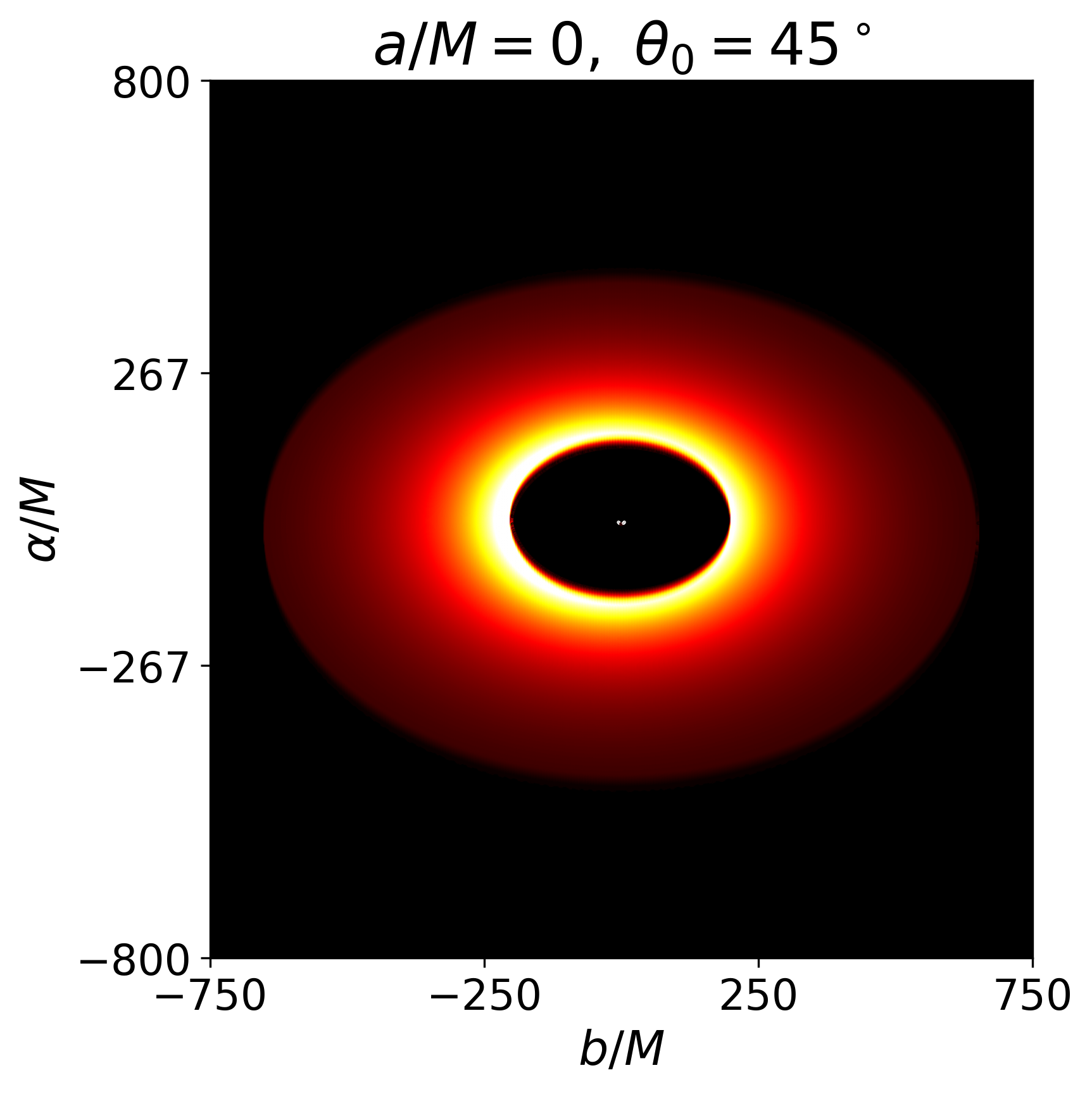}
\includegraphics[width=0.22\textwidth]{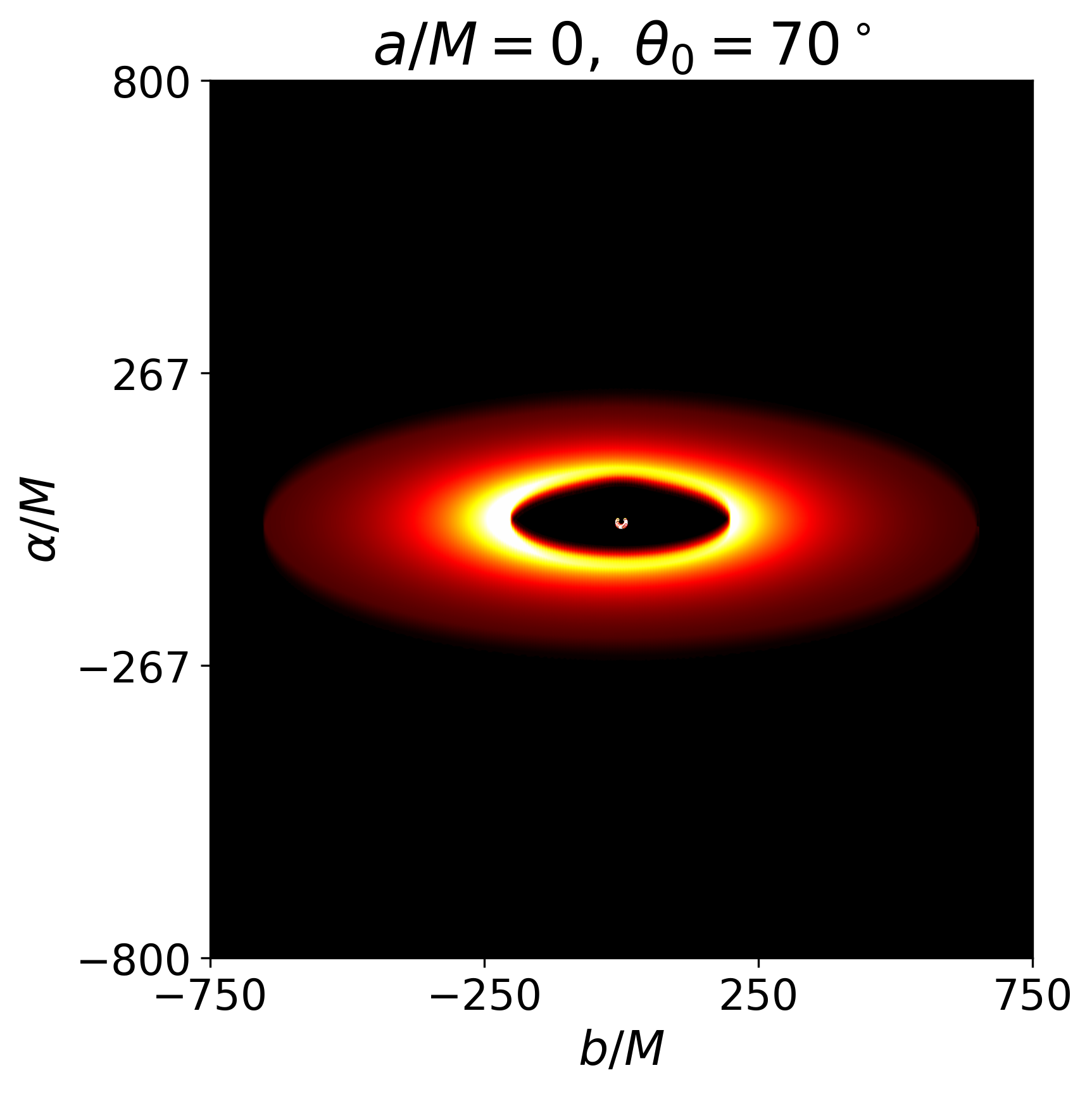}
\includegraphics[width=0.22\textwidth]{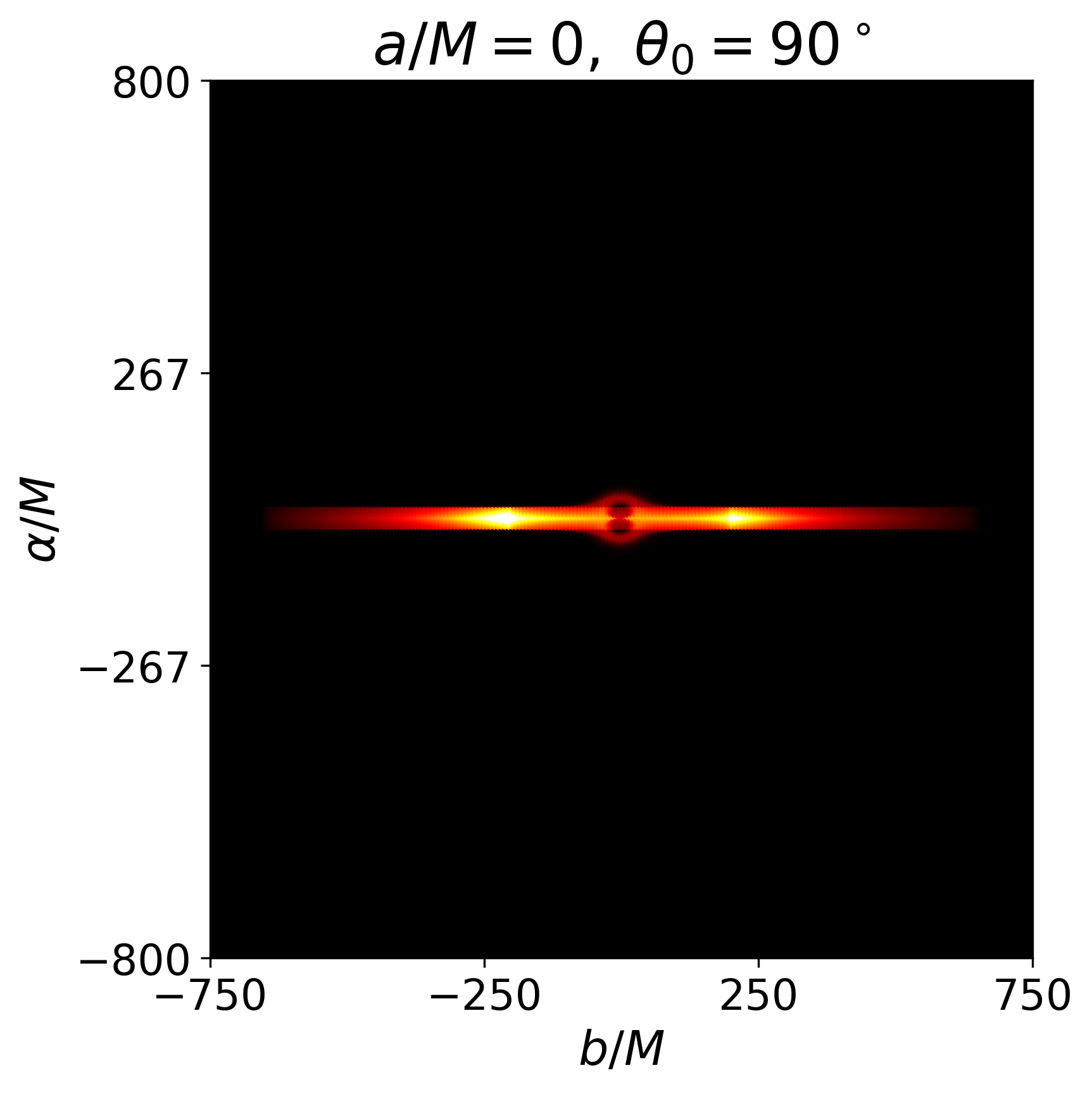}

\includegraphics[width=0.22\textwidth]{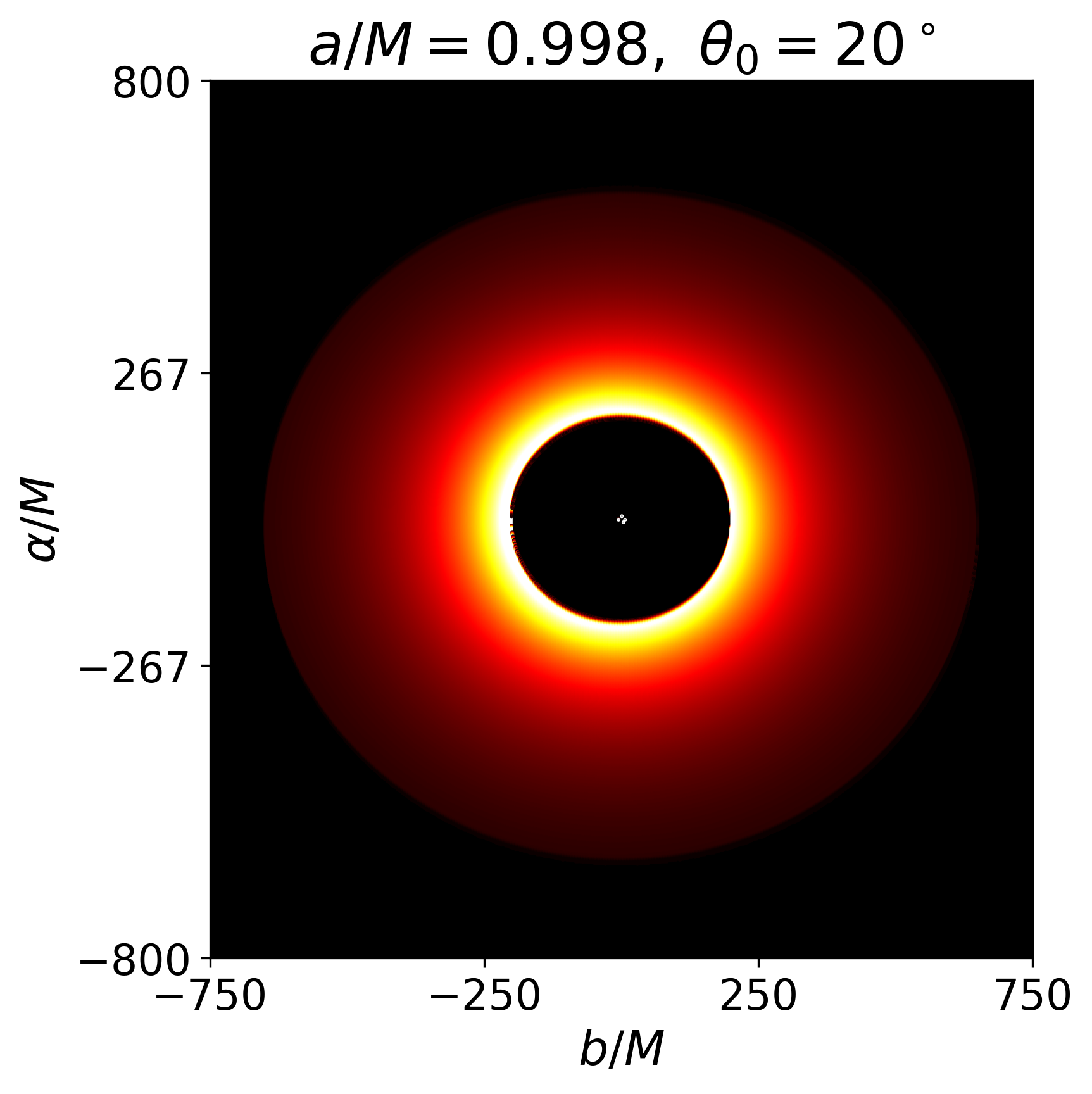}
\includegraphics[width=0.22\textwidth]{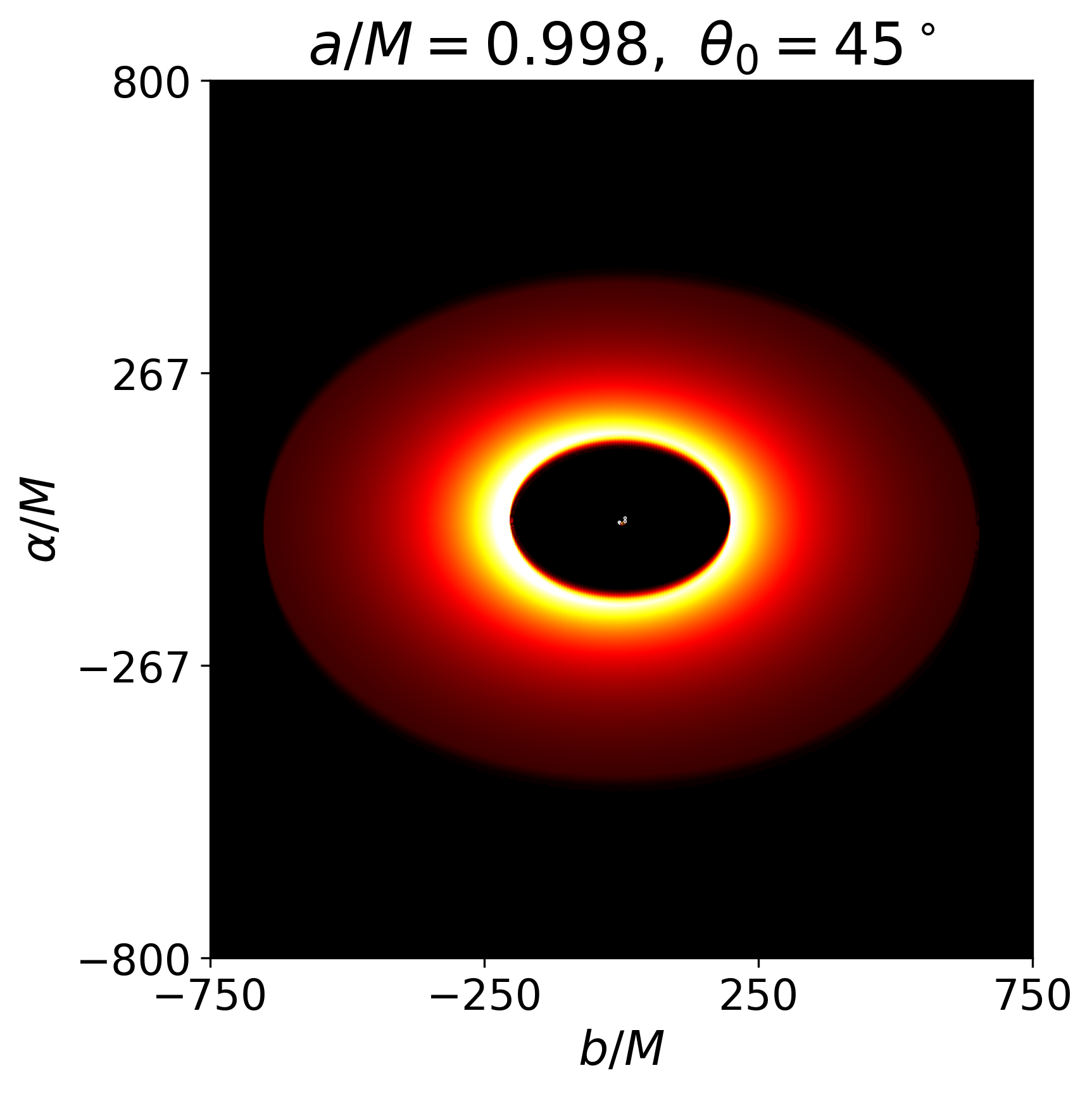}
\includegraphics[width=0.22\textwidth]{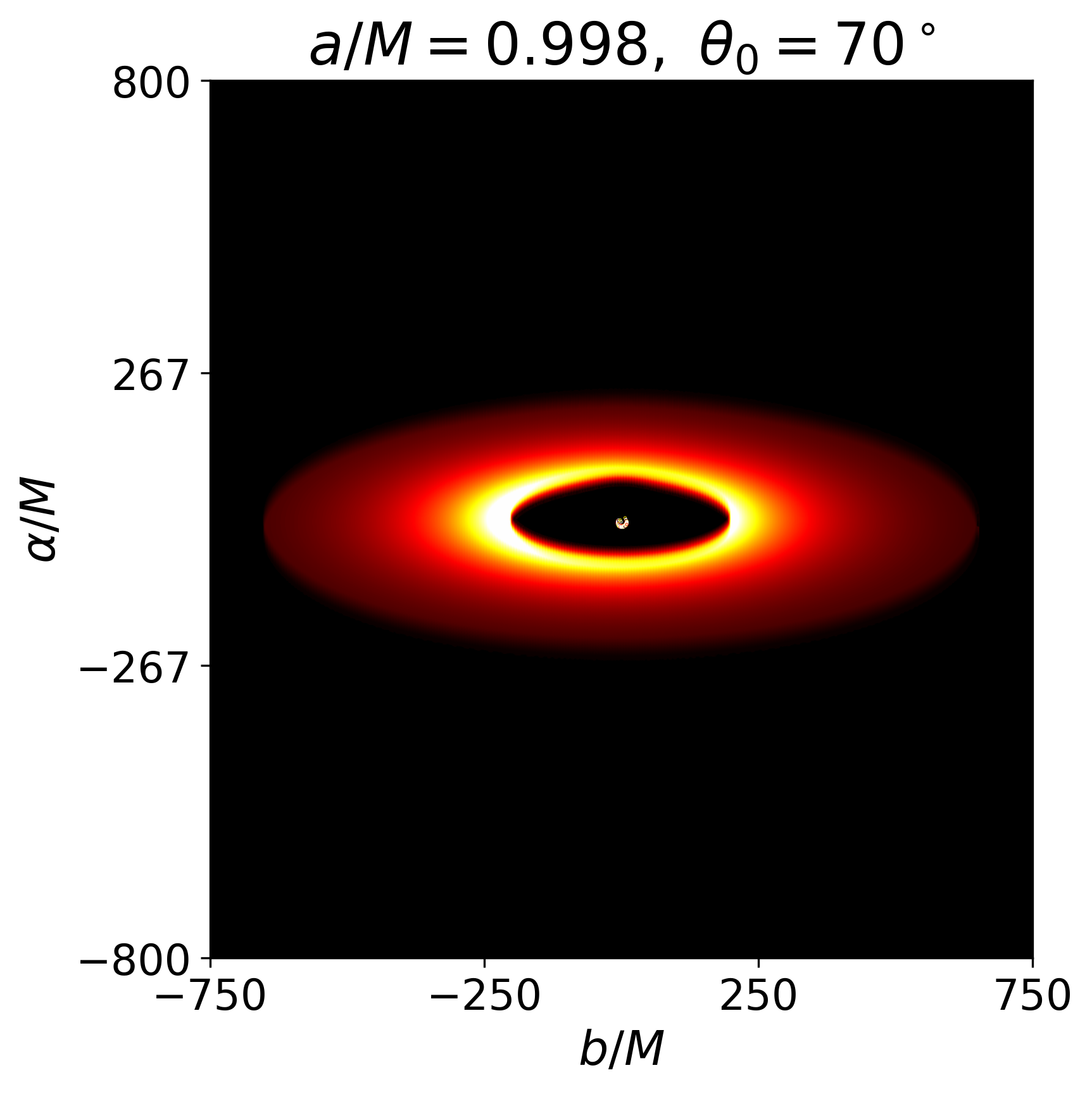}
\includegraphics[width=0.22\textwidth]{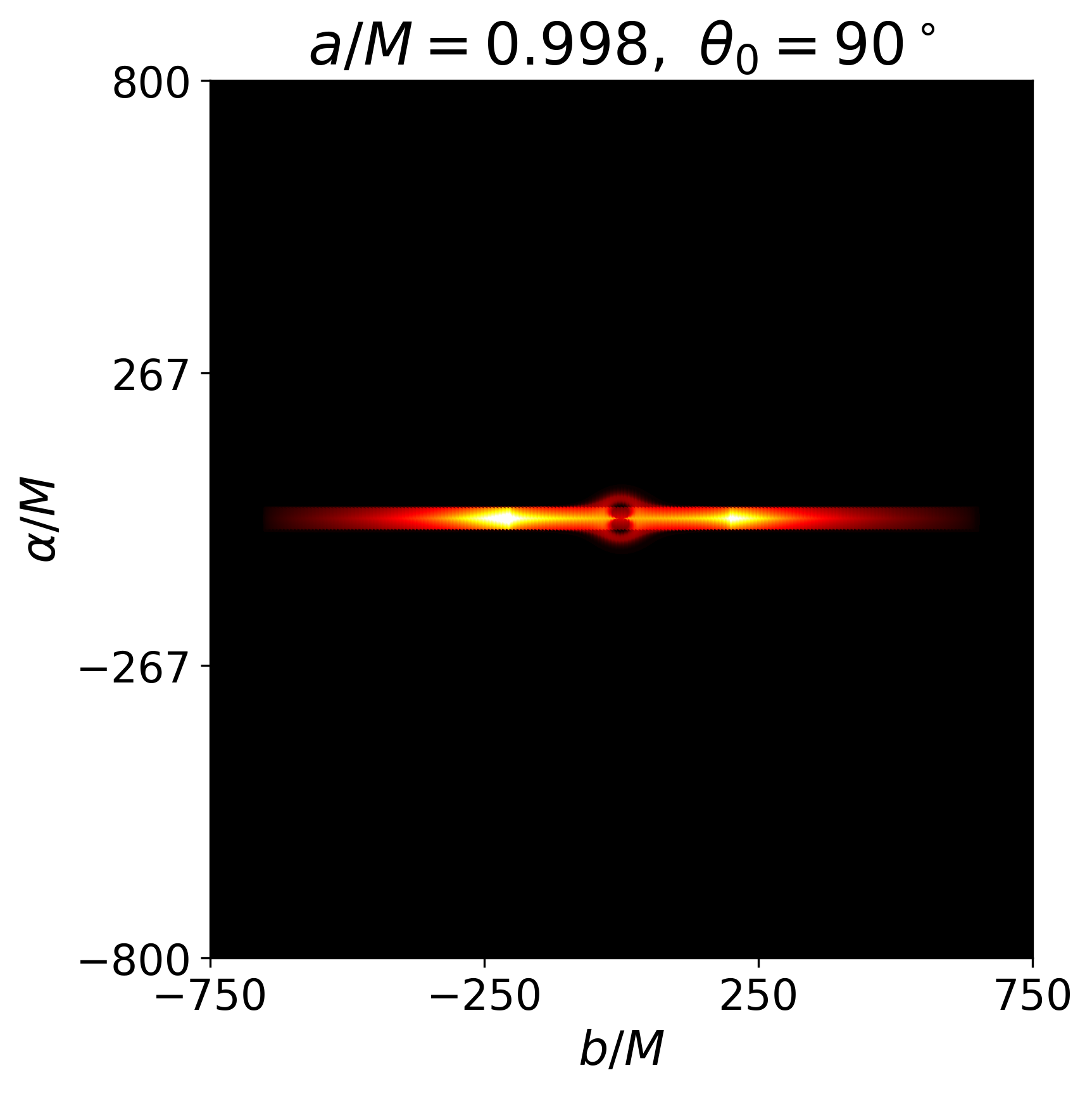}

\includegraphics[width=0.22\textwidth]{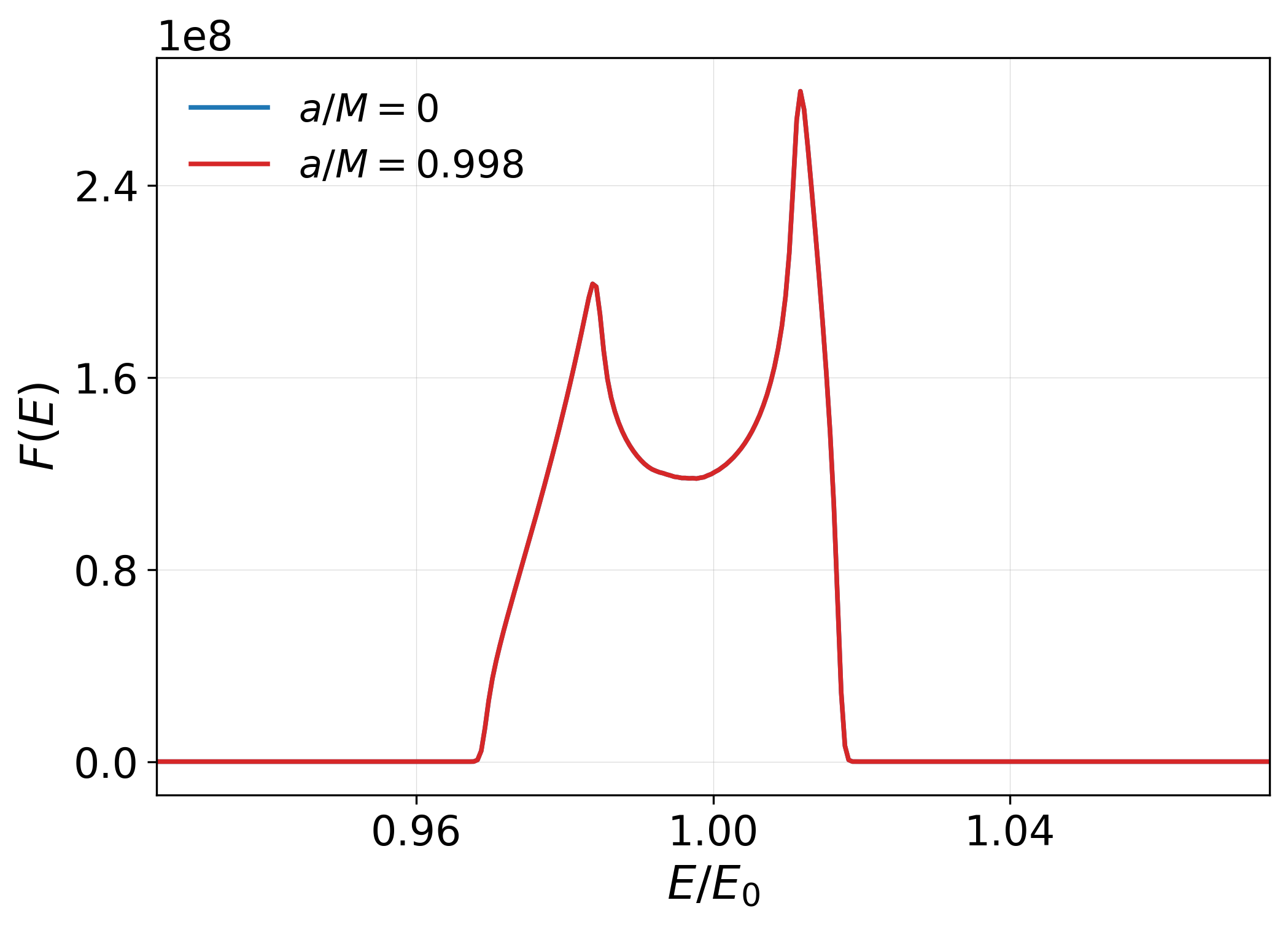}
\includegraphics[width=0.22\textwidth]{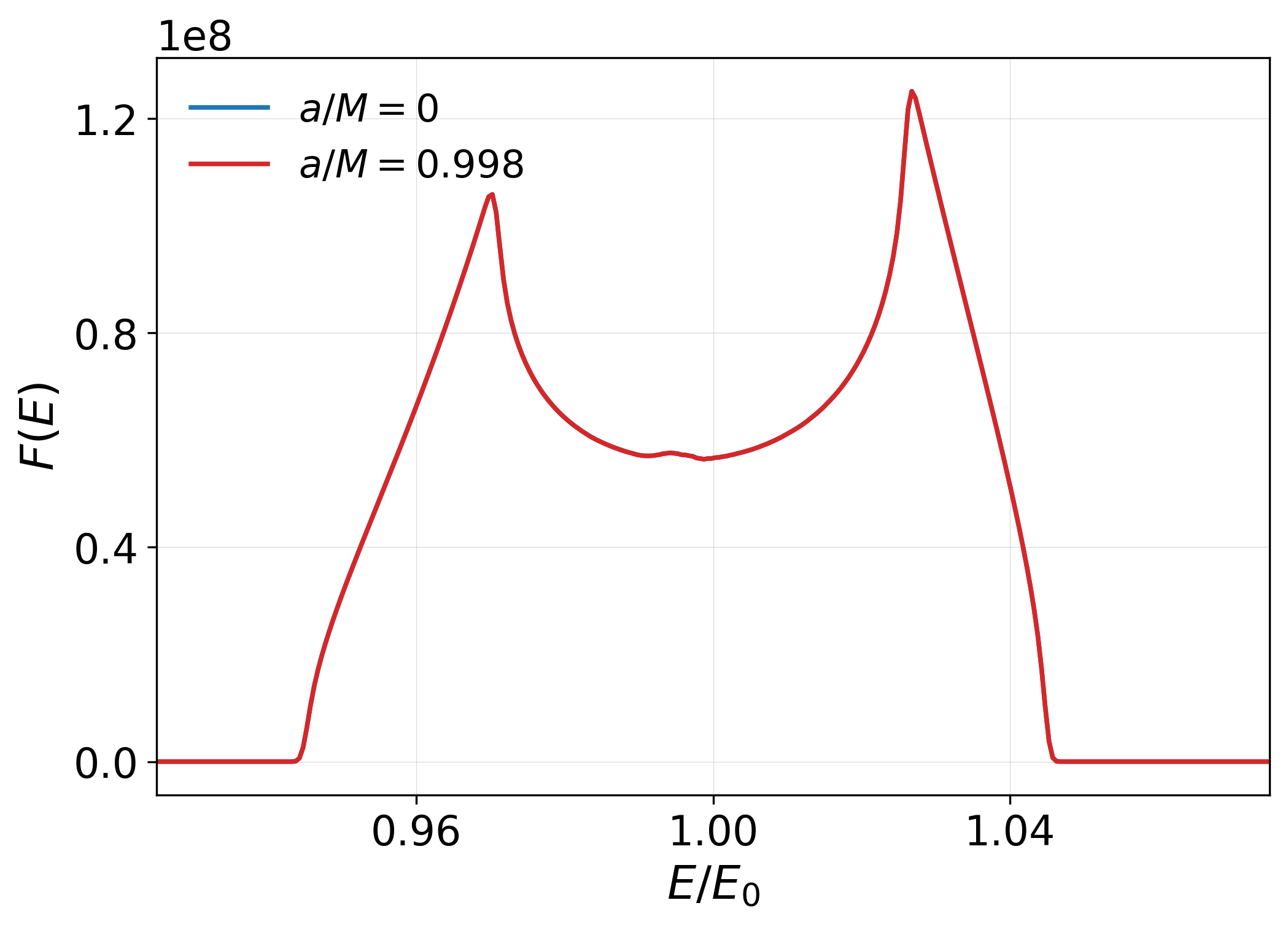}
\includegraphics[width=0.22\textwidth]{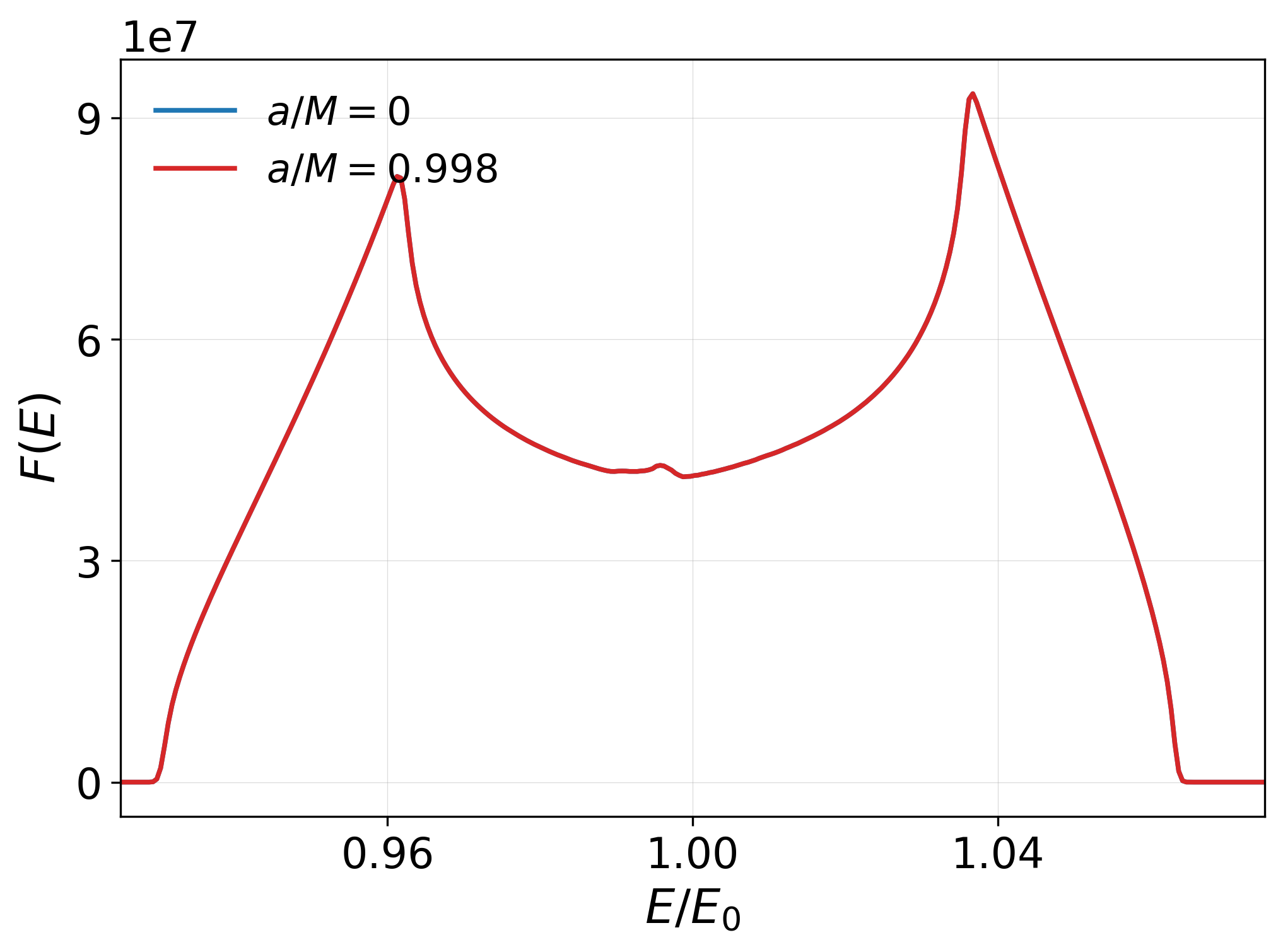}
\includegraphics[width=0.22\textwidth]{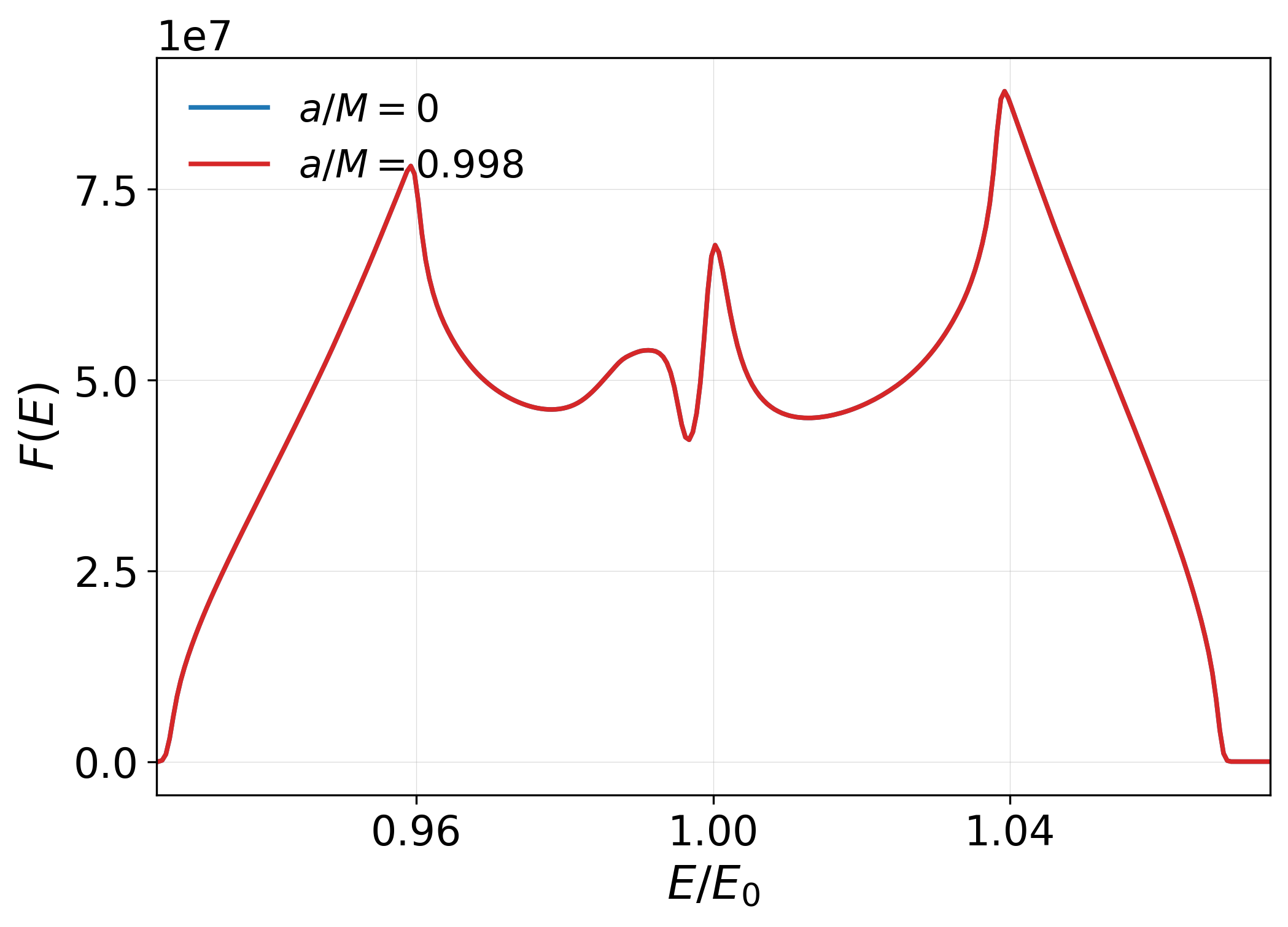}
\caption{Line-profile-integrated intensity images, and observed spectra of optically thin BLR disks located at $200M<r<650M$ and $-20M<z<20M$. The disks are shown for different inclinations, starting from an angle from the $z$ axis equal to $20^\circ$ on the left and going to $45^\circ$, $70^\circ$, and $90^\circ$ on the rightmost side. The top row shows the disks around non-rotating BHs, while the middle row shows BHs rotating with $a=0.998M$. The bottom row shows the corresponding spectra for the disks above. The spectra for the two rotation rates practically coincide and this is why only the one line is visible. The disk at $20^\circ$ practically corresponds to the BLR of NGC 3147. The $90^\circ$ disks exhibit the Einstein-Hourglass effect or Einstein lemniscate \cite{PRL_companion,PRD_companion}, which denotes the bi-lobed hourglass-like image formed by the Einstein ring together with the lensed BLR disk, yielding a centrally magnified twin-peak contribution to the corresponding BLR  spectral line profile.}
\label{fig:TT_bigscale1}
\end{center}
\end{figure*}
%

The resulting images and spectra of the SMBH for various inclinations can be seen in \cref{fig:TT_bigscale1}. The figure shows (from top to bottom) the total intensity image of the disk for a non-rotating and a rotating BH, and the total spectra produced by both the emission from the disk and the strongly-lensed emission that the BH redirects towards the observer. These images show a fixed width disk with its extent between $-20M<z<20M$.

At $70^{\circ}$, one starts to see some minor lensing effects on the inner edge of the disk behind the BH and there is a small kink in the central part of the double-horn of the spectrum. However, for the vertical extent of the disk and the inclination, these effects are barely visible. In order for the effects discussed in \cite{PRL_companion,PRD_companion} to be visible, one needs more edge-on inclinations, and indeed at $90^{\circ}$ one can see the very prominent central double-peak and the hourglass image at the center around the BH. 

These images reproduce what we have seen in \cite{PRL_companion,PRD_companion}. Although this disk is closer to the SMBH at the center, it is still far enough so that the Einstein ring will produce the previously discussed effects (Einstein-Hourglass) in both the intensity images and the spectra (prominent double central peak). One important thing to note here (discussed also in the preceding work) is that the large scale image and the global spectrum of the disk are very weakly dependent on the spin of the black hole. This is evident in the similarity between the images in the top row and the middle row, and the fact that the rotating and non-rotating spectra exactly coincide in the plots at the bottom row of  \cref{fig:TT_bigscale1}.

The effect that dominates in these spectra is the inclination. The material of the disk is rotating around the SMBH and can have a Keplerian velocity as high as $v/c\sim0.07$ at the inner part of the disk at $R_{in}=200M$. This motion of the material can introduce redshift and blueshift to the spectral line, as well as other relativistic effects, which is what creates the well known double-horn profile. The width of the line depends on the projected velocity to the observer's line of sight, and assuming the inclination angle $\iota=90^o-\theta_0$ that measures the angle between the disk plane and the observer's line of sight, the line width will be in geometric units,
\be \label{eq:Kepler_broad}
\left(\frac{\Delta \nu}{\nu}\right)_K=\frac{2u_K \cos \iota}{c}=\sqrt{\frac{4M}{R_{in}}}\cos \iota,
\ee
which for $\theta_0=20^o$ gives a $\left(\frac{\Delta \nu}{\nu}\right)_K\sim0.05$, while for the edge-on case at $\theta_o=90^o$ gives $\left(\frac{\Delta \nu}{\nu}\right)_K\sim0.14$, which is what we find in the ray-traced produced spectra. For the BLR$^{0}$, a multiplicity of spectral lines, each with its own characteristic $R_{in}$ but all having the common $\iota $ of the gas disk,  can be used to yield more robust estimates of $(\Delta \nu/\nu)_K$ (and thus of M) than what a single spectral line  could  ever achieve.

\subsection{The light-ring outlined by spectral line emission}
%
\begin{figure*}[htbp]
\begin{center}
\includegraphics[width=0.22\textwidth]{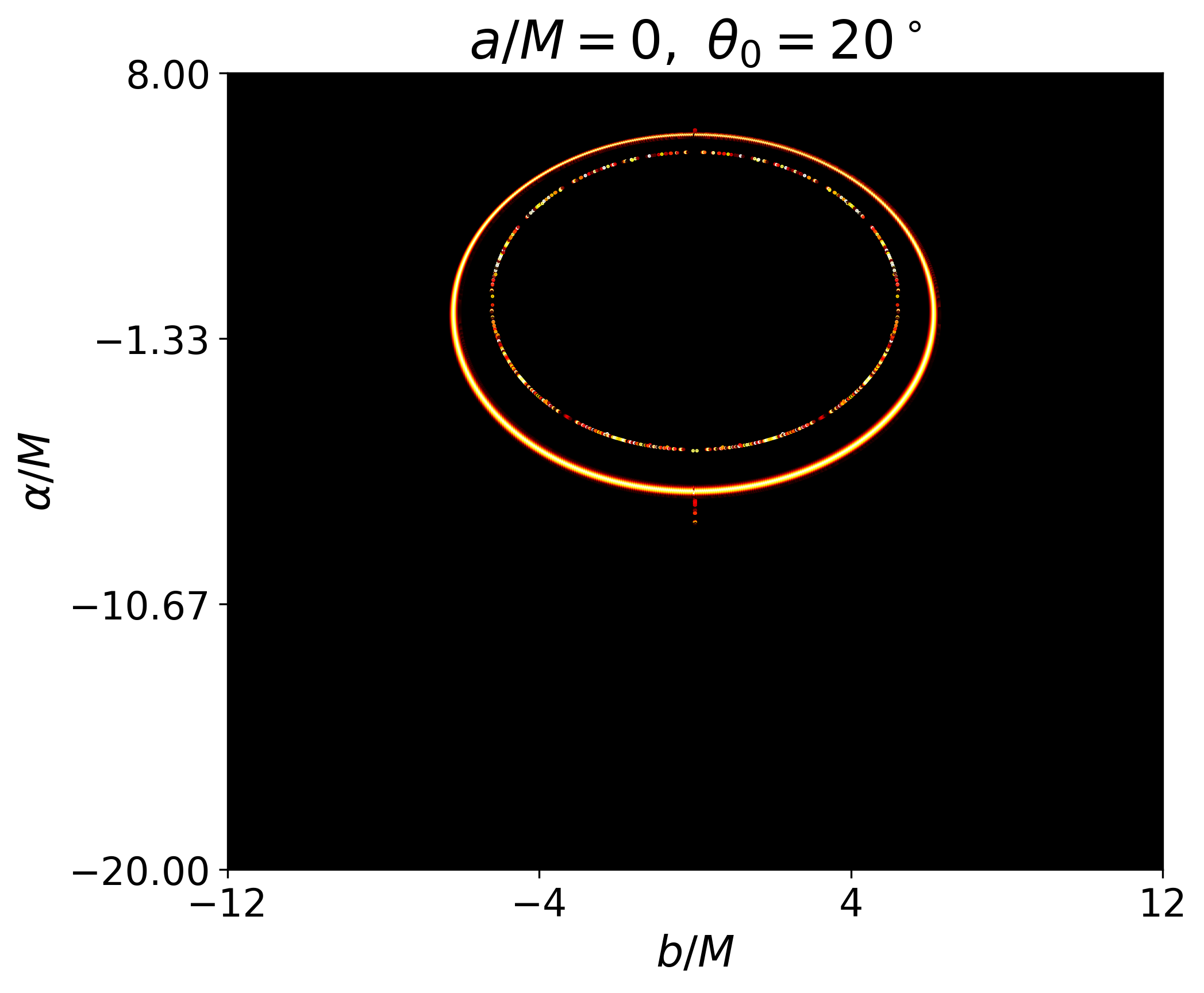}
\includegraphics[width=0.22\textwidth]{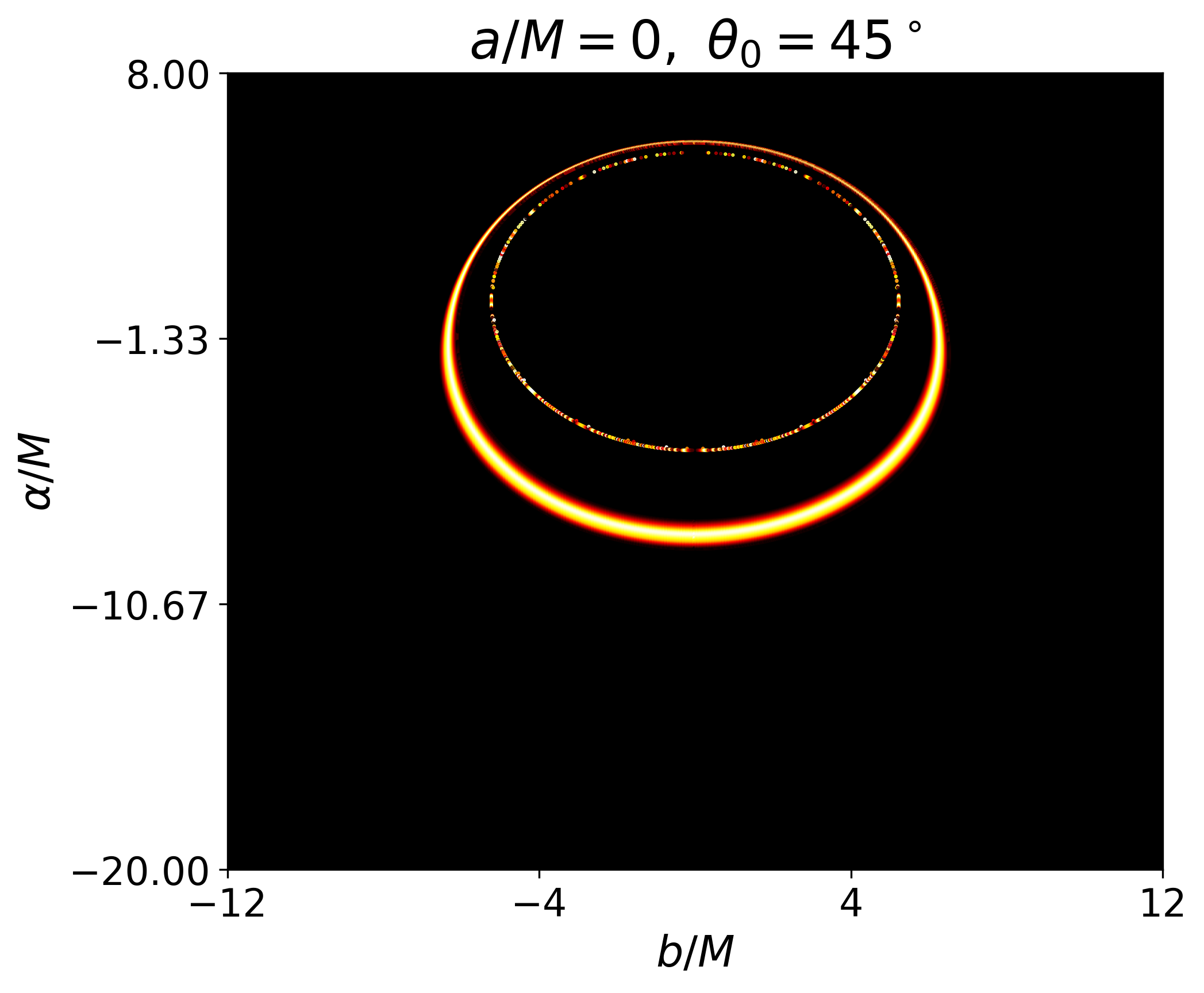}
\includegraphics[width=0.22\textwidth]{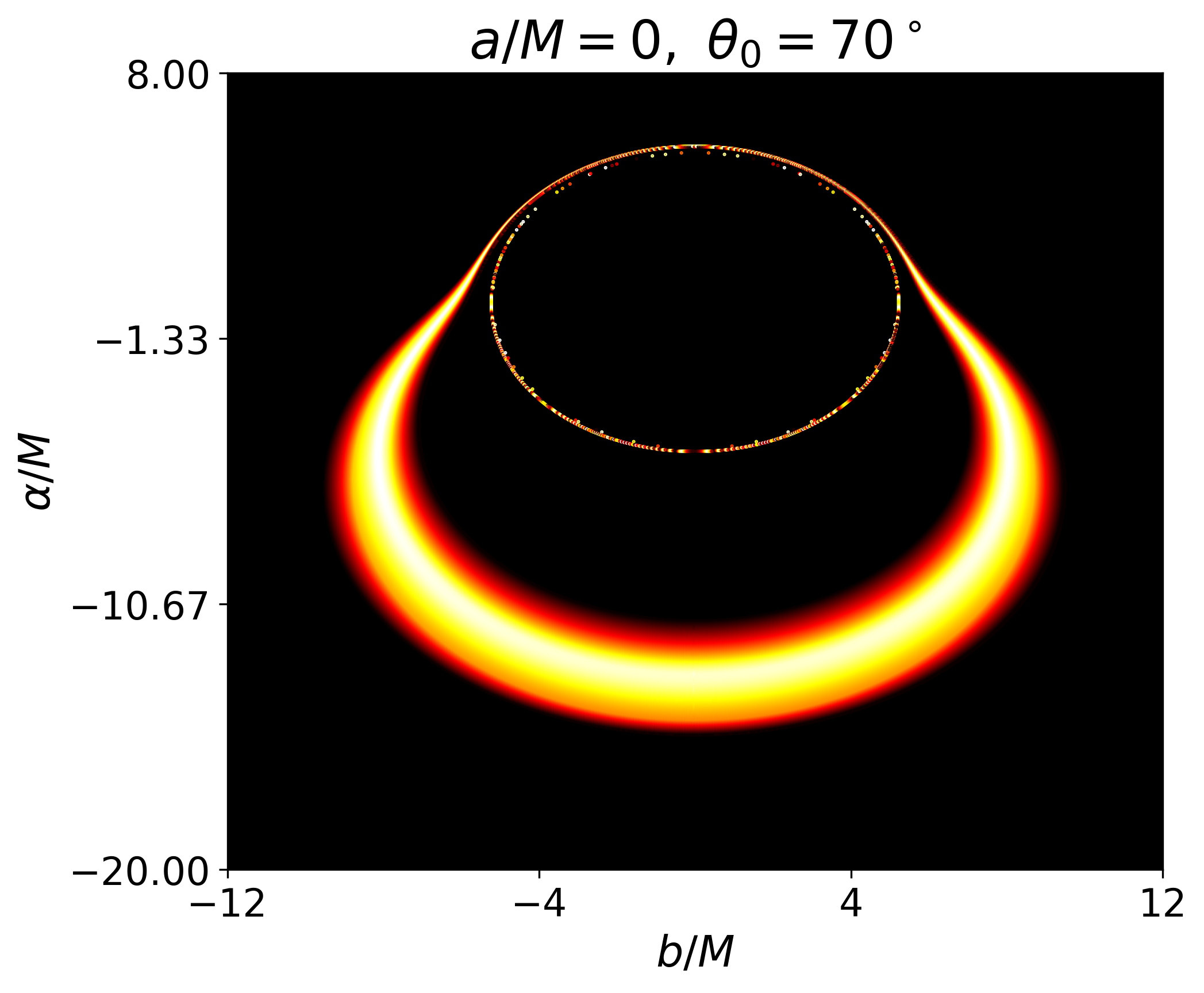}
\includegraphics[width=0.22\textwidth]{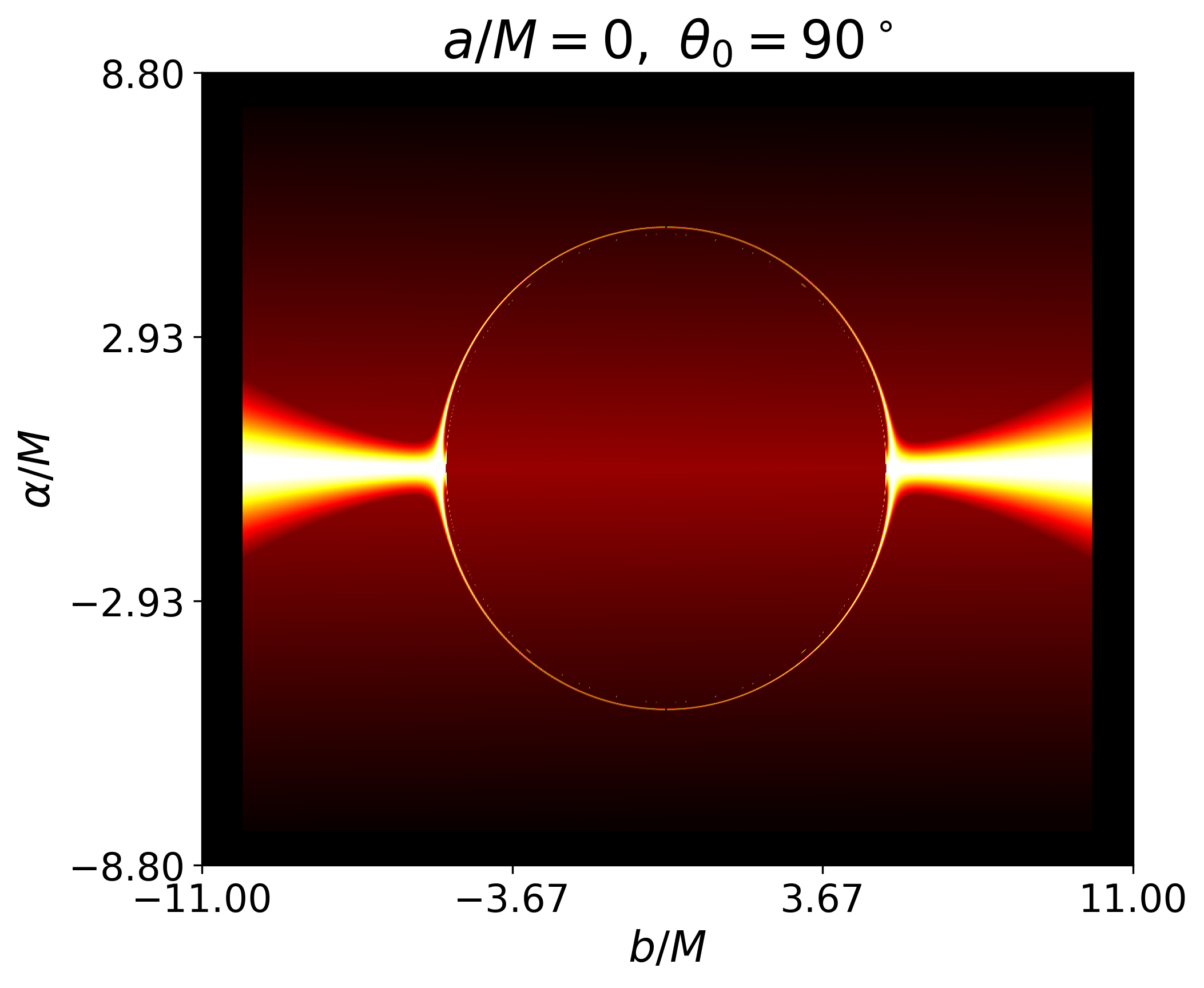}

\includegraphics[width=0.22\textwidth]{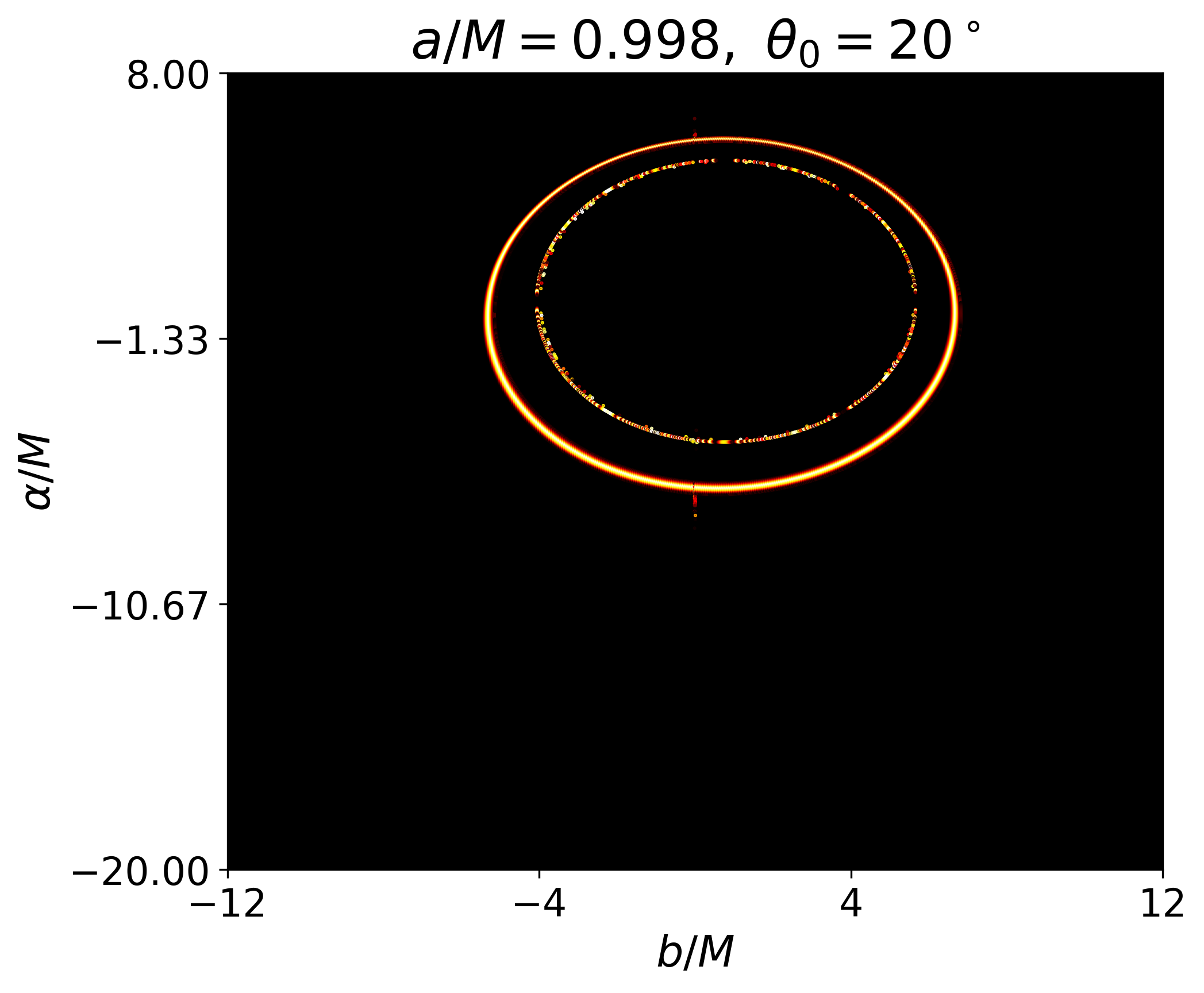}
\includegraphics[width=0.22\textwidth]{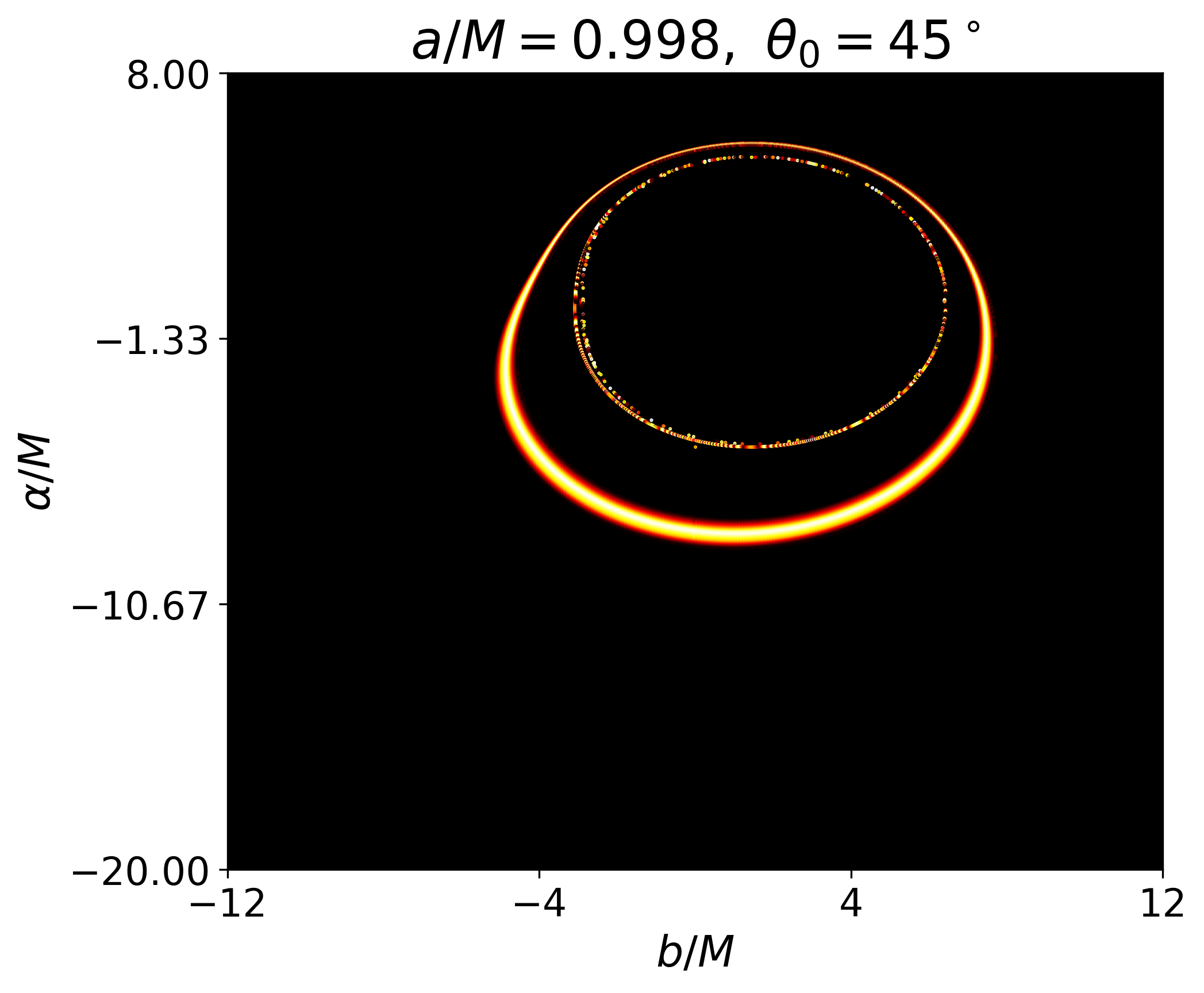}
\includegraphics[width=0.22\textwidth]{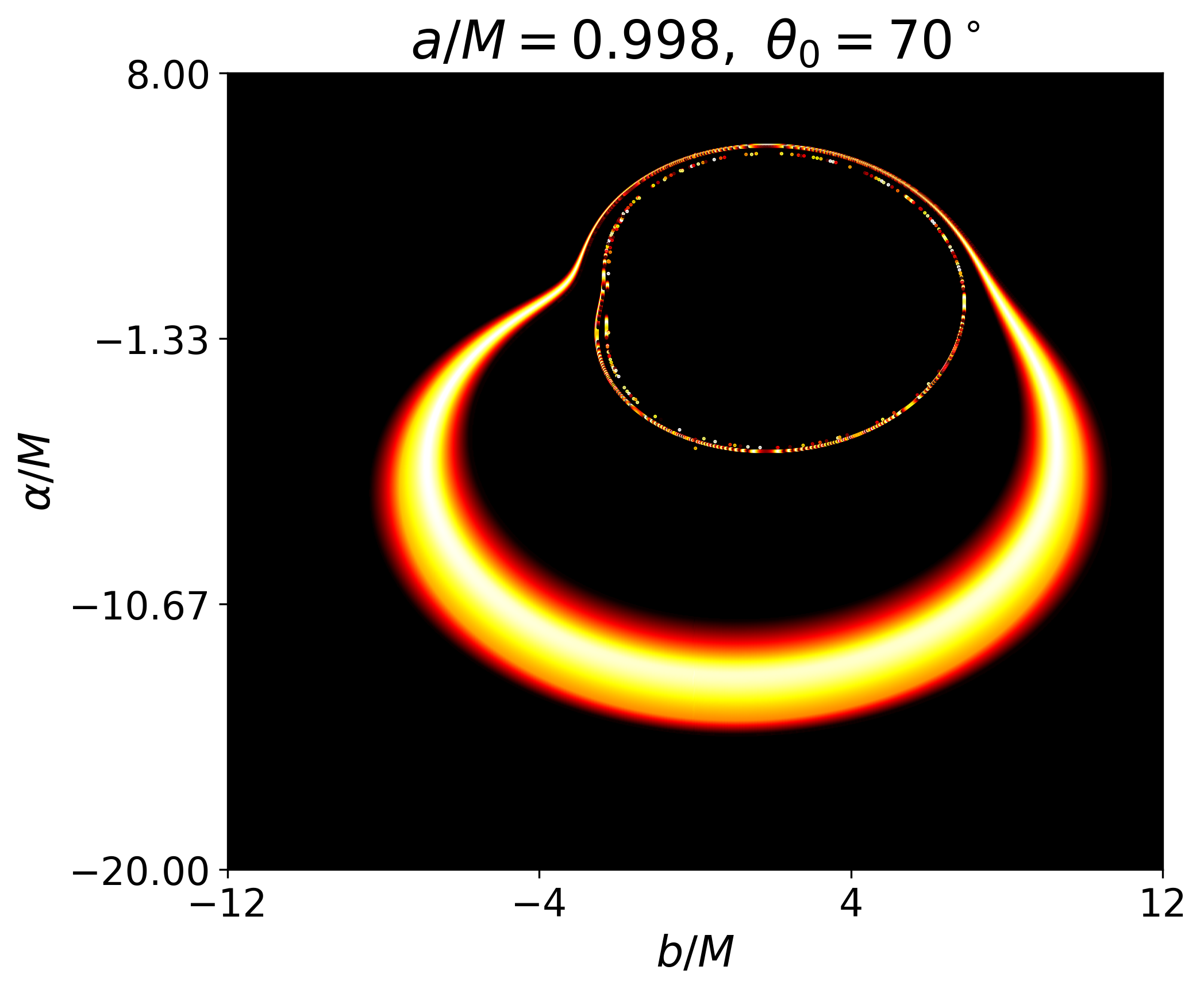}
\includegraphics[width=0.22\textwidth]{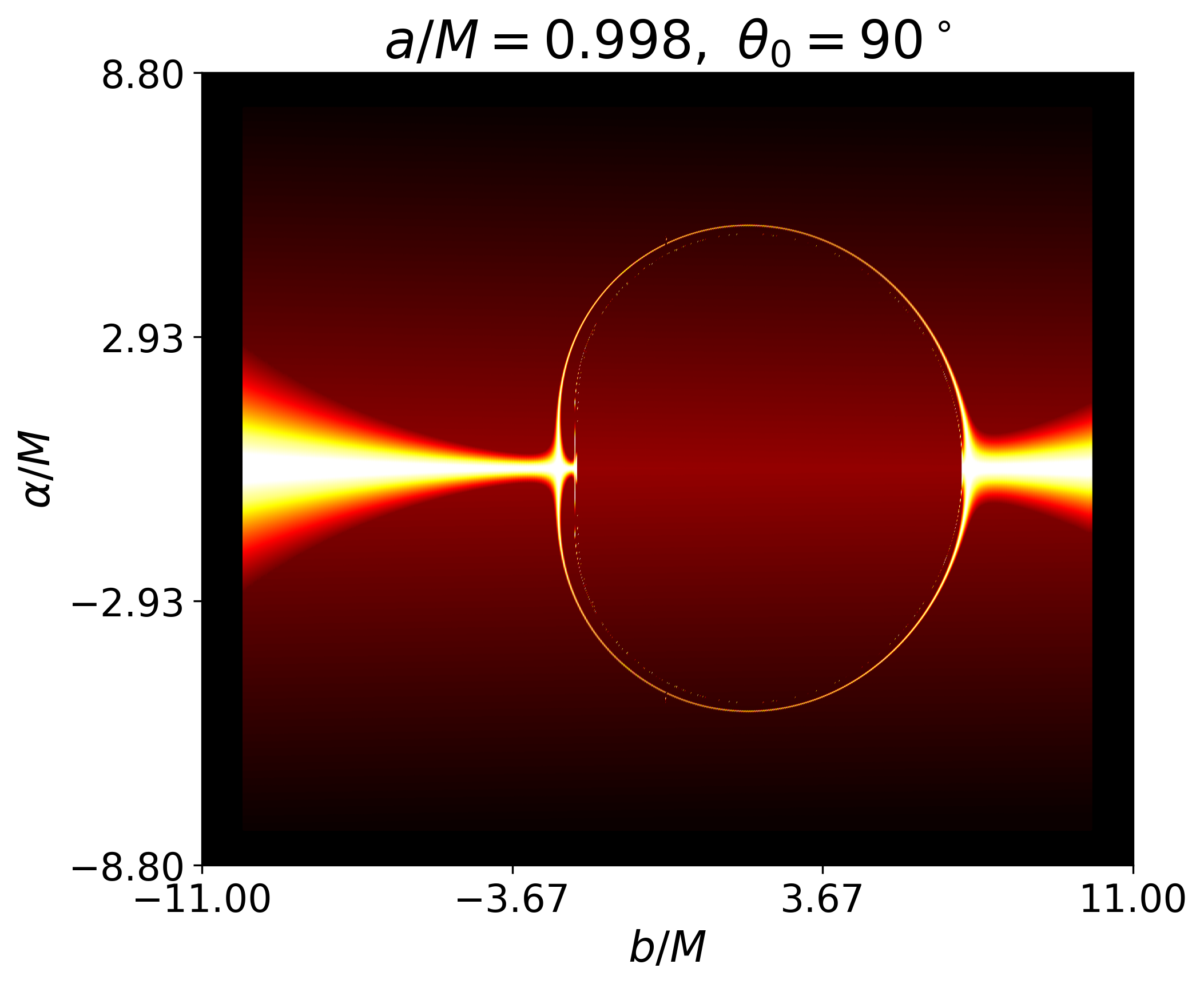}

\includegraphics[width=0.22\textwidth]{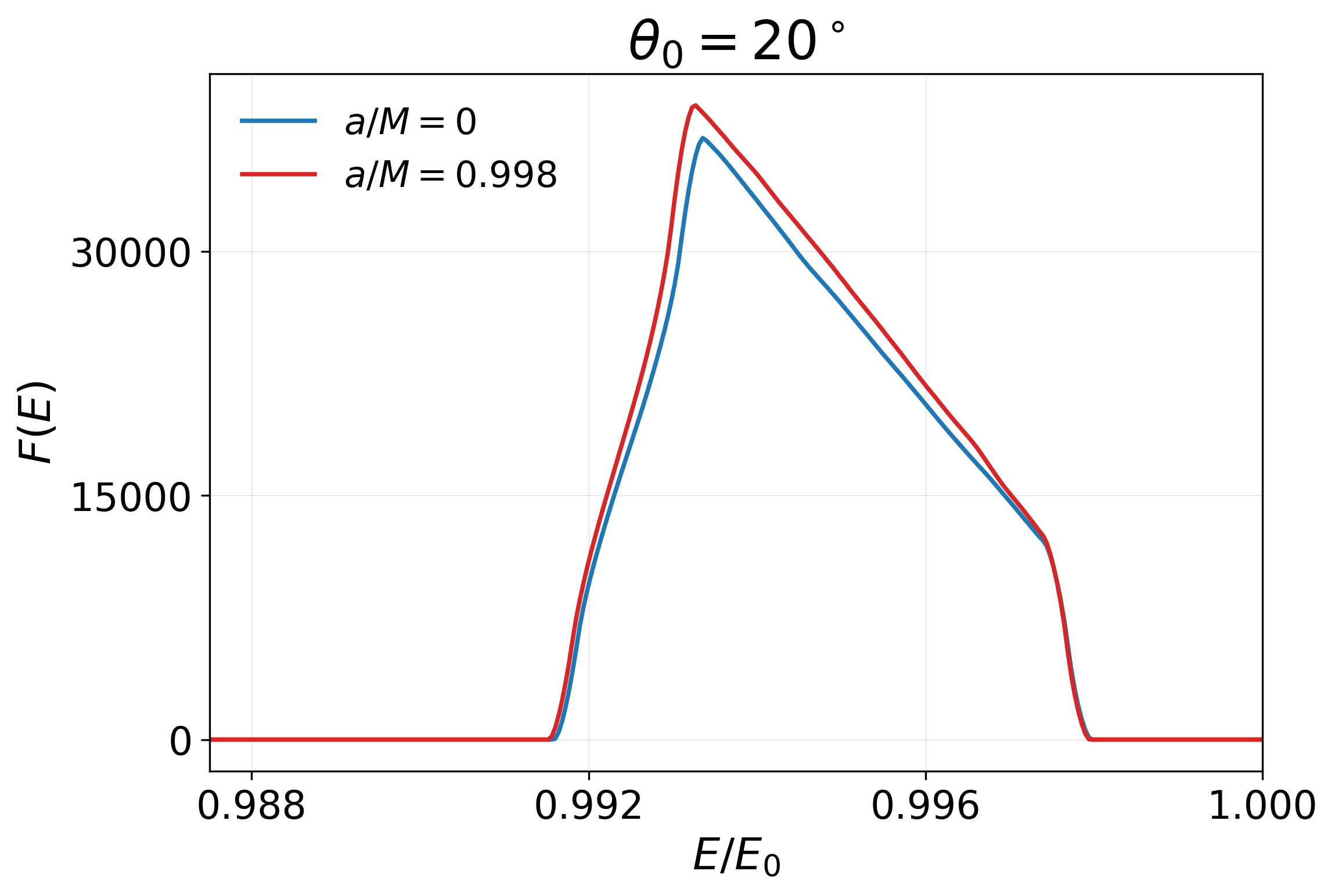}
\includegraphics[width=0.22\textwidth]{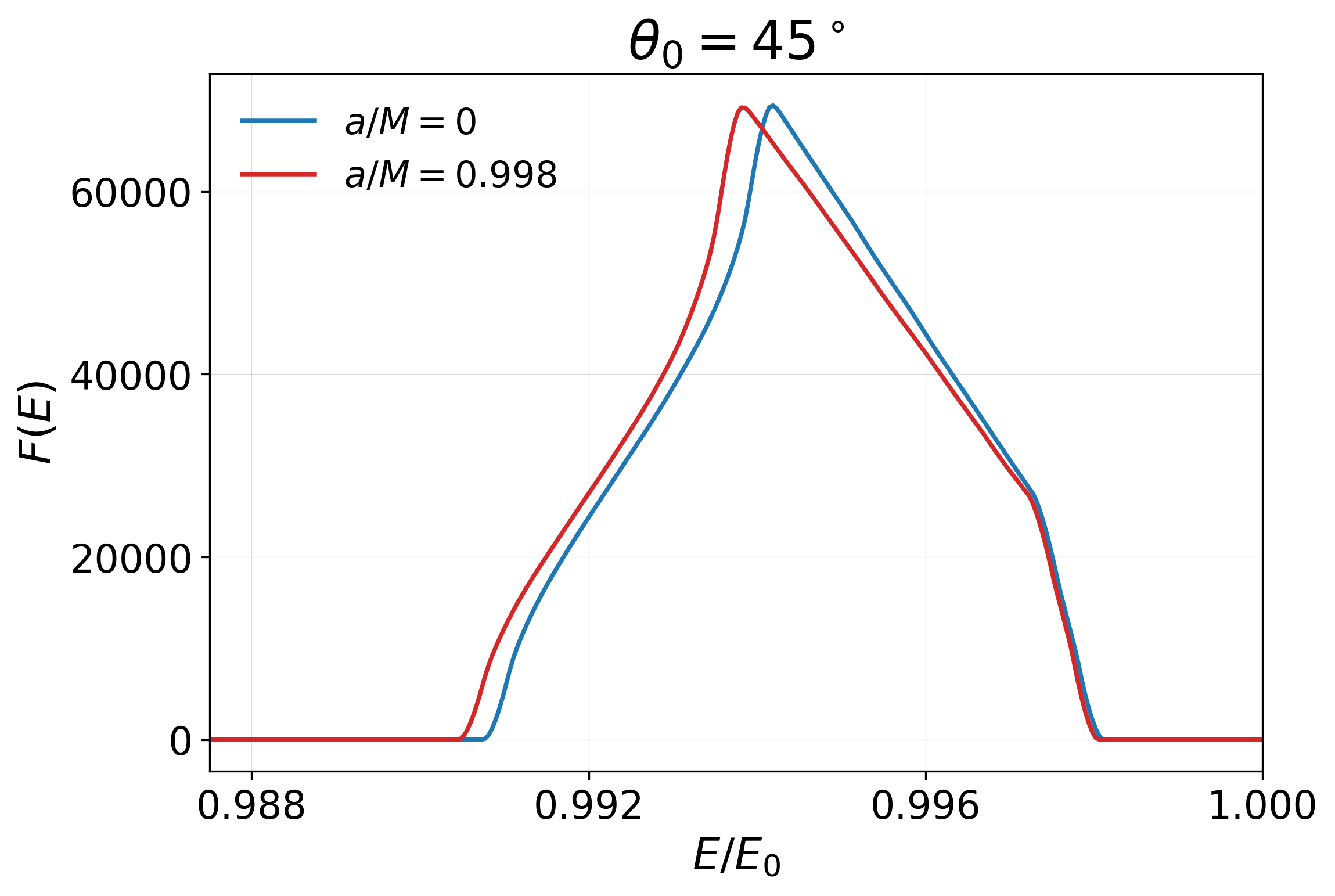}
\includegraphics[width=0.22\textwidth]{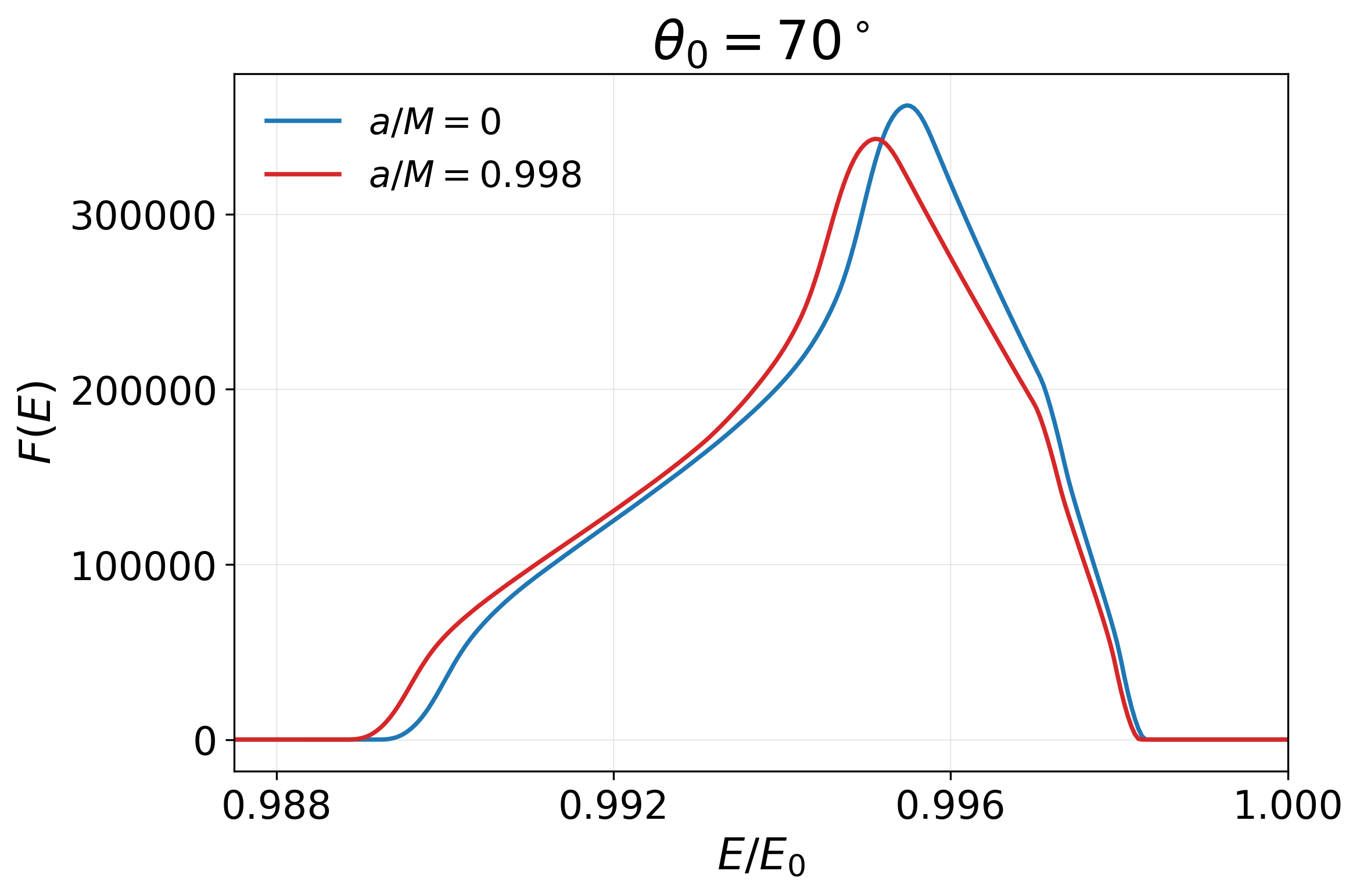}
\includegraphics[width=0.22\textwidth]{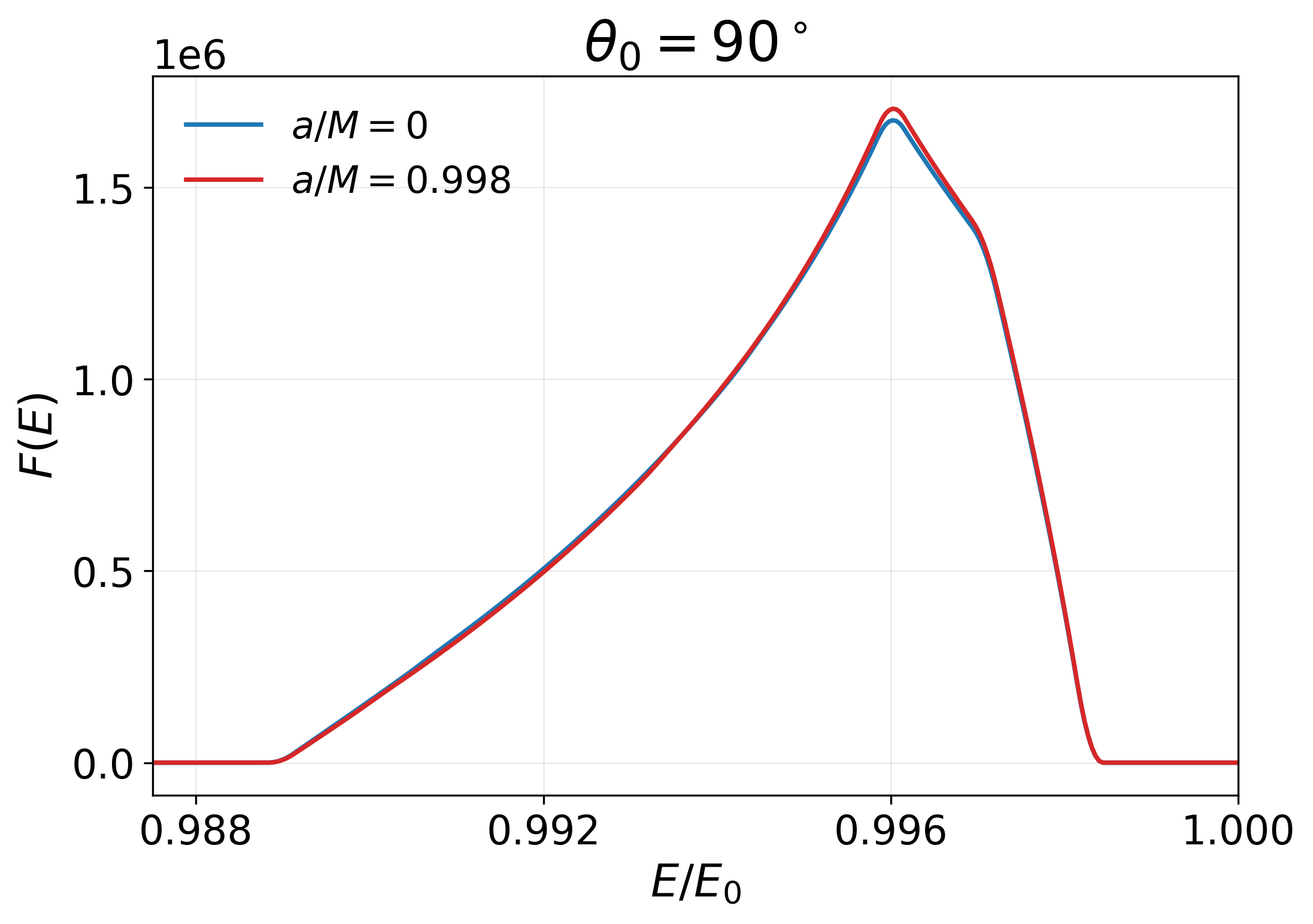}

\caption{Zoom in on the central region of the disks in \cref{fig:TT_bigscale1} that shows the strongly lensed image of the disk redirected by the BH towards the observer. These images for higher orders of lensing (more turns of the light ray around the photon orbit) practically form the light-ring of the BH. The bottom row shows the corresponding spectra for the two rotation rates. One can notice a small frequency shift due to rotation, as discussed in \cite{PRD_companion}. While for the inclinations between $20^\circ$ and $70^\circ$ the spectra correspond only to the strongly lensed zoomed-in region, for the $90^\circ$ inclination, the spectrum also contains the emission from the near side of the BLR disk that is between the BH and the observer. Therefore, this last spectrum is not as $''$clean$''$ as the rest and shows different behavior with respect to the other spectra.} 
\label{fig:TT_zoom}
\end{center}
\end{figure*}
%

Zooming in to the central region of \cref{fig:TT_bigscale1}, we can see in \cref{fig:TT_zoom} the strongly lensed image of the disk coming from the central region from the location of the BH. The intensity images present, for the inclinations between $20^o$ and $70^o$, the lowest order scattered rays that form an image of the entire disk (outer ring), as well as the light-ring that is formed by the higher order scattering of the rays coming from the disk (inner ring), i.e., the rays that wind many times tightly around the unstable photon orbit. At and above $70^o$ The lowest order image of the disk is deformed to something other than a ring, forming a prominent bright crescent-like structure, and the main ring visible in the middle is the light-ring which is again formed by the rays that perform many windings around the photon orbit.
For the $90^o$ inclination, what we see is slightly different. The previous crescent is deformed to form an hourglass structure, and the only ring visible is the light-ring. 

For inclinations closer to an edge-on orientation, the rotating SMBH presents a more asymmetric image for the light-ring and the BLR disk's lowest order image, mainly due to the shift of the position of the light-ring, and to a lesser extent due to the deformation of the ring and its deviation from circularity. Thus the rotating and the non-rotating BHs can be distinguishable for lines of sight near the SMBH equatorial plane (and presumably the BLR gas disk plane), with the key observable aspects discussed in \citep{PRD_companion} in the context of spectral line interferometric imaging. The spin dependence can be seen in the spectra even as the inclination and gravitational redshift dependence remain dominant. The redshift affects the position of the spectra in all cases, while the inclination affects the width and the shape of the spectra. The gravitational redshift is clearly visible due to the fact that, while the emission is coming from the accretion disk whose gas is rotating around the SMBH with Keplerian velocities as high as $v/c\sim0.07$, at the SMBH frame of reference these high tangential velocities are invisible and only the much smaller radial velocities (and the turbulent width) from the line profile reaching the SMBH can be seen. To be more accurate, one would have to add to the gravitational redshift an additional contribution due to the orbital motion of the fluid, i.e., the transverse Doppler effect of the Keplerian motion of the fluid. Therefore, the gravitational redshift has two factors and the overall effect at the distance of emission in geometric units is:
\be 
\left(\frac{\Delta \nu}{\nu}\right)_g=\frac{3M}{2R_{disk}}.
\ee
For our disk, the strongest gravitational redshift comes from the inner edge $R_{disk}=R_{in}$ and is $\left(\frac{\Delta \nu}{\nu}\right)_g\sim0.0075$, while the outer edge gives $\left(\frac{\Delta \nu}{\nu}\right)_g\sim0.0023$. This results in a widening of the line that will have a width of $\sim0.005$ and will be centered around $1-(0.0075+0.0023)/2\sim 0.995$. We can see in \cref{fig:TT_zoom} that the lines are almost centered around that value. Therefore, the combined effect of the inner and outer edge of the disk results in the shift and the broadening of the spectral line, with the result depending on $M/R_{in}$ and $M/R_{out}$.

%
\begin{figure*}[htbp]
\begin{center}
\includegraphics[width=0.31\textwidth]{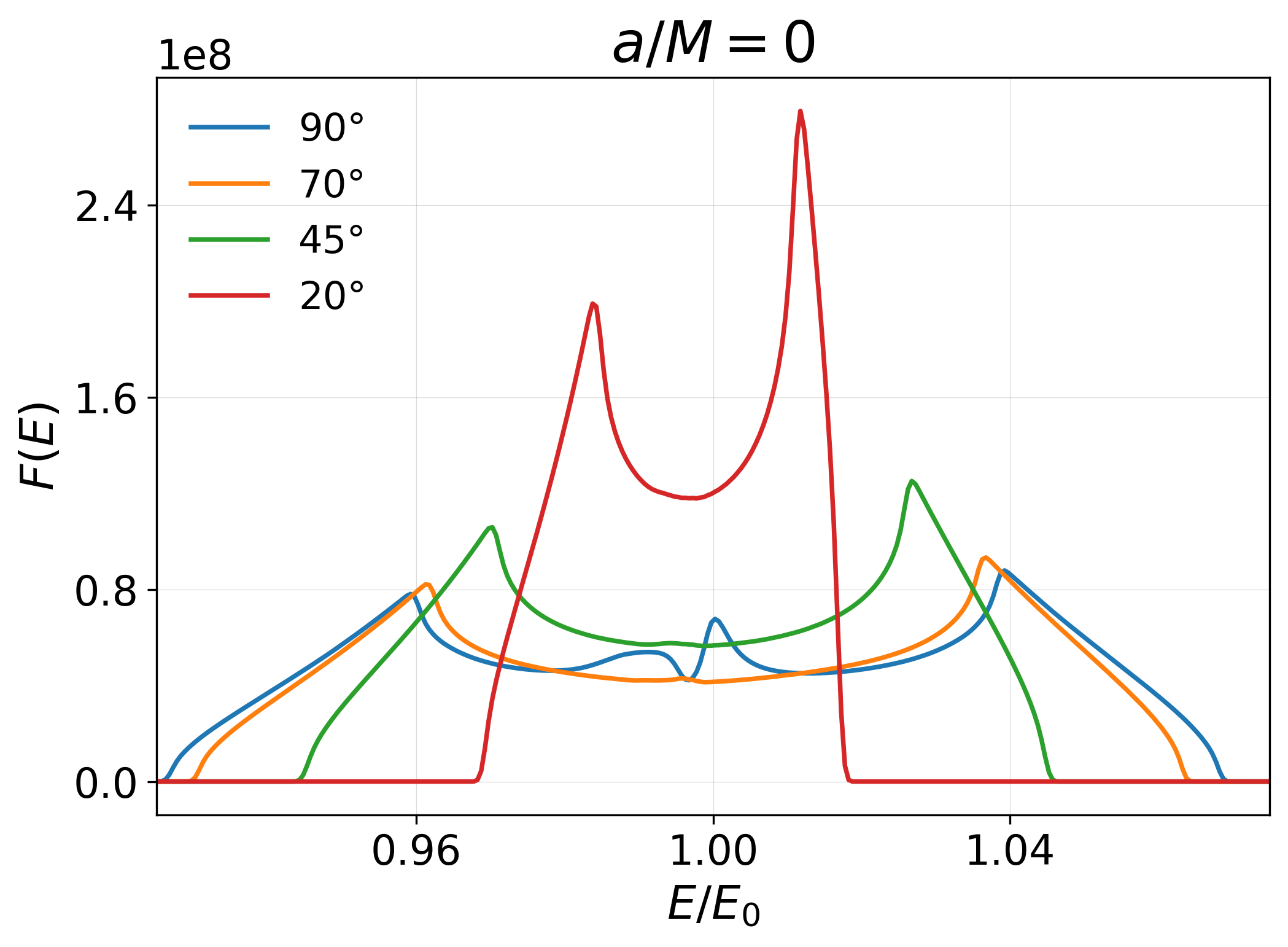}
\includegraphics[width=0.32\textwidth]{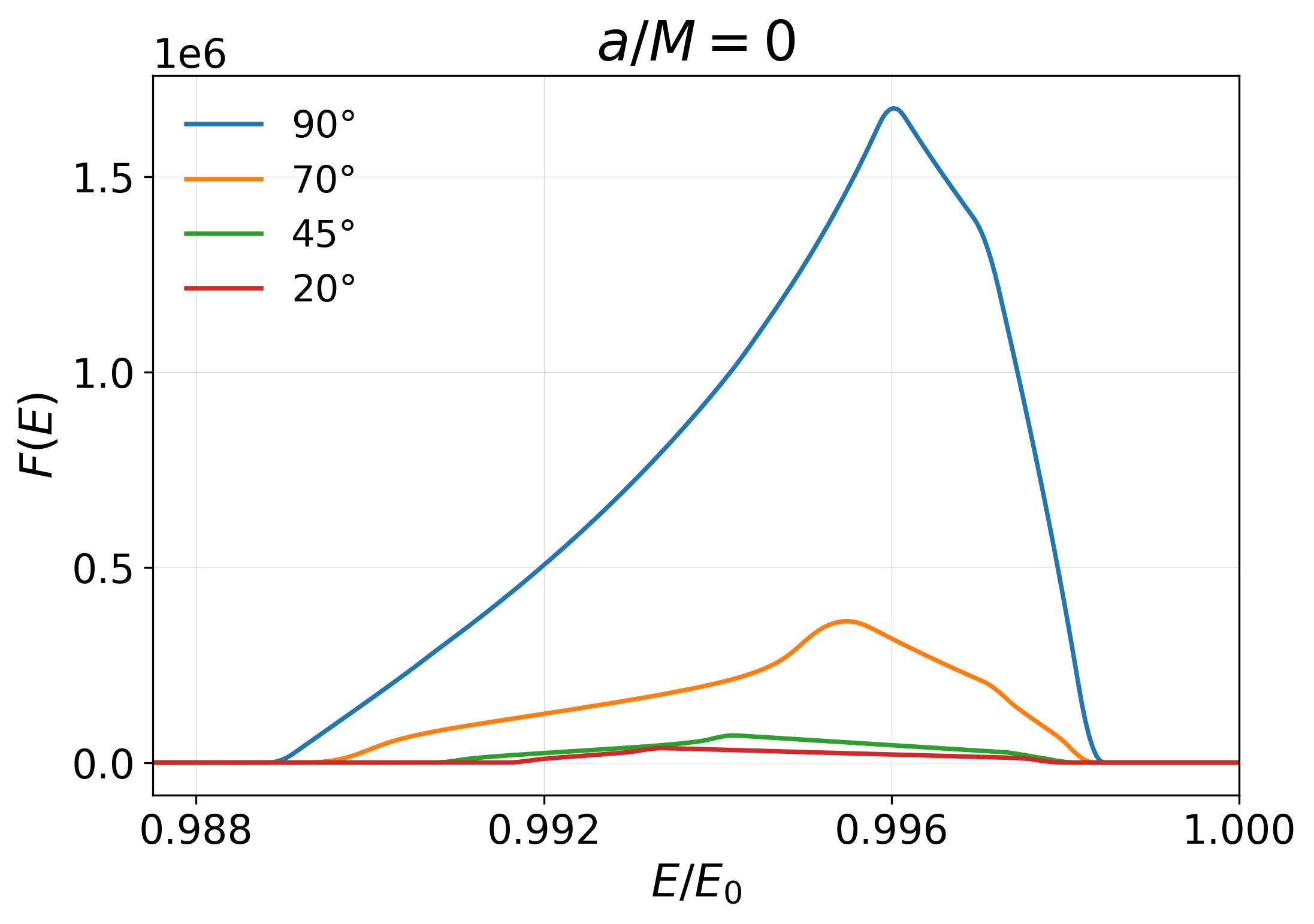}
\includegraphics[width=0.32\textwidth]{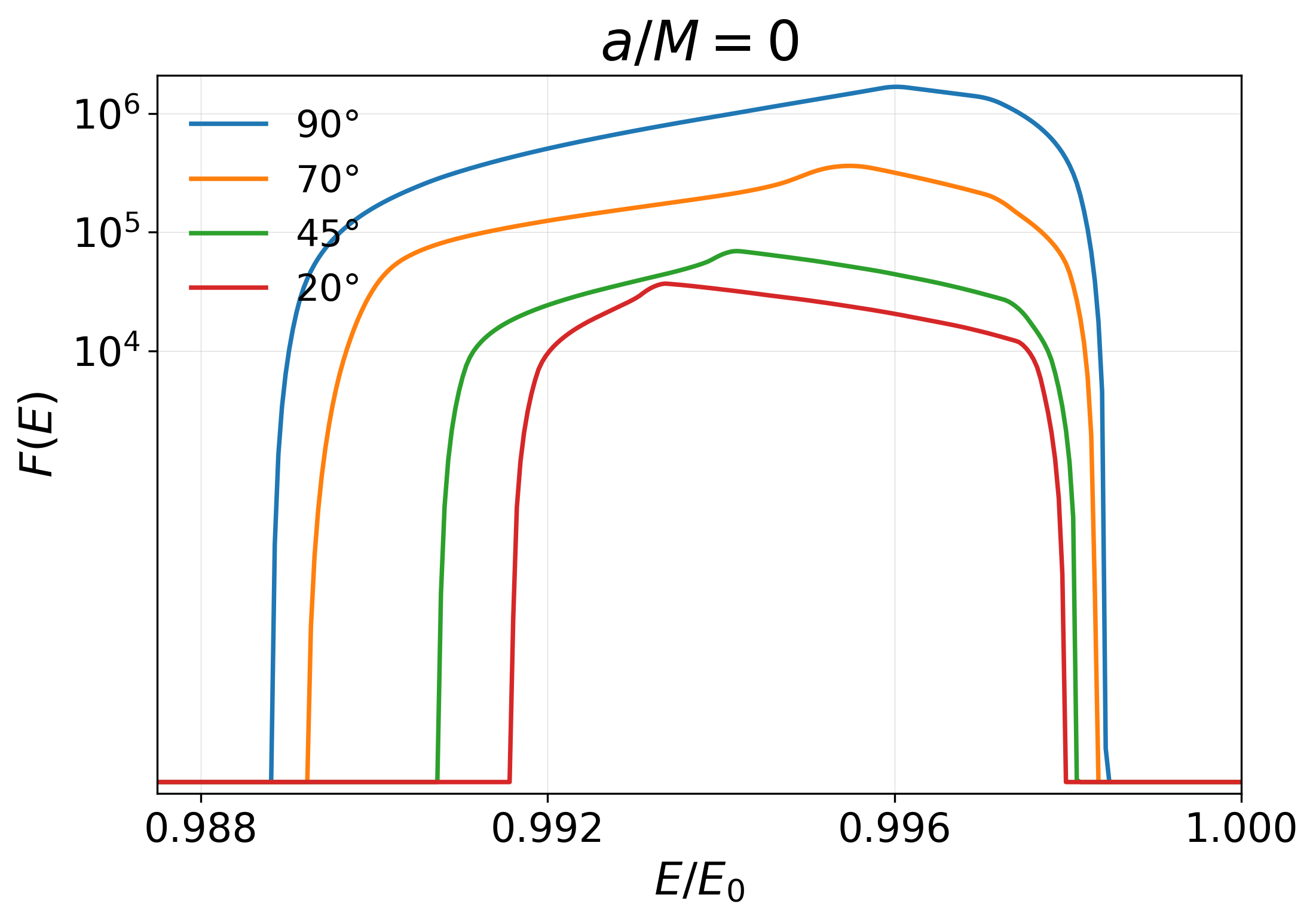}

\includegraphics[width=0.31\textwidth]{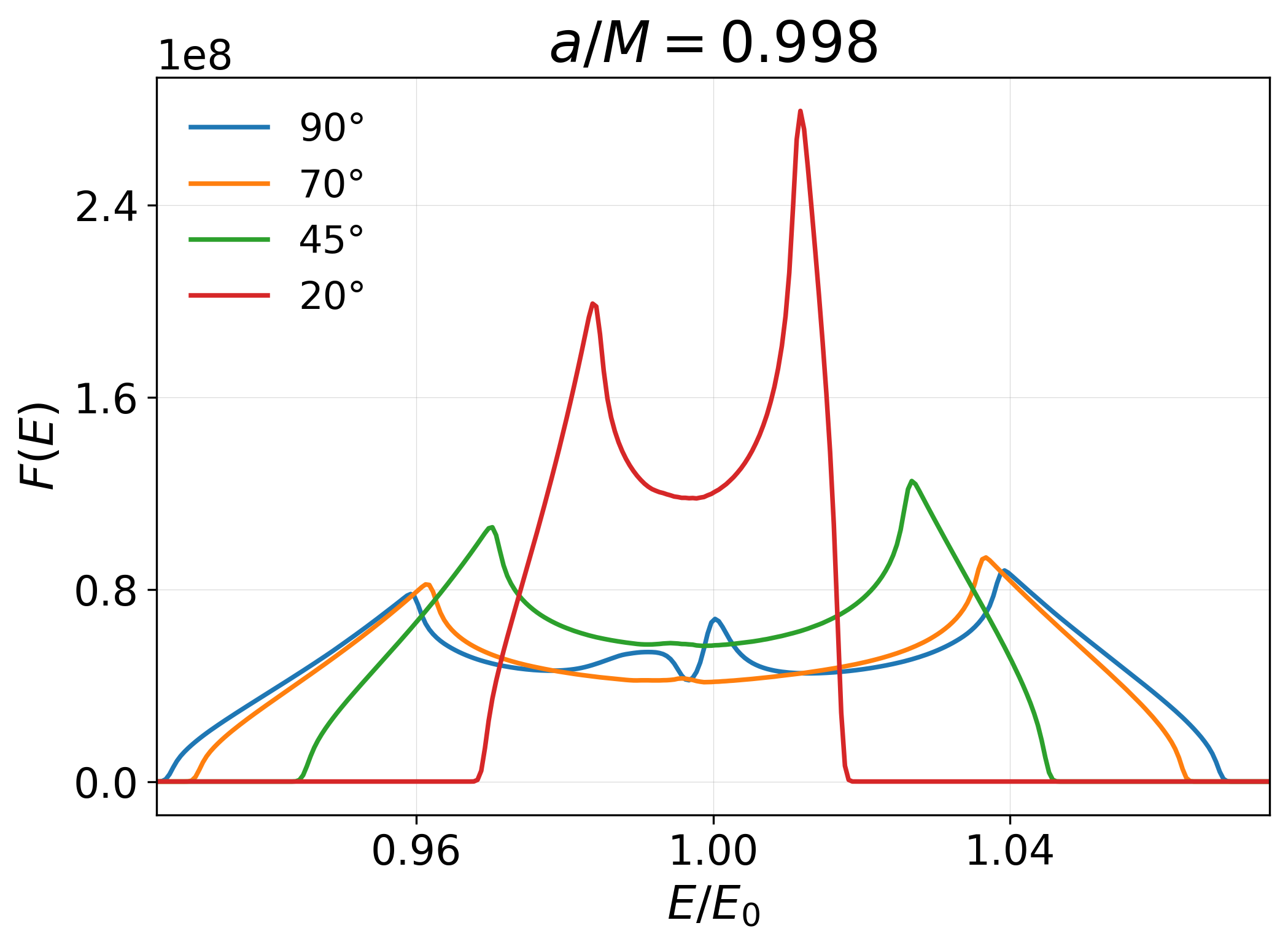}
\includegraphics[width=0.32\textwidth]{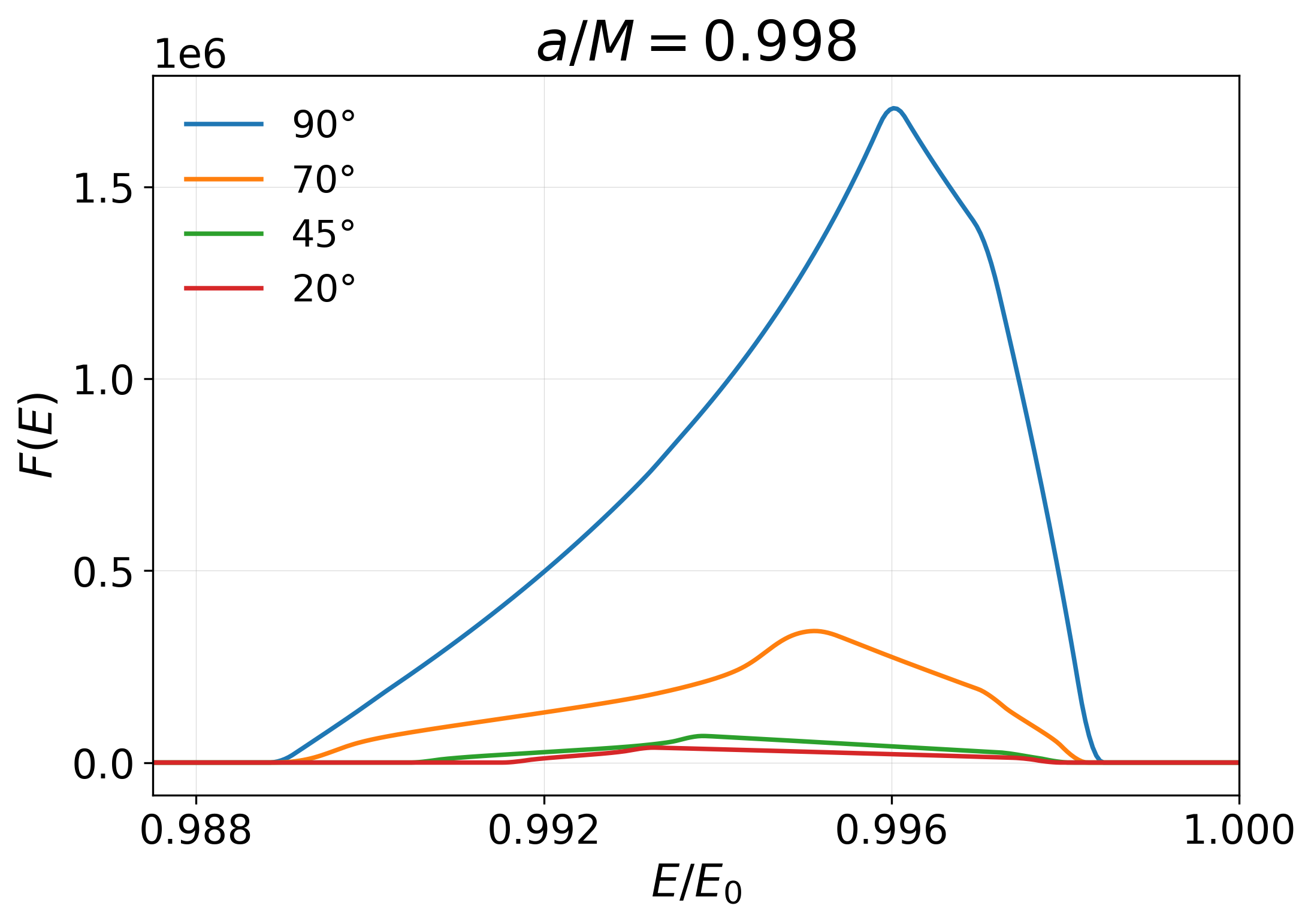}
\includegraphics[width=0.32\textwidth]{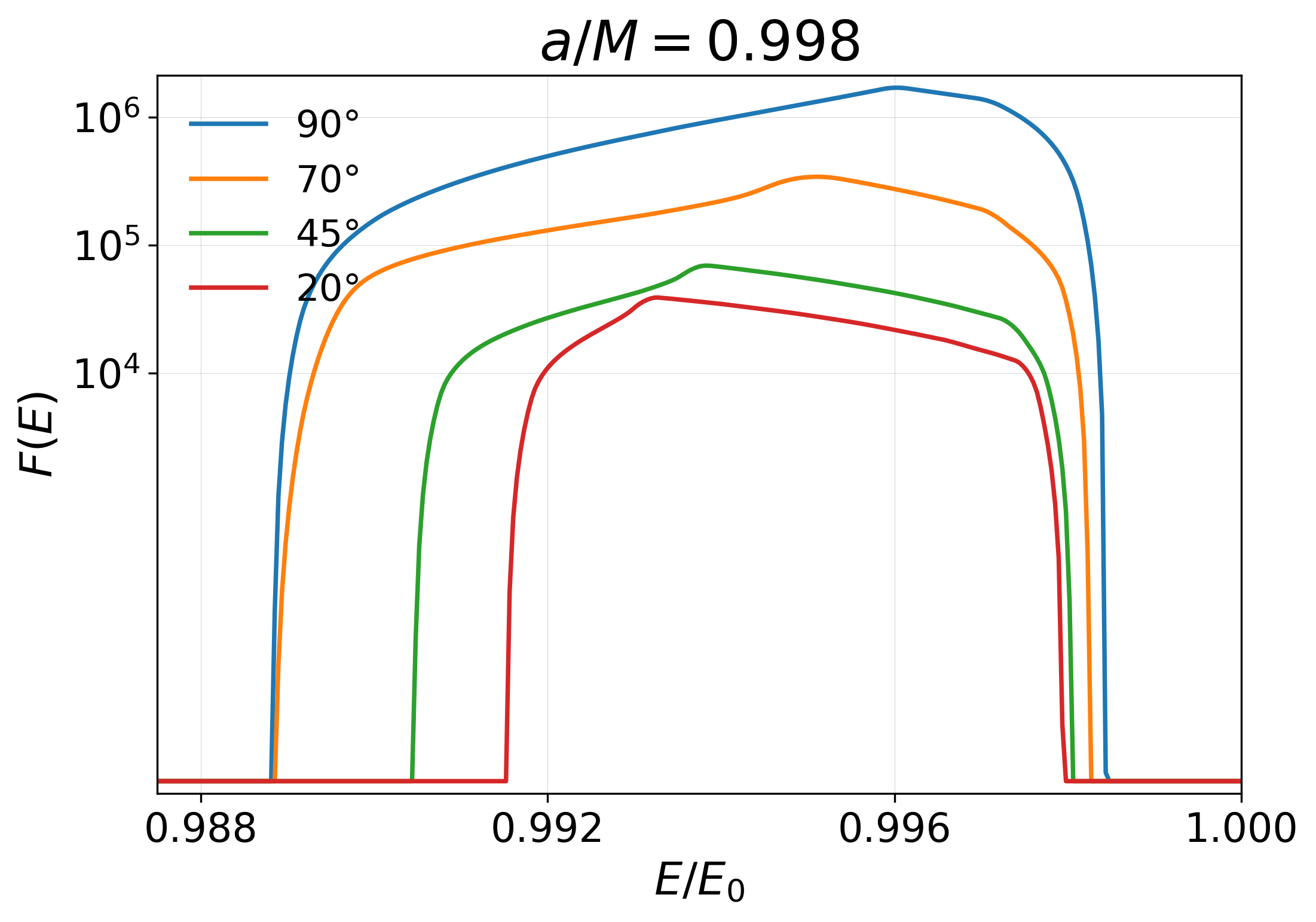}
\caption{Here we compare the spectra from \cref{fig:TT_bigscale1} and \cref{fig:TT_zoom}. On the left, we have the full disk spectra for the various disks and for the two rotation rates from \cref{fig:TT_bigscale1}. One can notice that the spectrum for $20^\circ$ is in agreement with the calculated spectrum for the BLR of NGC 3147 \cite{Bianchi:2022ynv} observed by the HST, where the two peaks of the spectrum have a ratio of fluxes equal to $\approx 3/2$. To the right, we have the spectra of the zoom-in images from \cref{fig:TT_zoom} of the strong lensing region near the BH, in a linear (center) and logarithmic (right) scale. One can notice that the flux for $20^\circ$ is more than one order of magnitude lower than the flux from the $70^\circ$, while the peak moves towards higher energies. Inclination also affects the width of the line.}
\label{fig:TT_spectra}
\end{center}
\end{figure*}
%

The inclination affects the shape of the spectrum, but also  its width in a manner discussed in \cite{PRD_companion}, i.e., through the small velocity component the light-ray sees because its path is not exactly radial but it instead has an impact parameter approximately equal to the $b$ position of the image that we see on the observer's image plane. This small displacement makes the ray pass through the emitting material at a small angle with respect to the radial direction that introduces a shift to the spectrum. In particular, what defines the widening due to this effect is the emission from the crescent-like lensed image of the disk (due to its higher flux), parametrized by its spatial width $\Delta b=|b_{left}-b_{right}|$. In our parametrization of the image, the coordinate $b$ corresponds to $b=\frac{L_z/E}{\sin\theta_0}$. This means that the actual projected impact parameter on the horizontal plane (the plane where the velocities are) is $b\sin\theta_0$. The resulting line widening can then be approximated, in geometric units, as   
\be \label{eq:Dnu_b}
\left(\frac{\Delta \nu}{\nu}\right)\approx \frac{u_K}{c}\frac{\Delta b\sin\theta_0}{R_{disk}}=\sqrt{\frac{M}{ R_{disk}}}\frac{\Delta b\sin\theta_0}{R_{disk}},
\ee
with inclination controlling $\Delta b\sin\theta_0$ (size of the crescent and projection on the equatorial plane). The formula here has also an inclination correction that becomes $\sim 1$ at near-edge-on inclinations as the ones we had in \cite{PRD_companion}. The $\sin\theta_0$ correction to the projection means that near face-on inclinations the image displacement has essentially no contribution to the width of the line. But for nearer-to-edge-on inclinations ($\theta_0>75^o$), $\sin\theta_0\sim 1$ and, as the crescent widens, this contribution could dominate. This width contribution on the line has to be added to the one due to the variation in the gravitational redshift between the inner and the outer radius of the disk. The latter is the dominant effect (together with the line's own broadening) for viewing angles near the axis. For example, for $\theta_0=20^o$, the width of the lowest order scattered image of the disk is similar to the size of the light-ring, i.e., $\Delta b\sim 12M$, which gives a line width of $\left(\frac{\Delta \nu}{\nu}\right)\sim 0.0014$. This is only a part of the broadening we observe in \cref{fig:TT_zoom} for the line, which is $\sim 0.006$. 
The reason for this is that we also need to take into account the variation in the gravitational redshift due to the emission from the inner radius of the disk, up to the outer radius. That would give an additional redshift of about $\left(\frac{\Delta \nu}{\nu}\right)\sim\frac{3}{2}\left(M/R_{in}-M/R_{out}\right)\sim 0.005$, so that the two would cover for the total effect. The situation is qualitatively similar for the following two inclinations. One should note however that the combination of the two effects needs to be applied carefully, because the projection broadening should be applied at every radius of emission. This means that the red and blue sides of the gravitationally redshifted line would have to be extended by different amounts corresponding to different radii, given by the half of our expression in Eq.~\eqref{eq:Dnu_b}, while the total widening of the line would depend on which term dominates.
The $\theta_0=90^o$ is a slightly more complicated case, because there are more factors that shape the observed spectrum. In \cref{fig:TT_spectra} we have collected all the relevant spectra for better comparison. One last thing to mention here is the much smaller effect of the shift of the peak of the spectrum due to rotation, discussed in \cite{PRD_companion},  more evident for the near edge-on inclinations. In \cite{PRD_companion} we discussed this effect in some detail but only with respect to the light-ring itself, yet the rotation slightly shifts the crescent image of the disk as well. As expected this effect becomes negligible for lines of sight near the axis of rotation, while for an exactly edge-on orientation one needs a more careful selection of the region to image for its corresponding spectrum to be able to isolate the effect of the light-ring shift. For near edge on lines of sight, therefore, the spin-sensitive  behavior of the light-ring spectral line profiles produced from  the BLR$^{0}$ lines could be used to yield sensitive spin constraints. This is discussed more extensively in Sec.~V of Ref.~\cite{PRD_companion}.

\subsection{Modeling the Einstein-Hourglass Effect}
%
\begin{figure*}[htbp]
\begin{center}
\includegraphics[width=0.45\textwidth]{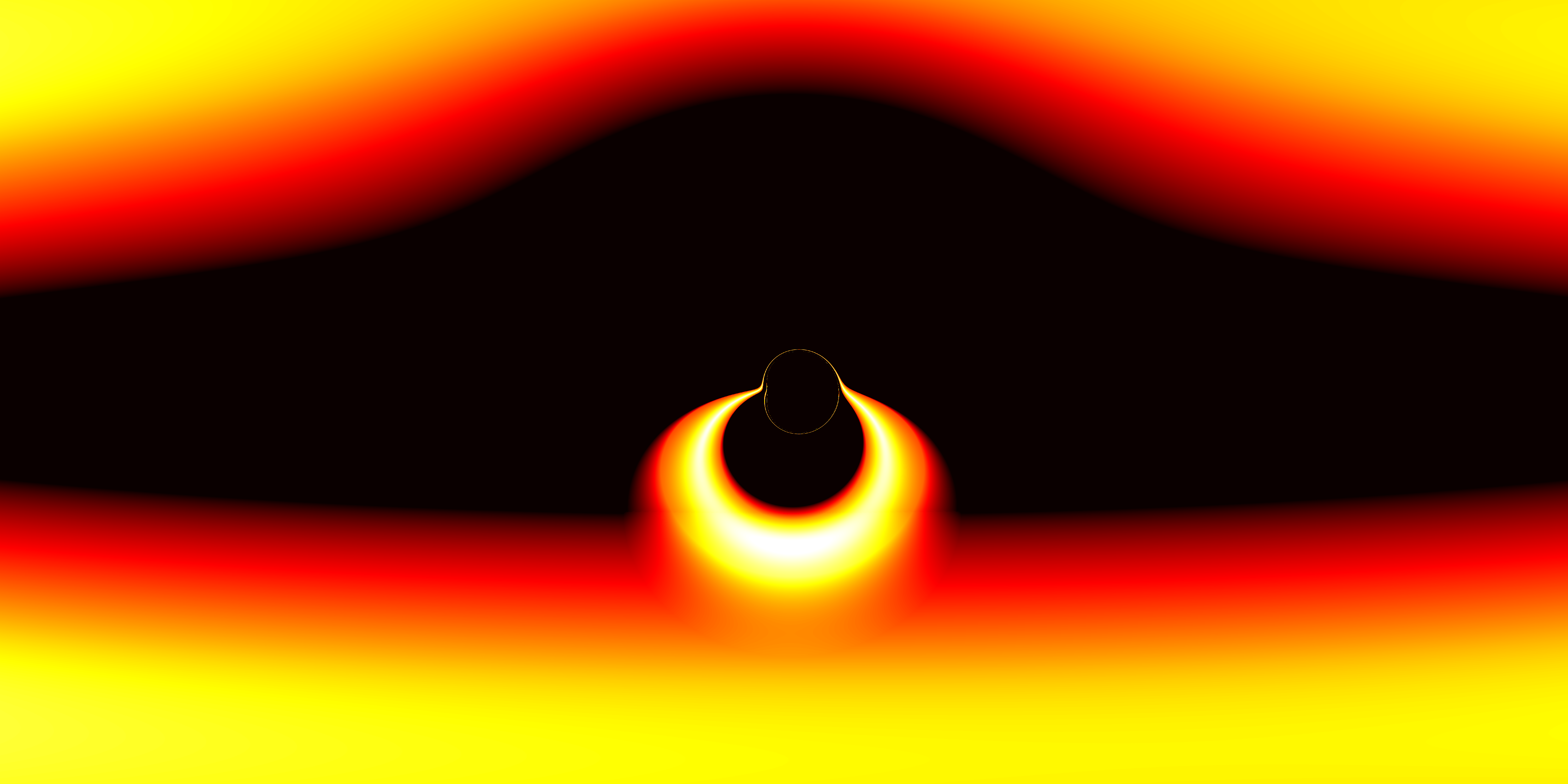}
\includegraphics[width=0.45\textwidth]{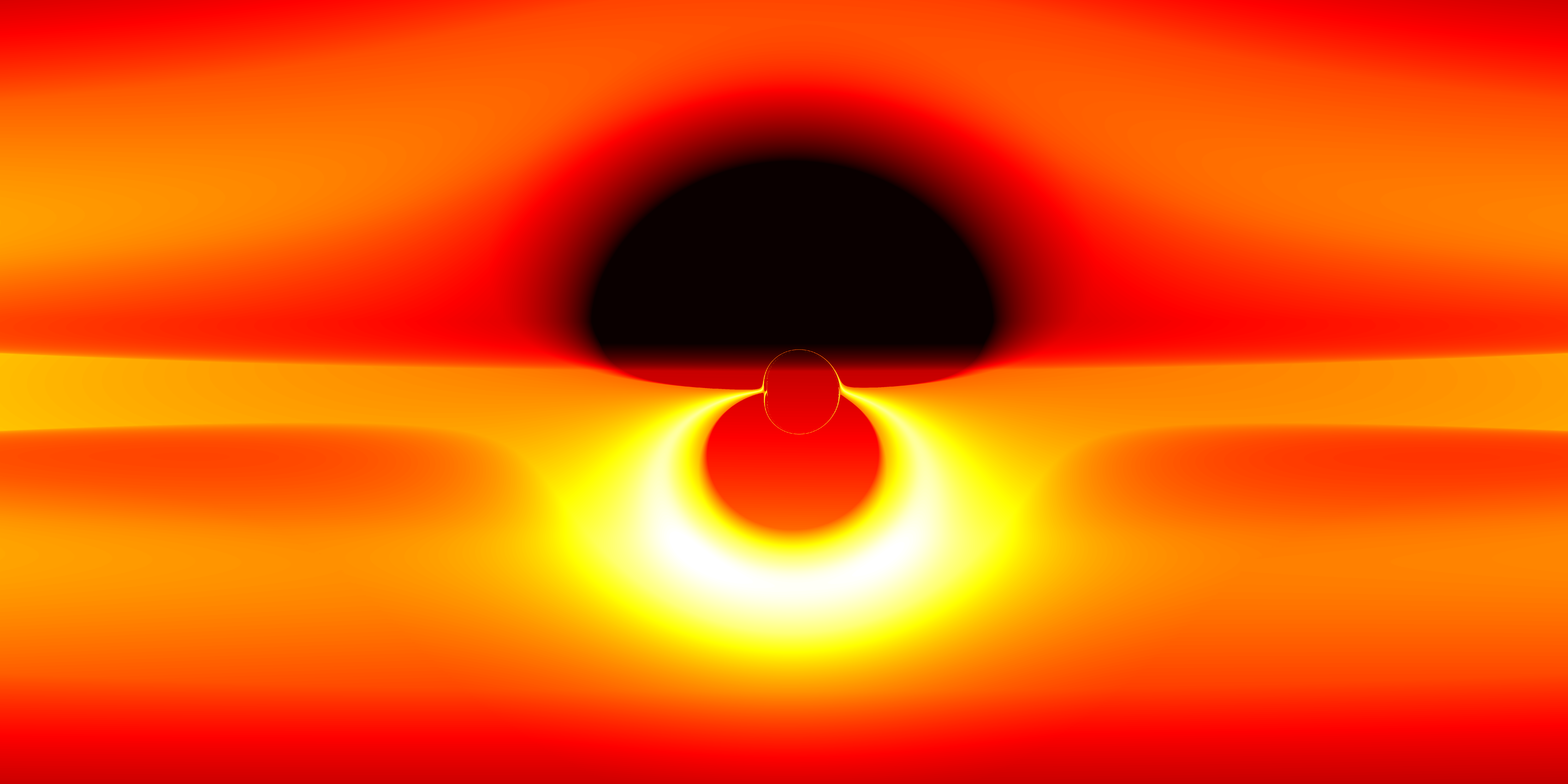}
\includegraphics[width=0.45\textwidth]{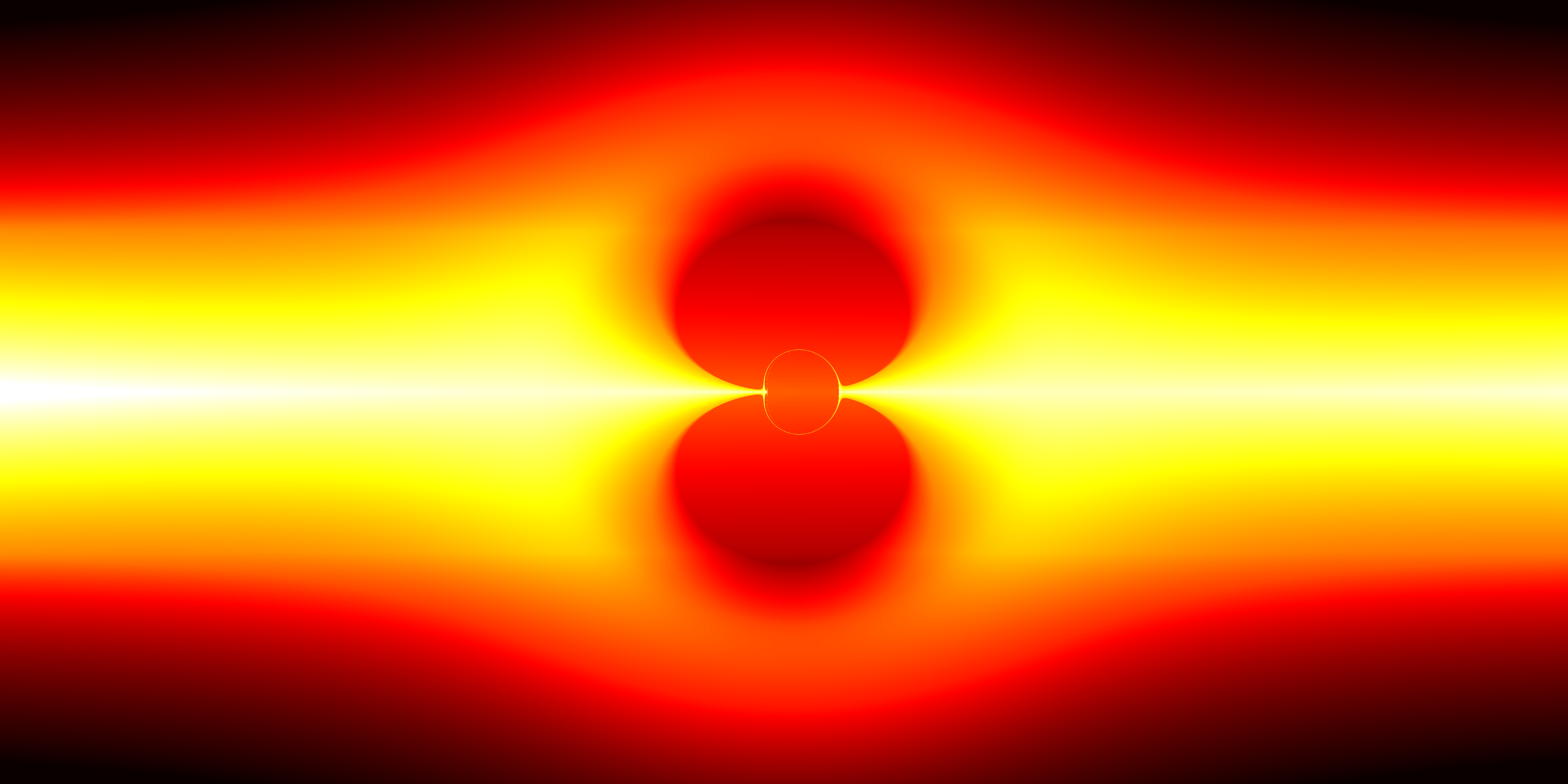}

\caption{Zoom in to the Einstein-Hourglass effect \cite{PRL_companion,PRD_companion} for an edge-on disk orientation at $80^{\circ}$ (top left), $85^{\circ}$ (top right) and $90^{\circ}$ (bottom), around a BH rotating at $a=0.998M$. For these disks we use $H(R)/R=10\%$ instead of a fixed $z$ width. A lemniscate is visible even if the disk is quite thick, while for inclined disks, the lemniscate becomes asymmetric and eventually disappears for high inclinations. In all cases where the lemniscate is well defined, an Einstein ring surrounds it or the visible central features. In the middle of all three images, we can see the light-ring, which is displaced due to the rotation of the BH.}
\label{fig:TT_E-hourglass}
\end{center}
\end{figure*}

\begin{figure*}[htbp]
\begin{center}
\includegraphics[width=0.9\textwidth]{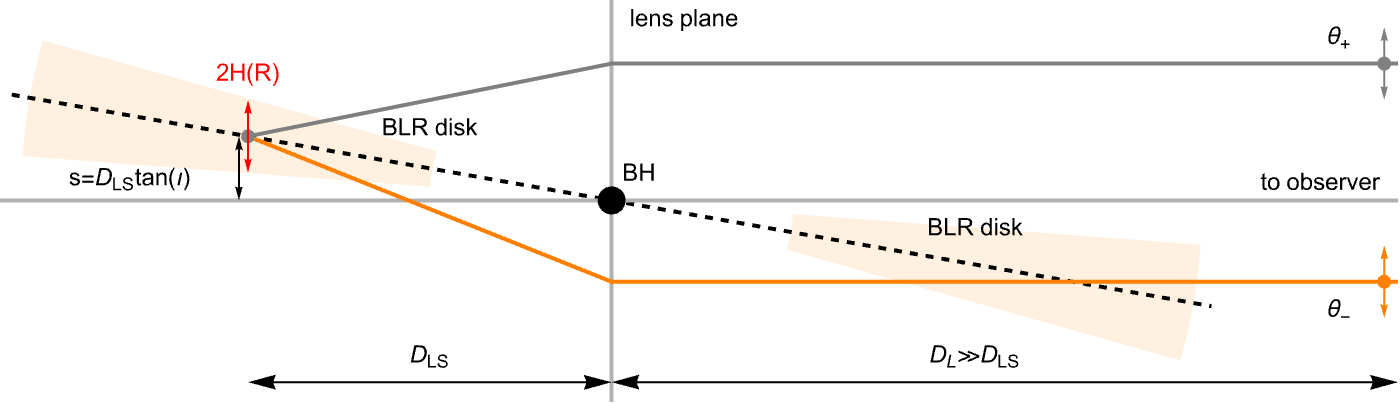}

\caption{Geometry of the lensed, far-field, spectral-line emitting BLR disk at an angle $\iota$ with respect to the line of sight.}
\label{fig:geometry}
\end{center}
\end{figure*}

In \cite{PRL_companion,PRD_companion} we first presented the Einstein-Hourglass effect expected for spectral line imaging of the BH vicinity, for a BH with a spectral line radiation background provided by the colder, more distant, BLR$^{0}$ gas disk,  where the Einstein-Hourglass effect arose from the lensing of the far side of the disk. In that work we used a fixed-width disk as the BH illuminator, as we have done in this work so far, with the disk's z-dimension between $-20M\leq z \leq 20M$. Here we will present a more realistic possibility for the structure of the disk having a wedge-like shape and a constant $H(R)/R$ ratio. We will present the image of such a disk for $H(R)/R=10\%$ (within the range expected from BLR disk models \citep{Bask18}). Such a disk will naturally have a larger than $40M$ vertical extent to its outer edge at $R_{out}=650M$ and make the Einstein-Hourglass effect more prominent and visible for a wider range of inclinations. Here we will present an image model that ray-tracing produces for a simple lensing model of the BH acting as a point-mass lens, extending the discussion in \cite{PRL_companion,PRD_companion} for a wider range of inclination angles while connecting the effects discussed in the previous sections to the inclination and  disk width, besides radial extent, and BH mass. This model is suitable for both non-rotating and rotating BHs and provides adequate qualitative and quantitative descriptions of the key observables in the image and the spectral profile domains.

We first start by showing in \cref{fig:TT_E-hourglass} the images of the central region near the black hole, where we have the BLR disk shown for three viewing angles, at $\theta_0=80^{\circ}$ (top left), $\theta_0=85^{\circ}$ (top right), and $\theta_0=90^{\circ}$ (bottom). These images show very nicely the Einstein-Hourglass effect and how it deforms as one increases the inclination of the disk with respect to the observer's line of sight, until the hourglass image is replaced by the bottom crescent of one of the images of the far disk and the very characteristic top arc formed by the other image of the far disk. As we will see, the critical factor for the change in geometry of the image is the inclination with respect to the vertical extent of the disk or, in our case, the opening angle of the wedge-like disk, defined by $\omega\simeq \tan \omega= H(R)/R$, which is $\omega\sim 0.1 {\rm rad}\sim 5.7^o$ for our model. In the following, we will describe the inclination in terms of the angle of the disk with respect to the observer, $\iota=90^o-\theta_0$, instead of the polar angle $\theta_0$ of the observer. 

\subsection{Beyond edge-on orientations: a general model}
In \cref{fig:geometry} we show a sketch of our lensing geometry, where we have the observer at some inclination $\iota$ with respect to the BLR disk plane, which is on the equatorial plane of the BH. In this setup the BH acts as a point-mass lens and produces two images of the far side of the disk. The light-source plane (i.e., a plane of emission inside the emitting disk) is at a distance $D_{LS}$ from the lens (i.e., SMBH), while the observer is at a distance $D_L \gg D_{LS}$ from the lens. This is the same setup as the one  in \cite{PRL_companion,PRD_companion} where we only considered an edge-on orientation  ($\iota\simeq 0$). Here we will expand our discussion to inclinations beyond edge-on. We will further assume  that the image is dominated by an emission plane in the disk located at $r=R_{in}$ (we will go into more detail regarding this in the  discussion that follows). 

For this geometry, the characteristic lensing scale is the angular size of the Einstein ring $\theta_E^2=4M\frac{D_{LS}}{D_L D_S}$ (in geometric units), where $D_S=D_L+D_{LS}\approx D_L$, which gives in terms of the impact parameter the size of the Einstein ring as $\alpha_E=D_L \theta_E=\sqrt{4M D_{LS}}$. In this setup, we assume an emitting plane within the far side of the BLR disk, every part of which sends light rays towards the observer. Each part of the plane of emission is characterized by its actual position on the observer's sky, $\beta^2=\beta_x^2+\beta_y^2$ (which are angles in the perpendicular to the line of sight directions $x,y$). The SMBH lens creates two images of the emitting area,  the two solutions of the lens equation:
\be \vec{\beta}=\vec{\theta}-\frac{\theta_E^2}{\theta^2}\vec{\theta},\ee
where the angle $\theta$ is the apparent position (image) of the light source. The two images of the point-mass lens are produced in the radial direction from the lens to the source in the image plane and are given by the angles $\theta_\pm=\frac{1}{2}\left(\beta\pm\sqrt{\beta^2+4\theta_E^2}\right)$, where the positive sign means the image on the same side from the lens as the source (defining the positive direction), while the negative sign means the image on the opposite side of the lens \cite{2018bookCongdon}. When the source changes side (for $\beta<0$) the signs are reversed and the negative sign refers to the same side as the source, while the positive sign refers to the opposite side from the source.

\begin{figure}[htbp]
\begin{center}
\includegraphics[width=0.44\textwidth]{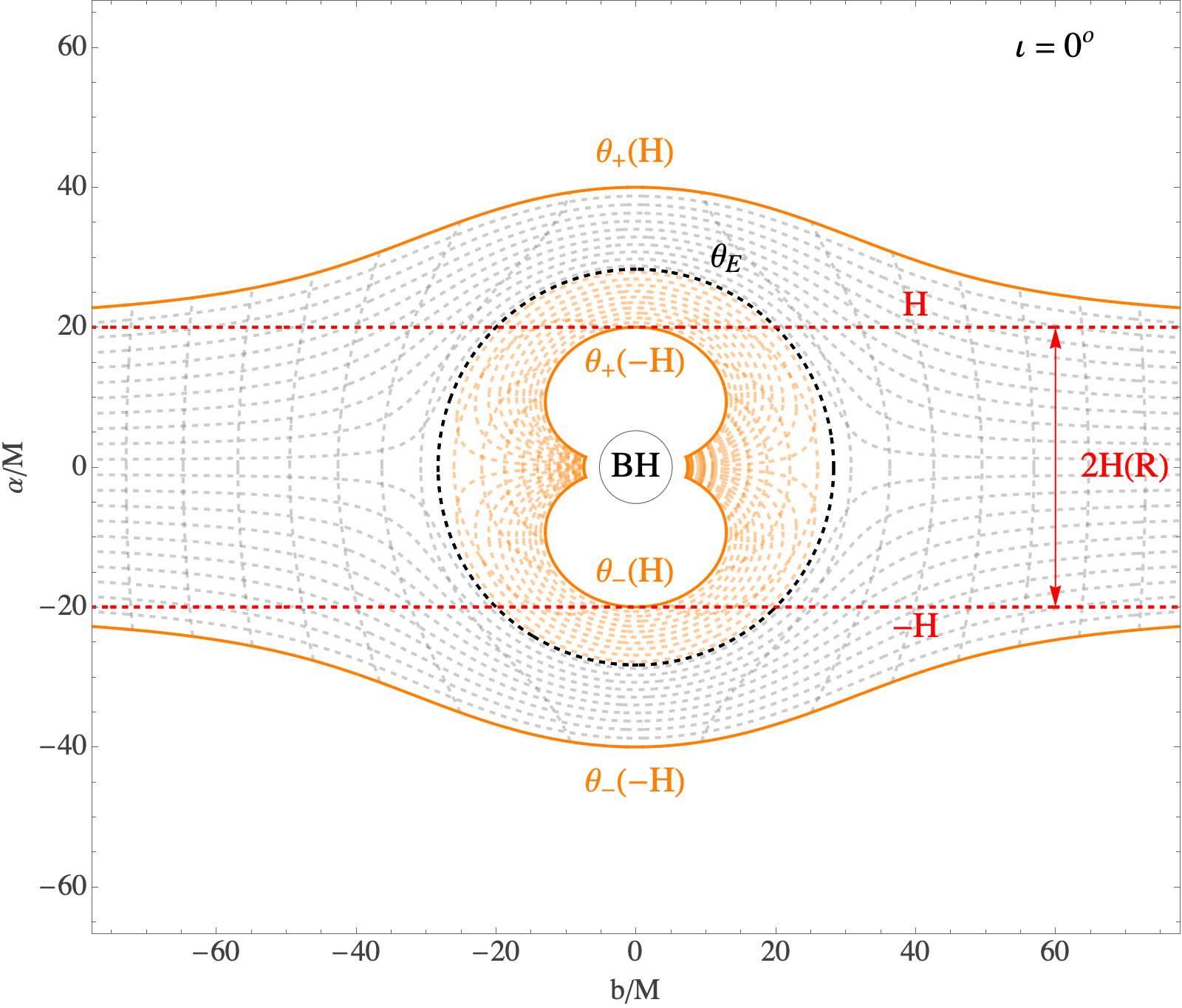}
\includegraphics[width=0.44\textwidth]{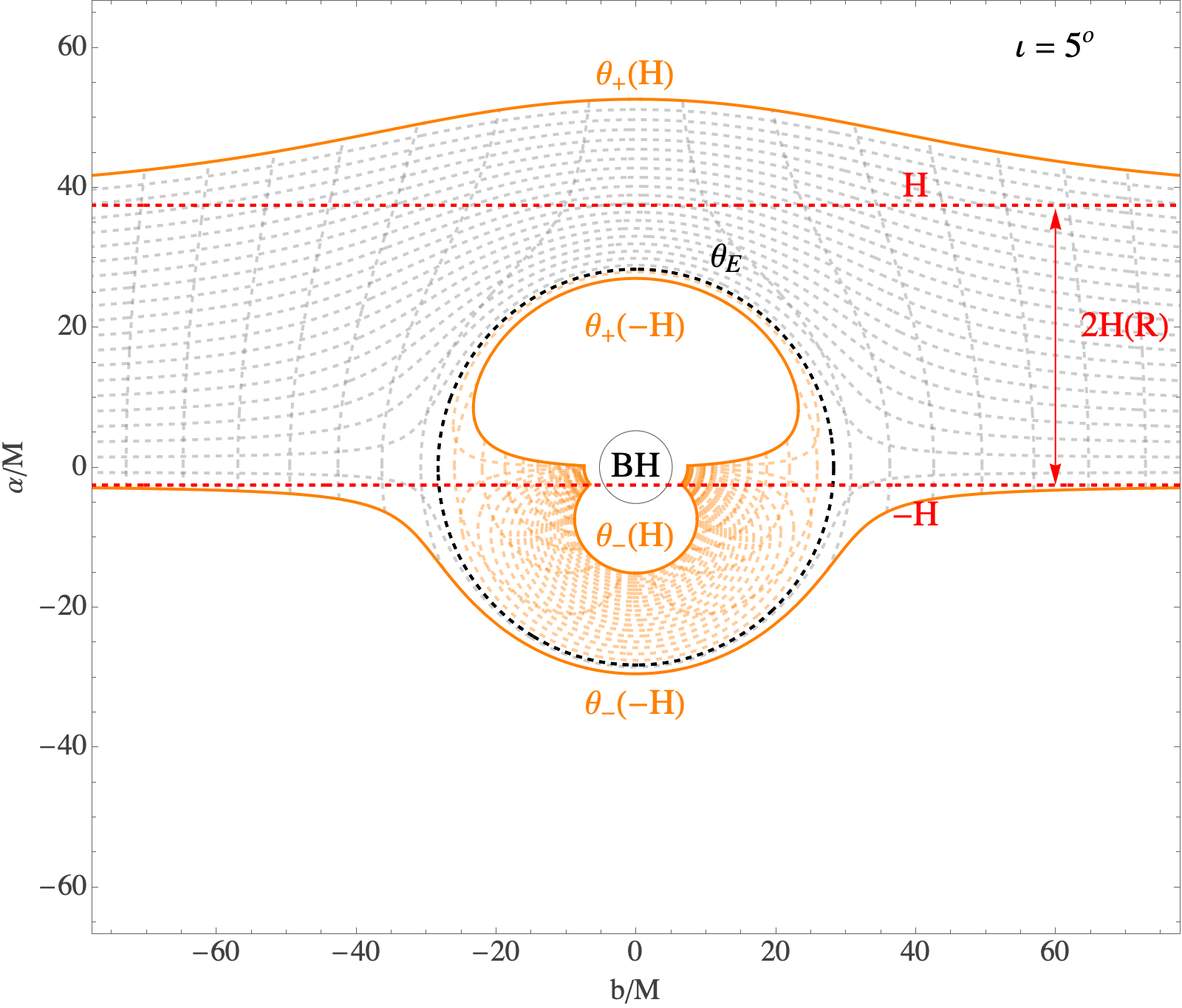}
\includegraphics[width=0.44\textwidth]{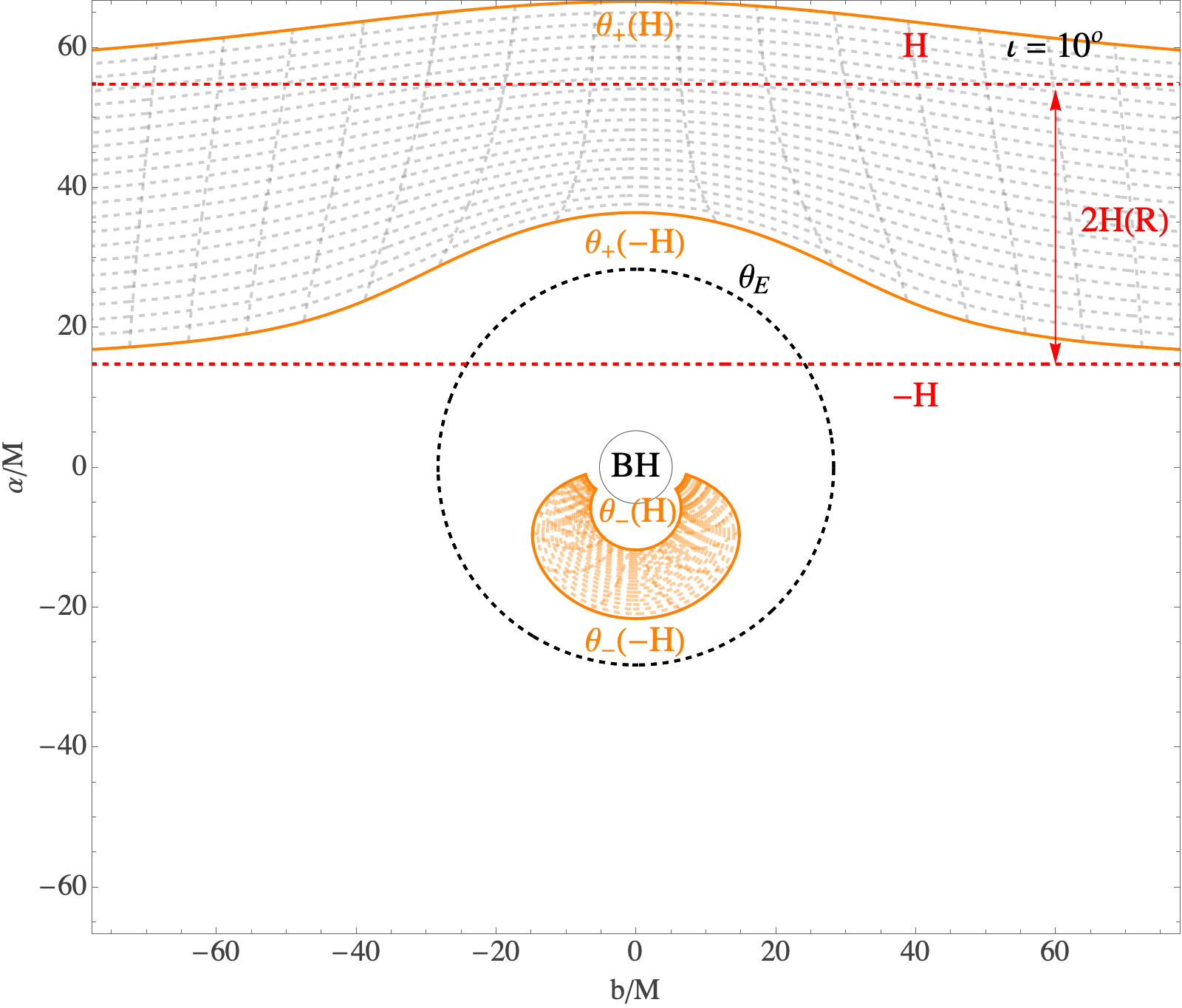}

\caption{Lensed image of the BLR gas disk, for a point-mass lens model, and $\iota=0^o, 5^o$, and $10^o$. The figures indicate the corresponding images of the emission plane and its boundaries.}
\label{fig:point_lens}
\end{center}
\end{figure}

For an extended source, like the far-field BLR$^{0}$ gas disk, the phenomenology of the images depends on whether there is spectral line emitting material behind the SMBH or not. As \cref{fig:geometry} shows and as we can see from $\theta_\pm$, the source with $\beta>0$ has two images, the $\theta_+\geq \theta_E$ that is outside the Einstein ring (for $\beta<0$ the one outside is the $\theta_-$), and the $\theta_-<0$ with $ |\theta_-|<\theta_E$ which is on the other side of the lens from the source (minus sign) and is inside the Einstein ring (for $\beta<0$ the one inside the Einstein ring is the $0<\theta_+<\theta_E$). The emitting  material that is around $\beta\simeq 0$, has its images at $\theta_\pm\approx \pm\theta_E+\beta/2$ and the images are attached to the inner and outer sides of the Einstein ring curve. On the other hand, the material that is far from $\beta = 0$ and is also outside the Einstein ring, with $\beta \gg \theta_E$, will have images that are $\theta_+\approx \beta$ and $\theta_-\approx-\theta_E^2/\beta$, i.e., the one image will be close to the actual source, while the other will tend to approach the lens from the opposite side. This means that as long as the far side of the disk has part of it behind the SMBH, the lensed image will trace a region on both sides of the Einstein ring, forming in this way the Einstein-Hourglass effect. If the inclination of the disk with respect to the observer is such that there is no material behind the SMBH (all of it for example is above the black hole with respect to the observer's line of sight), then the images of the disk detach from the Einstein ring and form two distinct images, one outside arcing over the Einstein ring and one inside on the opposite side forming a crescent. Under these conditions, the Einstein-Hourglass has disappeared. For a wedge-shaped disk, like the one we are discussing here, the critical angle for which there is no material behind the SMBH, and the Einstein-Hourglass is lost, is the angle given by the opening of the disk, i.e., $\iota_c\simeq \tan \iota_c= H(R)/R$, which is $\iota_c\sim 5.7^o$ for our disk.\footnote{We will assume in general that angles up to around $\iota\simeq15^o-20^o$ are small and that $\iota\simeq\tan\iota$.} This can be seen for our ideal model in \cref{fig:point_lens}, where the behavior matches exactly what we have observed in \cref{fig:TT_E-hourglass}.  

\begin{figure}[htbp]
\begin{center}
\includegraphics[width=0.44\textwidth]{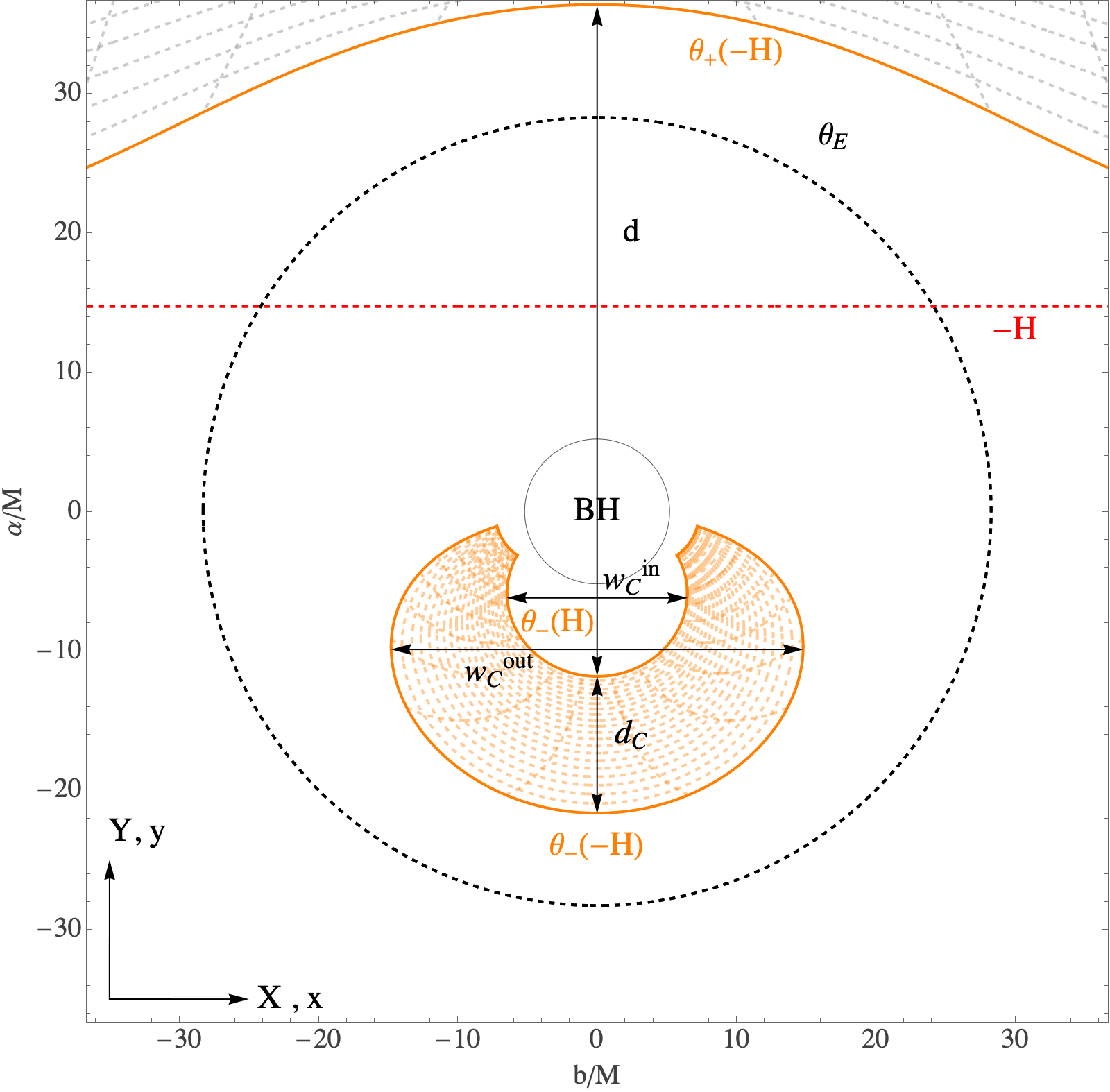}

\caption{Magnification of the central region of the lensed image of the BLR disk for a point-mass lens model and  $\iota=10^o$. The figure indicates the corresponding images of the emission plane, its boundaries, and observables $d, d_C, w_C^{out}$, and~$w_C^{in}$.}
\label{fig:point_lens_obs}
\end{center}
\end{figure}

Once the Einstein-Hourglass line brightness distribution is no longer discernible, there is no way to phase-center the corresponding interferometric image and deduce the BH light ring {\it relative } angular shift and properties, as discussed for edge-on orientations in \cite{PRL_companion,PRD_companion}. However, the distant BLR disk image does allow other possibilities. We have assumed in our emission and lensing model that the light is coming from a plane within the disk at some distance from the lens $D_{LS}$ (see \cref{fig:geometry}). One can take every point on that emission plane and map it into two images, as \cref{fig:point_lens} shows. If one takes the actual positions of the boundary of the disk at $z=\pm H(R)$ from the mid-plane of the disk (which is the equatorial plane of the SMBH), for our geometry these would be horizontal lines in our image plane and are depicted as red dashed lines in \cref{fig:point_lens} indicated with $\pm H$, with coordinates $D_L \vec{\beta}_{\pm H}= (D_L \beta_x,D_L \beta_y)=(x,y_{eq}\pm H)$, where $x$ is along the $b$ impact parameter, while $y$ is along the $\alpha$ impact parameter and $y_{eq}$ corresponds to the $y$ position of the equatorial plane. The coordinates $(x,y)$ as defined are impact parameters in units of BH mass and can define a vector $\vec{x}$ on the source plane. These boundaries will each form two images at positions $D_L \vec{\theta}_\pm(\pm H)= (D_L \theta_x,D_L \theta_y)=(X(x),Y(x))=\vec{X}(\vec{x})$, where $\vec{X}$ is a vector on the image plane. In \cref{fig:point_lens} we have indicated the two boundaries and their four corresponding images, where the images are in orange. With our new parameterization in terms of impact parameters for the true position $\vec{x}=(x,y)$ and the image positions $\vec{X}=(X,Y)$, the lens equation takes the form 
\begin{align} 
D_L\vec{\beta}&=D_L\vec{\theta}-\frac{D_L^2\theta_E^2}{D_L^2\theta^2}(D_L\vec{\theta})\Rightarrow\nn\\
\vec{x}&=\vec{X}-\frac{\alpha_E^2}{|\vec{X}|^2}\vec{X}.
\end{align}
If we now assume that the source and image are on the $y$-axis (i.e., $x=X=0$), we can have the two images of a source at position $y$ as 
\be 
Y_\pm= \frac{1}{2}\left(y\pm\sqrt{y^2+4\alpha_E^2}\right).
\ee
In terms of these solutions we can write the $Y$ image positions of the upper boundary of the disk at $z=+H$, which corresponds to $y=s+H$ since the mid-plane of the disk is at the position $s=D_{LS}\tan \iota$ as shown in \cref{fig:geometry}, as 
\be 
Y_{+H}^\pm=\frac{1}{2}\left[(s+H)\pm\sqrt{(s+H)^2+4\alpha_E^2}\right],
\ee
while the position of the image of the bottom boundary, at $z=-H$ and $y=s-H$, as 
\be 
Y_{-H}^\pm=\frac{1}{2}\left[(s-H)\pm\sqrt{(s-H)^2+4\alpha_E^2}\right].
\ee
From these expressions, we can form the following observable quantities. The first is the height of the central opening of the image of the disk, which is the vertical distance between, as we see in \cref{fig:point_lens,fig:point_lens_obs}, the image $Y_{-H}^+$ at the top minus the image $Y_{+H}^-$ at the bottom, i.e.,
\begin{align} 
Y_{-H}^+ - Y_{+H}^-=&\frac{1}{2}\left[(s-H)+\sqrt{(s-H)^2+4\alpha_E^2}\right]\nn\\
&-\frac{1}{2}\left[(s+H)-\sqrt{(s+H)^2+4\alpha_E^2}\right]\nn\\
=&\frac{1}{2}\left[\sqrt{(s+H)^2+4\alpha_E^2}\right.\nn\\
&\left.+\sqrt{(s-H)^2+4\alpha_E^2}\right]-H.
\end{align}
For our configuration, where $\alpha_E^2=4MD_{LS}\simeq4MR_{in}$, when $s=0$ at the Einstein-Hourglass edge-on configuration, the height of the inner region without emission from the far side of the disk is 
$d\equiv Y_{-H}^+ - Y_{+H}^-=40M$, which is what we observe. At edge-on inclination, the height $d$ of this clear region depends only on the vertical extent of the disk $H$ and the size of the Einstein ring $\alpha_E$, which depends only on $R_{in}$ since this is the emission surface we have chosen. But the disk has material that emits from larger distance as well, wouldn't that material's emission change the boundaries in \cref{fig:point_lens} affecting the size of the clear area? The answer is no, the inner boundary of the area without any emission from the far-side disk is always given by the nearest emitting surface for these geometries. This is an observable that relates the parameters $\left(M,R_{in},H(R_{in}),\iota\right)$ of the disk.
%
%
This observable is available for the full range of inclinations that we are investigating, i.e., for $0^o\leq\iota\leq20^o$.

Another visible feature in inclinations beyond the edge-on inclination, and in particular for $\iota>\iota_c$, is a crescent shape that appears within the Einstein ring (see \cref{fig:point_lens,fig:TT_E-hourglass,fig:point_lens_obs}). From the boundaries we have defined in \cref{fig:point_lens,fig:point_lens_obs}, we can estimate the vertical thickness of this crescent (at $X=0$) to be,
\begin{align}
Y_{H}^- - Y_{-H}^-=&\frac{1}{2}\left[(s+H)-\sqrt{(s+H)^2+4\alpha_E^2}\right]\nn\\
&-\frac{1}{2}\left[(s-H)-\sqrt{(s-H)^2+4\alpha_E^2}\right]\nn\\
=& H+\frac{1}{2}\left[\sqrt{(s-H)^2+4\alpha_E^2} \right.\nn\\
&-\left. \sqrt{(s+H)^2+4\alpha_E^2}\right].
\end{align}
The vertical thickness of the crescent $d_C \equiv Y_{H}^- - Y_{-H}^-$ is another observable that relates the parameters of the SMBH-disk system. 

\begin{figure*}[htbp]
\begin{center}

\includegraphics[width=0.9\textwidth]{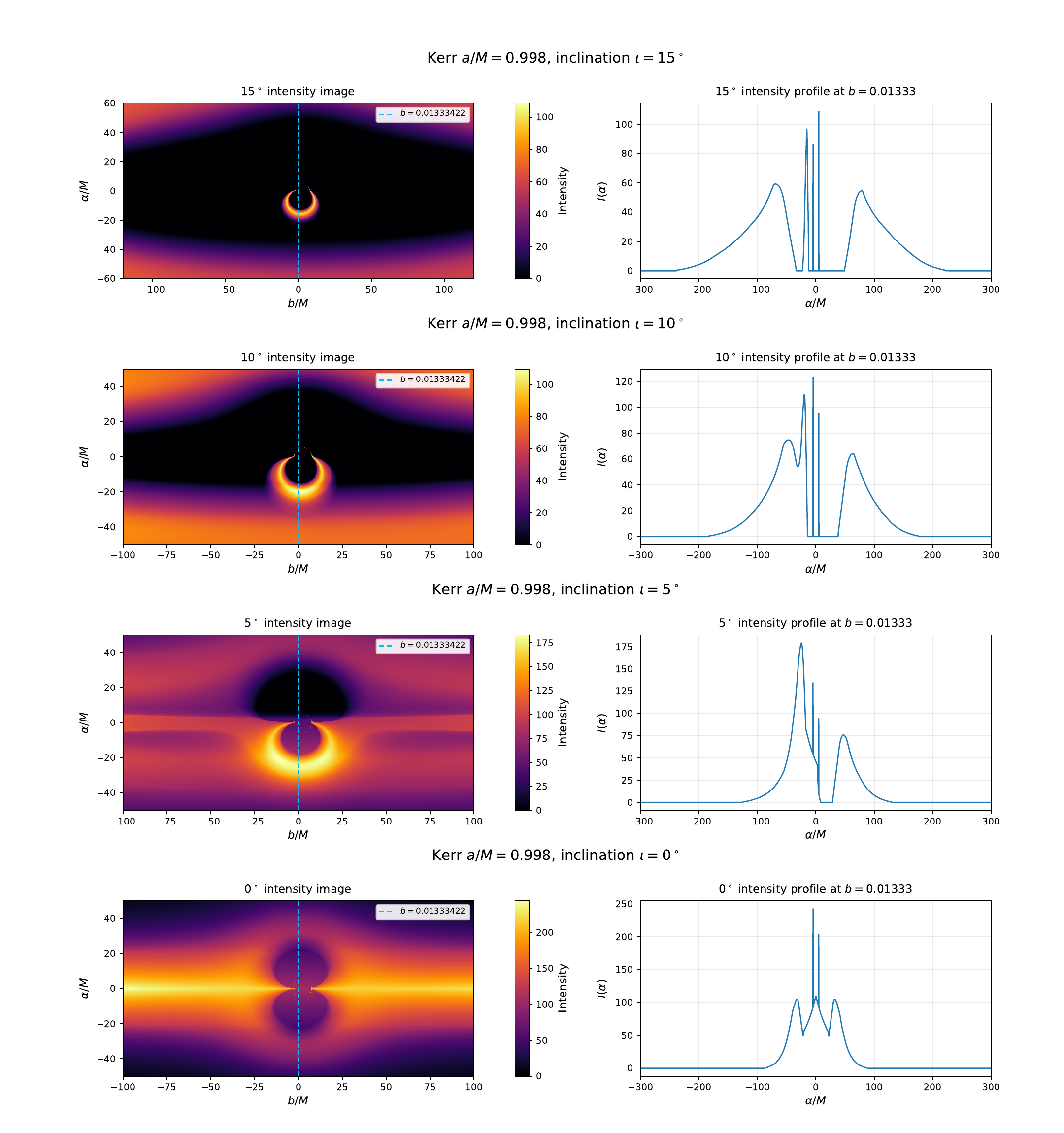}

\caption{Zoom-in to the Einstein-Hourglass and the lower crescent (left panels) with intensity cross-sections along the $b\approx0$ axis (right panels), that indicate where the various images of the disk start along the $\alpha$ direction for different inclinations.}
\label{fig:TT_E-hourglass2}
\end{center}
\end{figure*}

One more observable related to the crescent is its horizontal width $w_C$ (along $X$). There are two widths to consider, the inner width and the outer width. One could estimate the width of the crescent by finding the horizontal turning points of the image $\vec{X}_{-H}^-$ for the outer and $\vec{X}_{H}^-$ for the inner (the notation for the boundaries here is the same as for $Y$), as functions of $x$. The width would then be given by the difference between the $X$ positions of the two turning points left and right for each case. This quantity though is a little more difficult to express, so here we will give a rough approximation for it. The outer edge of the crescent (at $X=0$) is given by the curve $Y_{-H}^- = \frac{1}{2}\left[(s-H)-\sqrt{(s-H)^2+4\alpha_E^2}\right]$, while the inner is given by the curve $Y_{H}^- = \frac{1}{2}\left[(s+H)-\sqrt{(s+H)^2+4\alpha_E^2}\right]$. Making the rough approximation that $s-H,s+H\gg\alpha_E$, these two can be expanded to give $Y_{-H}^- = \frac{\alpha_E^2}{s-H}$ and $Y_{H}^- = \frac{\alpha_E^2}{s+H}$. One can see from the lens equation that in this approximation, the image of the $z=-H$ edge of the accretion disk is a circle tangent to the $Y=0$ axis at the position of the lens, with a diameter of $\frac{\alpha_E^2}{s-H}=\frac{4MR_{in}}{\iota R_{in}-H}$, while the image of the $z=+H$ edge of the accretion disk is a similar circle of diameter $\frac{\alpha_E^2}{s+H}=\frac{4MR_{in}}{\iota R_{in}+H}$. Therefore, the outer and inner widths of the crescent in this approximation are, 
\bear w_C^{out}&=&\frac{4MR_{in}}{\iota R_{in}-H},\\
 w_C^{in}&=&\frac{4MR_{in}}{\iota R_{in}+H}.
\eear
This approximation of the outer width does poorly for very small inclinations, but is not bad for larger inclinations, while the inner width $ w_C^{in}$ is a much better approximation for small inclinations apart from very close to edge-on and seems to not do so well for larger inclinations. All these observables can be seen in \cref{fig:point_lens_obs}.
The crescent, as we have described previously, exists for inclinations $\iota>\iota_c$. For inclinations $\iota<\iota_c$, the outer edge of the crescent, which is the $\theta_-$ image of the $z=s-H$ boundary ($\theta_-(-H)$ in \cref{fig:point_lens}), turns over to the upper side of the disk inside the Einstein ring ($\theta_E$) and forms the upper lobe of the Einstein-Hourglass. In that case, $w_C^{out}$ measures the inner width of the upper lobe of the hourglass instead of the outer width of the crescent and therefore remains a viable observable. In the transition from inclinations above $\iota_c$ to below, we lose the observable $d_C$ for the crescent.\footnote{In reality, the observable $d_C$ is still there and measures the vertical width of the lower part of the Einstein-Hourglass, but this is practically difficult to measure from the actual image of the disk, because the bottom edge is hidden behind the near-disk emission.} 
The disk images out of which the aforementioned observables could be extracted, can be seen in \cref{fig:TT_E-hourglass2} for inclinations between $\iota=0^o-15^o$, where we have also plotted a vertical cross section of the intensity profile along the line $b\simeq0$. The cross sections highlight which of the boundaries could be measured or estimated. It is worth noting here that all the observables we have discussed are either vertical heights or horizontal widths of lensing features. This means that they are not particularly affected by the rotation of the SMBH, which would tend to displace these features horizontally. Also, which way is up is determined by the spin direction of the SMBH and this is how we orient our system. The picture painted here is symmetric with respect to which way the inclination is relative to the equatorial plane, so one could define the same things properly reversed if the inclinations of the disk were negative.    
%
%

In our expanded model, we have five unknowns instead of the two we had for the edge-on orientation, so we need more equations if we are to constrain all the parameters. So far we have discussed four observables related to the image of the BLR disk which, depending on the inclination, can be reduced to three. However, there are additional observables to consider from the spectral line profile of the entire BLR$^{0}$ disk, and from the zoomed-in images of the light-ring area.

\begin{figure*}[htbp]
\begin{center}
\includegraphics[width=0.22\textwidth]{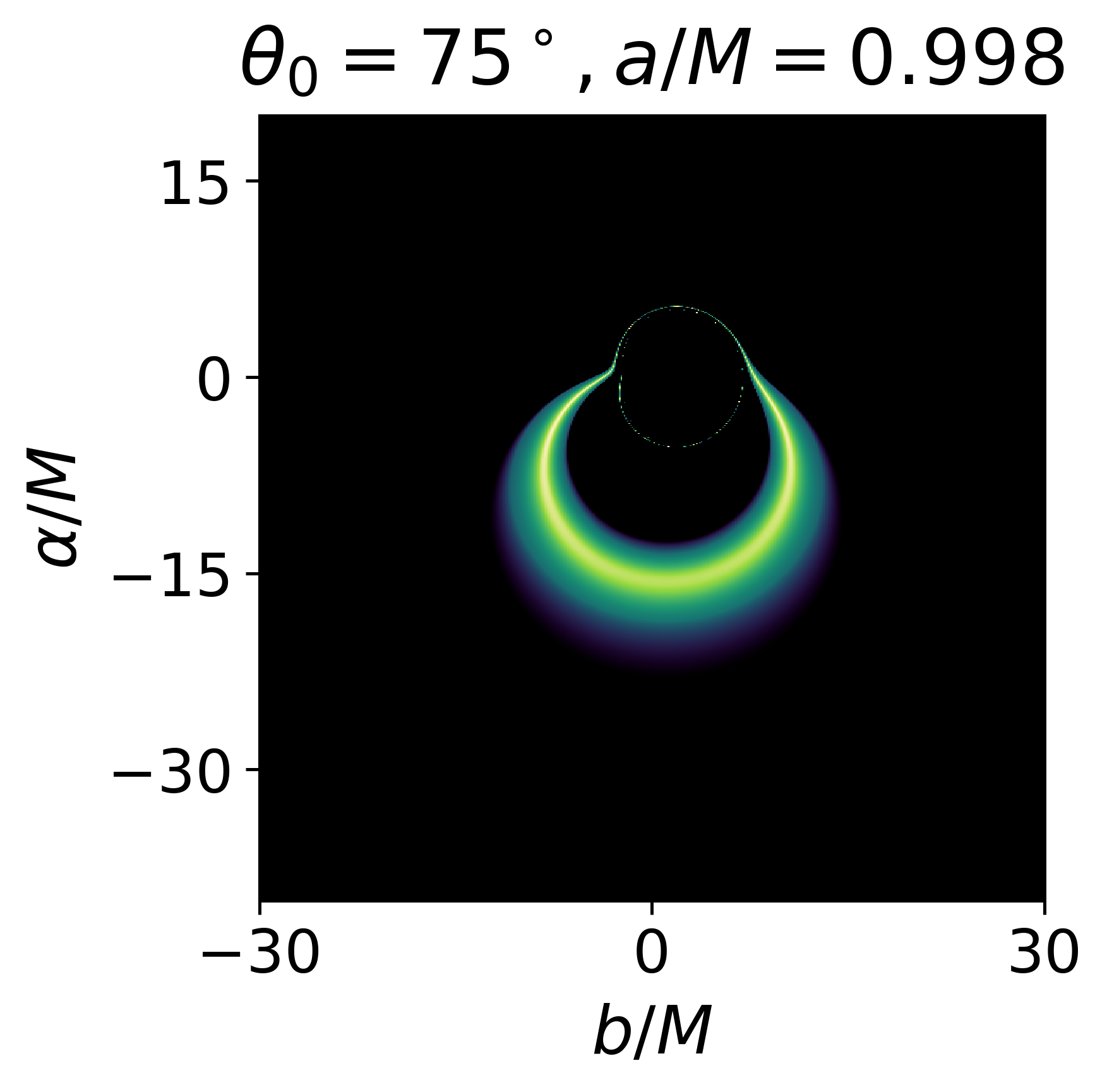}
\includegraphics[width=0.22\textwidth]{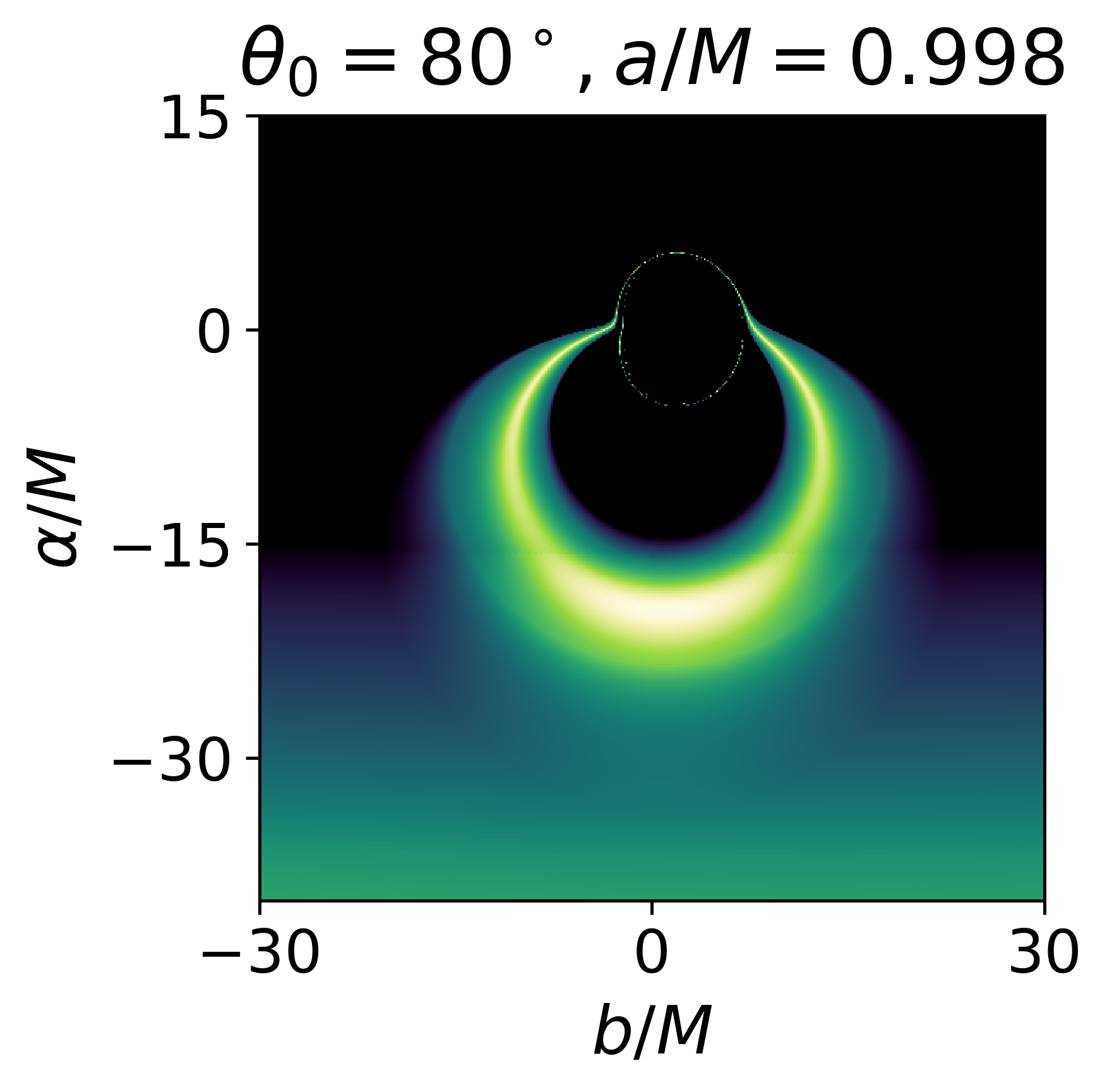}
\includegraphics[width=0.22\textwidth]{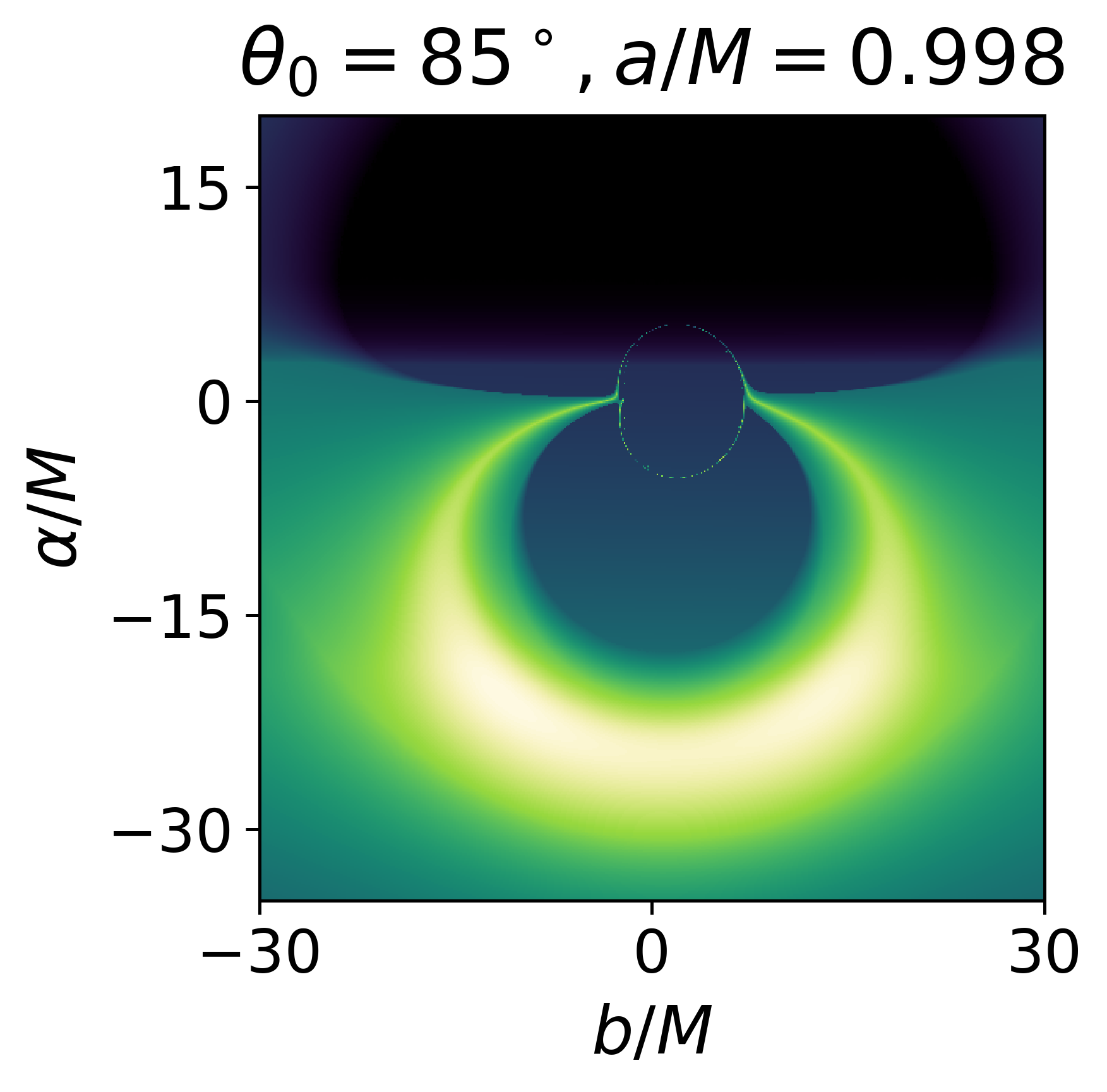}
\includegraphics[width=0.22\textwidth]{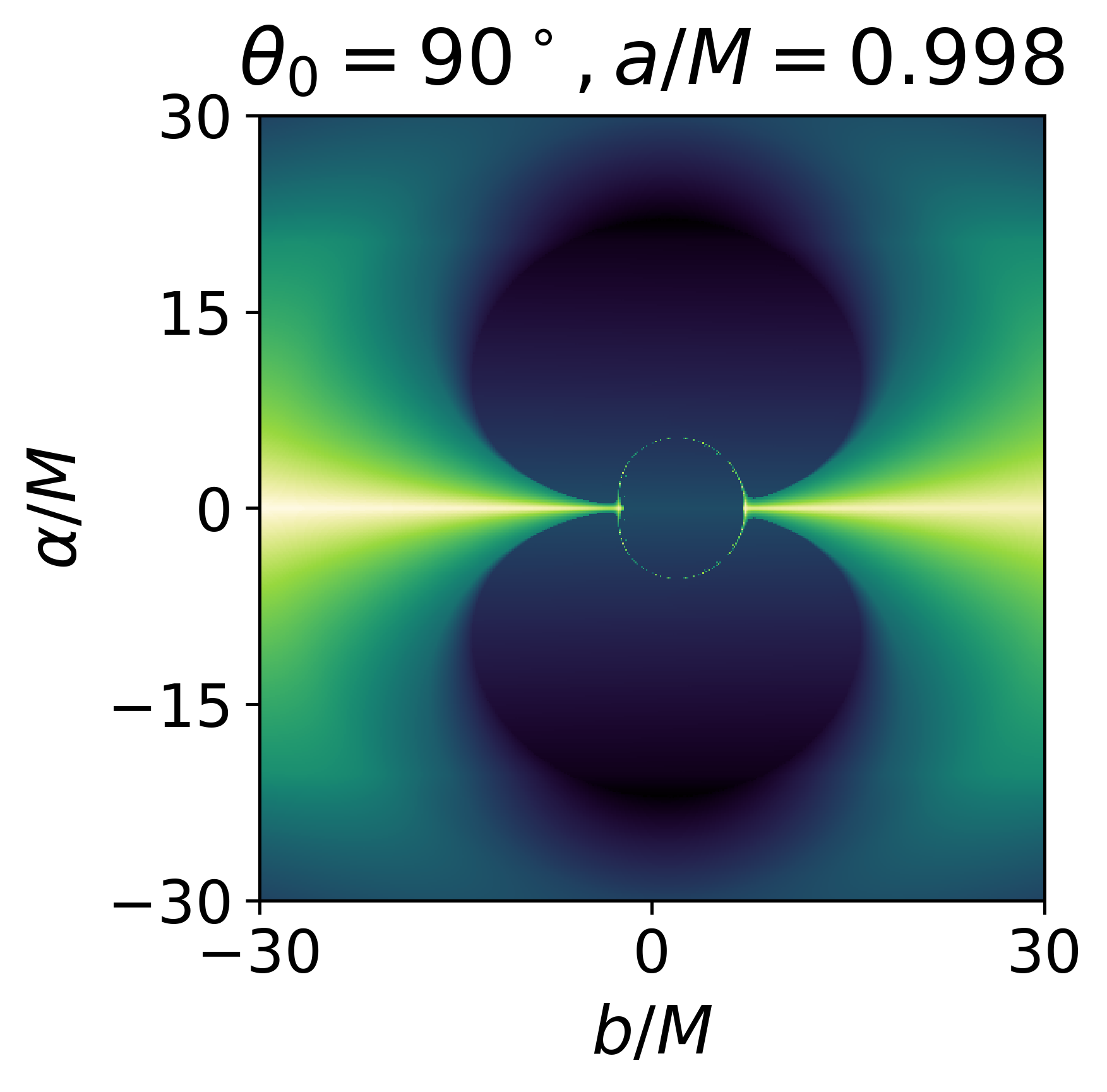}
\includegraphics[width=0.44\textwidth]{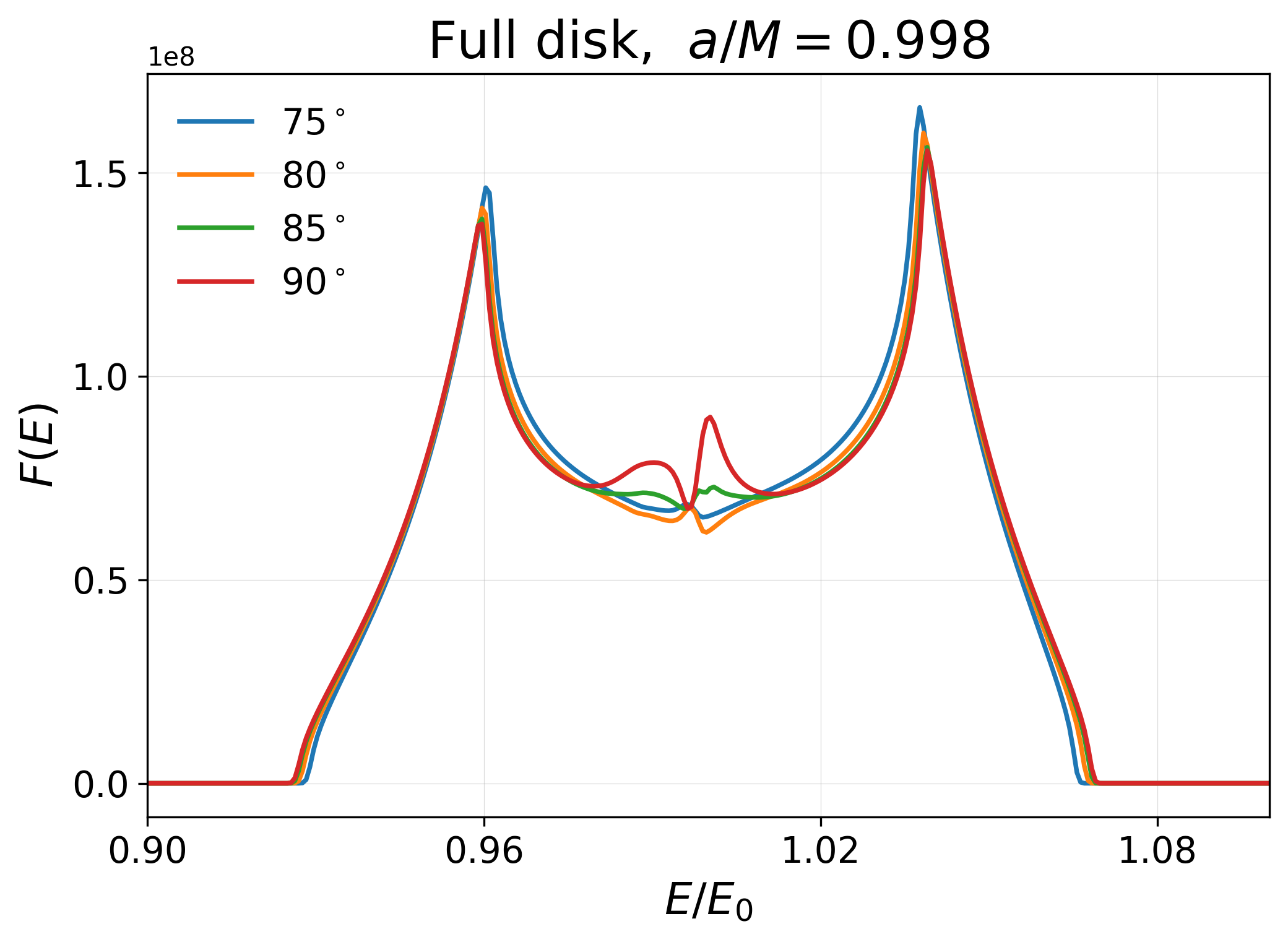}
\includegraphics[width=0.44\textwidth]{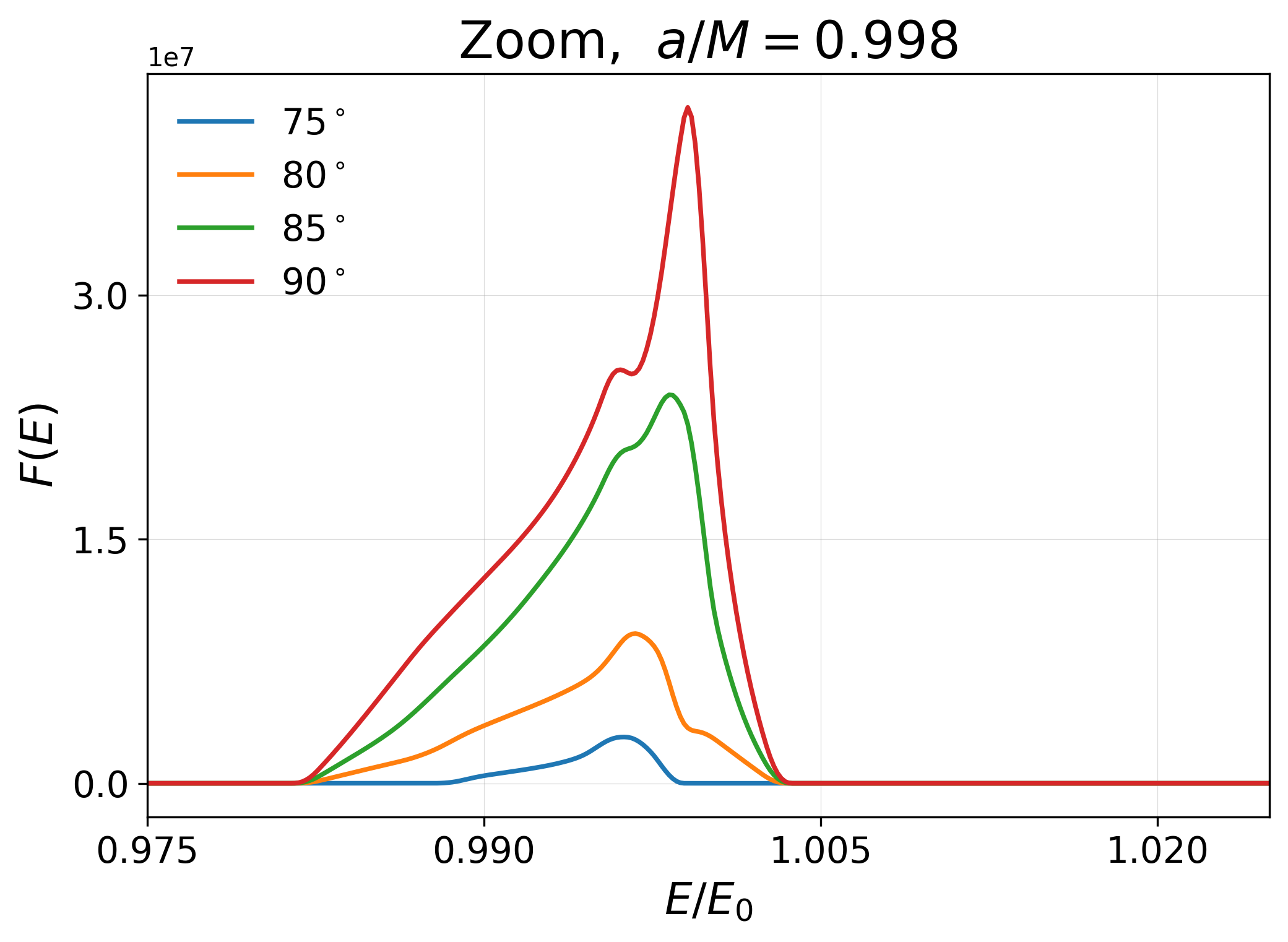}

\caption{Images and spectra of the disk modeled after the BLR of the AGN in NGC 3147. The top row shows a zoom-in of the central region near the SMBH for various inclinations, labeled by the polar angle $\theta_0=90-\iota$. The bottom row shows, on the right, the spectra of the regions shown on the top row, and on the left, the total spectra of the disk for the same inclinations. At $\theta_0=90^o$ one can also see the double peak in the middle coming from the lensed far side of the disk.}
\label{fig:TT_E-hourglass-spectrum}
\end{center}
\end{figure*}

As we have discussed previously, the light-ring and the near-light-ring (the crescent) observed spectrum is traced by spectral line radiation that arrived almost entirely radially from the orbiting gas towards the BH at the center. These rays therefore mainly encode the information about the total gravitational redshift (gravitational+transverse Doppler) from the point of emission, i.e., for our model a frequency shift due to the potential between $R_{in}$ and $R_{out}$,
$ 
\left(\frac{\Delta \nu}{\nu}\right)_g=\frac{3M}{2R_{disk}},\nn
$
which is what we see in \cref{fig:TT_zoom}. This gives a constraint between the mass of the black hole and the location of emission. Therefore, for inclinations above $\iota_c$ where we can have the crescent forming clearly, we could use its spectrum to constrain the ratios $M/R_{in}$ and $M/R_{out}$. In addition, the width of the crescent will be imprinted in the width of the spectrum, as we have said, according to the expression
\be \label{eq:S_width_C}
\left(\frac{\Delta \nu}{\nu}\right)=\sqrt{\frac{M}{ R_{in}}}\frac{w_C^{out}\cos\iota}{R_{in}},
\ee
where we have set $\Delta b=w_C^{out}$ and expressed $\theta_0$ in terms of $\iota$. From the discussion in this section it becomes clear why we previously used $R_{in}$ for the radius in this expression, since this is the emission region that defines the edge of the crescent, while from our previous discussion the main contribution will be to extend the red side of the spectrum by half of this amount. 
In addition, from the full spectrum of the accretion disk and the broadening it has due to Keplerian rotation, as we have also discussed previously, we have an additional relation between the inclination $\iota$ and $M/R_{in}$, i.e., 
$
\left(\frac{\Delta \nu}{\nu}\right)_K=\sqrt{\frac{4M}{R_{in}}}\cos \iota
$. These are three additional spectral observables, four if one counts the width and the center of the zoomed-in spectrum. To illustrate all these, in \cref{fig:TT_E-hourglass-spectrum} we have, at the top row, images of the inner part of the disk for four inclinations, $\iota=0^o, 5^o, 10^o, 15^o$, from right to left. In the two on the left, we can see the crescent and its observables for the inclinations $\iota>\iota_c\simeq5.7^o$, as we discussed above, i.e., $d_C, w_C^{in}, w_C^{out}$. In the two on the right, we are at $\iota<\iota_c$ and we have the two lobes of the Einstein-Hourglass for which we can measure the width (upper, $w_C^{out}$, and lower, $w_C^{in}$) and the combined height of both of them, which is equal to $d$.  
The bottom row has two spectra, on the left the spectra of the whole disk for the various inclinations, and on the right we have the spectra from only the regions that the top row depicts. This means that the $\theta_0=75^o$ ($\iota=15^o$) spectrum corresponds to the spectrum of only the crescent shown on the left. This spectrum, as with \cref{fig:TT_zoom,fig:TT_spectra}, is spread around the $0.005$ shift due to gravitational redshift. Similarly, combining the gravitational-redshift band with the red-side extension from Eq.~\eqref{eq:S_width_C} and the line's intrinsic width, we estimate a line width of around 0.011, consistent with what we see. The other spectra however, are affected by the presence of the near-side disk emission, because for these inclinations part of the near-side disk is inside our observing window in front of the lensed image. While the spectra are still distributed around the position of the gravitationally red-shifted line, the observed width has to do with the width of the observing window, from $-30M$ to $30M$, which gives a line width of around $0.022$ for all three spectra. Even so, the information for the gravitational redshift (that constrains $M/R_{in}$ and $M/R_{out}$) combined with the other observables is still useful. In the full-disk spectra we can see that the width of the line is for all inclinations around $0.14$, with very little sensitivity on the inclination. This is what we expect from the Keplerian broadening of the spectral line, given by Eq.~\eqref{eq:Kepler_broad}, since $\cos\iota\sim1$ for these inclinations and $\sqrt{4M/R_{in}}\sim0.14$. 

We therefore have identified a set of observables  encoding the information for the unknown parameters of the BH-(BLR disk) system, namely $(\iota, R_{in}, R_{out}, H, M)$, related by a set of equations from the image and the spectra. The observables from the images offer three independent equations for all inclinations, while the spectra can additionally constrain $M/R_{in}$ and $M/R_{out}$, closing in this way the system and determining all the unknowns.

\subsection{Interferometric imaging: some remarks}

In interferometric spectral line imaging of IR-bright lines, whose emission outlines the BH $''$illuminator$''$ (i.e. the  BLR$^{0}$ disk) \citep{PRD_companion, PRL_companion},  {\it the inclination can be extracted independently of the lensed-disk line emission features near the BH}, by using the position-velocity channel maps of the extended (unlensed) BLR line emission.  This is a standard  interferometric technique for line emitting disks, galactic, protoplanetary or BLR ones. Such knowledge of $\iota $ will add robustness in modeling the remaining observables. Using such a (4+1)-parameter model (4 remaining + 1 inferred from interferometry) to fit the lensed spectral line images (\cref{fig:TT_zoom,fig:TT_E-hourglass,fig:TT_E-hourglass2,fig:TT_E-hourglass-spectrum}) obtained via IR spectral line interferometry, in combination with the corresponding spectral line profiles of the Einstein-Hourglass and other BH light-ring features can robustly yield BH masses and constrain our model and even the spin (for the near-edge on lines of sight) either in the line-brightness domain, or in the  interferometric $V(u, v)$ visibility domain, using techniques  outlined in \citep{PRD_companion}. The 5-parameter simplicity underlying the lensed line brightness distributions can make such fits very robust irrespective of where they are performed, on the image $I_{\nu}$, or the $(u,v)$ plane.  Such techniques have already been used in near-IR  interferometric GRAVITY observations of BLR$^{+}$ (the ionized part of the BLR) using 14-parameter BLR$^{+}$ models \citep{Gr18, Gr21, Gr24}. In our example, the strongly-lensed disk features can be used to extract BLR$^{0}$ structural characteristics (e.g. $R_{in}, H/R$),  besides the BH-related quantities such as M (for lines of sight up to $\iota\sim 20^{0}$ above the BH-BLR disk plane!) and  spin (only for edge-on-inclination lines of sight \cite{PRD_companion}).

The spectral-line nature of the BH background emission allows certain phase calibration techniques to be used that enable the extraction of structural information for the BH-(inner BLR disk) system for scales well below the resolution limit of the IR interferometer, relaxing the brute force resolution requirements that resolving the Einstein-Hourglass or the light ring features would entail \citep{PRD_companion}. The effects described here are unique to spectral line radiation backgrounds for BHs in galactic centers as provided by the far-field BLR$^{0}$ disk.
Nevertheless luminous near-IR BLR$^{+}$ lines like Br$\gamma$ and  Paschen$\alpha$ (already imaged by GRAVITY) could still be utilized to 
showcase strongly-lensed  features for lines of sight up to $\iota $$\sim$$20^{0}$ above the BH-BLR disk plane, where dust and/or Compton thick gas absorption by the outer AGN gas tori could be reduced. However the BLR$^{0}$ is expected to have much richer SLEDs than the BLR$^{+}$ at near-IR and far-IR wavelengths, and is thus suited for providing multiple spectral line backgrounds to BHs in galactic centers. 
 
 We conclude by noting that no radio-bright lines are expected from the hot inner accretion disks of BHs. Thus EHT  interferometry cannot utilize the methods presented here, and its methods will  be confined to continuum radiation BH backgrounds.

\section{Conclusions} 
\label{sec:IV}
%
We explored the unique probes of spacetime under strong gravity conditions made possible by spectral line rather than continuum radiation backgrounds to BHs,  
and the possible role of the  neutral Broad Line Region (BLR$^{0}$) in providing
such spectral line radiation to BHs in galactic centers. Our conclusions are as follows:

1. The BLR$^{0}$  gas disk, located beyond the  immediate vicinity of the BH, is expected 
to provide the highest  spectral line illumination  flux to BHs with respect to other spectral 
line sources available in galactic centers. Its low-turbulence, thin disk geometry, and 
location in the far field of accreting BHs make it an ideal spectral line background source of 
BHs in galactic centers,  by avoiding the complications  of extreme curvature entangling bona-fide 
GR effects with the physics  of the hot, highly turbulent inner disk extending down to the ISCO. 

2. The BLR$^{0}$ SLEDs are expected to be very rich at 
IR wavelengths, unlike those from the ionized  BLR$^{+}$. Thus
the strong-lensing GR effects can remain observationally accessible to future
near-IR or far-IR interferometric imaging \citep{PRD_companion} for lines 
of sight near the BH-BLR disk plane (where such effects are the strongest)
with little absorption by the intervening dust and/or gas in the outer AGN tori in
galactic centers.

3. The spectral line emission from the macroturbulent BLR$^{0}$ will be {\it effectively} 
optically thin,  thus sampling its entire volume and velocity field, without any serious 
disk self-eclipsing areas expected. This allows great simplification of the disk
line radiative transfer, and a much more straightforward interpretation of
the GR strong-lensing effects taking place in the BH vicinity.

4. A spectral line background illumination for a BH by a 
   BLR$^{0}$ disk, constrained by actual observed BLR$^{+}$ parameters from the AGN in the galaxy 
   NGC\,3147,  is used to show the potential of this method. The strongly-lensed spectral line
   photons clearly outline the BH light ring, and a $\sim $10$\times $ larger
   feature, the Einstein-Hourglass \citep{PRL_companion,PRD_companion}, against an unconfused  background.

5. The spatial parameters determining these lensed emission features (Einstein-Hourglass, bright crescents, etc.), and  their corresponding  line profiles,  can be used to obtain both the underlying BLR structural characteristics, 
as well as the BH mass and spin (the latter only for near edge-on BLR-disk/BH
lines of sight), with detailed work also in the companion papers
\citep{PRD_companion, PRL_companion}.

6. The new observables introduced, related to the Einstein-Hourglass, the crescent-like feature and the shape of the inner boundaries of the emission regions, persist even for lines of sight up to $\iota \sim 20^{0}$ above the BH/BLR plane enabling their use (and that of their spectrum) for obtaining BH masses even for such large off-(BH/BLR-plane) lines of sight. This may even allow the use of the two near-IR luminous Hydrogen recombination lines  
from the BLR$^{+}$ towards the same goals, namely obtaining BH mass, 
and BLR structural characteristics since,  for lines of sight so elevated above the
BH/BLR disk plane, the dust and/or gas line absorption by the  outer AGN  tori may be  significantly 
reduced. 

7. High-resolution near-IR spectral line interferometry from the ground (and perhaps far-IR 
interferometry from Space) holds great promise in revealing these effects, taking advantage of both 
the special thermal properties of the BLR$^{0}$ gas (that yield a SLED peak at 
$\lambda \sim (1.5-2.9)\, \mu m$) and its far-field location with respect to the
BH (that allows delineating the strongly-lensed emission features against a non-luminous 
background).

8. For spectral line emission  special calibration interferometric techniques can be utilized 
that allow the GR effects presented here to be probed over scales far smaller
than the nominal resolution limit of the interferometer, much relaxing simple brute-force resolution
requirements (see \citep{PRD_companion} for more details). 

Finally we would like to emphasize again that the effects presented here are unique to far-field
spectral line backgrounds for BHs. The much hotter, closer-in regions of the BH accretion disks, while
luminous in continuum, and successfully employed by EHT imaging in revealing strong GR
effects against radio-continuum, will not emit any strong lines in radio (or IR) wavelengths.

\section*{Acknowledgments} 

This work has received no funding. 

\section*{Data Availability}

The data that support the findings of this study were generated by numerical simulations. The ray-tracing and radiative transfer code used to produce the images and the spectra is publicly available \cite{dataGIT}.

\newpage

\bibliography{bibliography_v2.bib}

\end{document}